\documentclass[11pt,twoside]{article}
\ifdefined\pdfinfoomitdate\pdfinfoomitdate=1\fi
\usepackage[T1]{fontenc}
\usepackage[utf8]{inputenc}
\usepackage[english]{babel}
\usepackage[a4paper,textwidth=151mm,textheight=231mm,headheight=15pt,headsep=6mm,footskip=10mm,centering]{geometry}
\usepackage{amsmath,amssymb,amsthm,mathtools}
\usepackage{newpxtext,newpxmath}
\usepackage{microtype,booktabs,array,enumitem,graphicx,xcolor,tikz,etoolbox}
\usetikzlibrary{calc,arrows.meta,positioning,patterns,decorations.pathreplacing,angles,quotes,intersections}
\usepackage{fancyhdr,needspace,titlesec,xurl}
\definecolor{pine}{HTML}{005B60}
\definecolor{navy}{HTML}{182E4B}
\definecolor{clay}{HTML}{9F4620}
\usepackage{cite}
\usepackage[colorlinks=true,linkcolor=navy,citecolor=pine,urlcolor=pine,pdfencoding=auto,psdextra]{hyperref}
\usepackage{bookmark}
\hypersetup{pdftitle={Sharp algebraic degrees of minimum polar areas and toric Sasaki–Einstein volumes},pdfauthor={Yang Qu},
 pdfsubject={Arithmetic of a distinguished real minimum and its toric realization},
 bookmarksdepth=3}
\titleformat{\section}{\large\bfseries}{\thesection.}{.55em}{}
\titleformat{\subsection}{\normalsize\bfseries}{\thesubsection.}{.55em}{}
\titlespacing*{\section}{0pt}{3.2ex plus 1ex minus .3ex}{1.4ex}
\titlespacing*{\subsection}{0pt}{2ex plus .6ex}{.8ex}
\setlist{leftmargin=*,itemsep=2pt,topsep=4pt,parsep=1pt}
\allowdisplaybreaks[1]
\numberwithin{equation}{section}
\newtheorem{principal}{Theorem}

\newtheorem{theorem}{Theorem}[section]
\newtheorem{lemma}[theorem]{Lemma}
\newtheorem{proposition}[theorem]{Proposition}
\newtheorem{corollary}[theorem]{Corollary}
\theoremstyle{definition}

\newtheorem{example}[theorem]{Example}
\theoremstyle{remark}

\newcommand{\Q}{\mathbb Q}
\newcommand{\R}{\mathbb R}
\newcommand{\Z}{\mathbb Z}
\newcommand{\C}{\mathbb C}
\newcommand{\A}{\mathbb A}
\newcommand{\PP}{\mathbb P}
\newcommand{\dd}{\mathrm d}
\DeclareMathOperator{\Vol}{Vol}
\DeclareMathOperator{\Area}{area}
\DeclareMathOperator{\conv}{conv}
\DeclareMathOperator{\interior}{int}
\DeclareMathOperator{\Spec}{Spec}
\DeclareMathOperator{\Frac}{Frac}

\DeclareMathOperator{\tr}{tr}
\DeclareMathOperator{\Hom}{Hom}

\DeclareMathOperator{\Ric}{Ric}
\DeclareMathOperator{\Span}{span}

\AtBeginEnvironment{thebibliography}{\small\raggedright}
\apptocmd{\thebibliography}{\setlength{\itemsep}{4pt plus 1pt minus 1pt}\setlength{\parsep}{0pt}}{}{}
\newcommand{\arxivref}[1]{\href{https://arxiv.org/abs/#1}{arXiv:\nolinkurl{#1}}}

\bookmarksetup{depth=3}
\renewenvironment{abstract}
  {\par\centerline{\bfseries\abstractname}\smallskip\begin{quotation}\noindent\ignorespaces}
  {\par\end{quotation}}
\newcommand{\statementspace}{\Needspace{4\baselineskip}}
\newcommand{\reserveheading}[1]{\BeforeBeginEnvironment{#1}{\statementspace}}
\forcsvlist{\reserveheading}{principal,theorem,lemma,proposition,corollary,definition,example,remark,proof}
\usepackage{placeins}
\usepackage[font=small,labelfont=bf]{caption}
\pretocmd{\section}{\FloatBarrier\Needspace{6\baselineskip}}{}{}
\pretocmd{\subsection}{\Needspace{5\baselineskip}}{}{}

\title{\bfseries Sharp algebraic degrees of minimum polar areas\\
and toric Sasaki--Einstein volumes}
\author{Yang Qu\\[.35em]
  \small\href{mailto:qu.yang1@northeastern.edu}{\texttt{qu.yang1@northeastern.edu}}}
\date{}
\makeatletter
\patchcmd{\@maketitle}{\vskip 2em}{\vskip 4em}{}{}
\makeatother
\begin{document}
\maketitle
\vspace{.25\baselineskip}
\begin{abstract}
How large can the algebraic degree of a normalized Sasaki--Einstein volume be when both the dimension and the Reeb rank are fixed? A conjecture of Martelli, Sparks and Yau predicts degree four for five-manifolds of Reeb rank three. We show that the degree is in fact unbounded even among compact simply connected toric manifolds of this dimension and rank. A sharp bound emerges, however, when one fixes the second Betti number $k$. The key observation is that $k$ determines the number of vertices of the toric diagram, whose minimum polar area generates the same number field as the normalized volume. By establishing the sharp degree bound $2n^2-11n+16$ for the minimum polar area of rational convex $n$-gons and realizing it under the requisite lattice conditions, we obtain the exact maximum $2k^2+k+1$ for this class of manifolds, attained at Reeb rank three for every $k\geq1$. Yet even on the same smooth manifold, we find rank-three structures with volume degrees eight and eleven. Through the AdS/CFT correspondence, these results translate into a topological bound on the algebraic degree of the leading large-flux coefficient of the central charges in four-dimensional superconformal field theories with classical D3-brane duals. At maximal degree, we further uncover an arithmetic connection between the conformal anomalies and the protected mesonic spectrum. Under the appropriate operator correspondence, the scaling dimension of a single mesonic chiral primary can generate the entire number field of the leading central-charge coefficient.
\end{abstract}

\clearpage
\begingroup
\makeatletter
\renewcommand*\l@section{\@dottedtocline{1}{0em}{1.9em}}
\makeatother
\tableofcontents
\endgroup

\section{Introduction}\label{sec:01}

One of the remarkable features of the AdS/CFT correspondence is that observables in a quantum field theory can be determined by the geometry of an internal space. For four-dimensional superconformal field theories with classical D3-brane duals on $\mathrm{AdS}_5\times Y$, where $Y$ is a Sasaki--Einstein five-manifold, the leading contributions to the central charges $a$ and $c$ depend on the internal geometry only through the volume of $Y$. In the large-flux limit, their common leading coefficient is inversely proportional to this volume \cite[(1.3) and footnote~2]{MSY}. Understanding which geometric properties constrain the volume therefore offers a way to constrain the conformal anomalies of the dual theory.

A striking consequence of the work of Martelli, Sparks and Yau \cite{MSY,MSYtoric} is that this volume can be determined even when the Einstein metric is not explicitly known. On the K\"ahler cone over $Y$, the Einstein Reeb vector minimizes the volume among normalized trial Reeb vectors, providing a geometric counterpart to $a$-maximization in the dual field theory. Their analysis also revealed an unexpected arithmetic property of Sasaki--Einstein geometry. In every odd dimension, the volume of a compact Sasaki--Einstein manifold, normalized by that of the round sphere, is an algebraic number \cite[\S5]{MSY}. This raises a natural question. Which geometric features of the manifold control the algebraic degree of its normalized volume?

The dynamics of the Reeb flow provide a natural starting point. For a compact Sasaki--Einstein manifold of dimension $2m-1$, normalized by $\Ric=(2m-2)g$, let $v$ denote its volume relative to that of the round unit sphere. The closure of a generic Reeb orbit is a torus whose dimension $r$, called the \emph{Reeb rank}, counts the rationally independent frequencies of the flow \cite[\S2.3]{MSY}. When $r=1$, all Reeb orbits are closed and $v$ is rational. Martelli, Sparks and Yau \cite[(1.19)]{MSY} proposed that the algebraic degree of the normalized volume is determined entirely by the dimension and the Reeb rank. More precisely, the Martelli--Sparks--Yau (MSY) conjecture asserts that
\begin{equation}\label{eq:prediction}
                  [\Q(v):\Q]=(m-1)^{r-1}.
\end{equation}

In dimension five, the MSY conjecture predicts degrees one, two and four at Reeb ranks one, two and three, respectively. The formulas of Oota and Yasui \cite[(3.1)--(3.3) and (3.9)]{OY} already imply an exception. As we explain in Section~\ref{sec:rank-two}, the manifold $Z^{3,2}$ has Reeb rank two and normalized volume of degree three. This example leaves open a more fundamental question. Even if the dimension and the Reeb rank do not determine the degree exactly, can they still impose a universal upper bound?

We prove that no such bound exists. Even among compact simply connected toric Sasaki--Einstein five-manifolds of Reeb rank three, the algebraic degree of the normalized volume is unbounded.

What additional geometric information is needed to control this degree? In the toric setting, the answer comes from topology. We prove that among compact simply connected toric Sasaki--Einstein five-manifolds with fixed second Betti number $k$, the largest possible algebraic degree of the normalized volume is
\[
 D(k)=2k^2+k+1.
\]

For every $k\geq1$, this maximum is attained at Reeb rank three. Thus the second Betti number provides a sharp measure of how large the degree can become, even when the dimension and the Reeb rank remain unchanged.

The distinction between bounding the degree and determining it persists even when the entire smooth manifold is fixed. On
\[
 M_0=(S^2\times S^3)\mathbin{\#}(S^2\times S^3),
\]
we construct two toric Sasaki--Einstein structures of Reeb rank three whose normalized volumes have algebraic degrees eight and eleven, respectively (Theorem~\ref{thm:comparisons}). Both have $k=2$, so the latter attains the maximum $D(2)=11$. Their toric diagrams are the pentagons $O$ and $P_{11}$ in Figure~\ref{fig:diagrams}.

Establishing these degrees requires some care in distinguishing the arithmetic of the minimizing Reeb vector from that of the volume itself. For the pentagon $O$, Conlon and Nghiem obtain an octic by eliminating all but one coordinate \cite[Proposition~5.5 and Example~5.7]{CN}. Bao, Beaney Colverd and He report coordinate field degrees eight for $O$ and eleven for a pentagon different from $P_{11}$ \cite[Table~3]{BaoColverdHe}. An elimination polynomial may factor, and even the degree of the coordinate field does not by itself determine the degree of the volume. As a rational function of the Reeb coordinates, the volume could generate a proper subfield. In an octic field, for example, its degree could still be one, two or four on grounds of divisibility alone. We therefore determine the Reeb rank and the volume degree independently for each pentagon.

The connection between topology and algebraic degree becomes clearer through the toric description of volume minimization. If the moment cone has $n$ facets, Lerman's homotopy formula gives $\pi_2(Y)\simeq\Z^{n-3}$. Simple connectivity identifies this group with $H_2(Y;\Z)$, yielding the relation (Proposition~\ref{prop:contact-facets})
\[
 n=k+3.
\]

The primitive inward normals to the facets lie in a common plane of height one, where they form the vertices of a convex polygon $P$. Thus a topological invariant of the five-manifold determines the number of vertices of its toric diagram.

A normalized trial Reeb vector has height three. Dividing it by three identifies it with an interior point $z$ of $P$, and every interior point arises in this way. At a fixed positive level of the pairing with the trial Reeb vector, the corresponding slice of the moment cone is, in suitable coordinates, a reflected and rescaled copy of the polar of $P-z$. Integrating these slices expresses the normalized trial volume as a fixed positive rational multiple of the polar area in a rational height frame. The unique point minimizing this area is the Santal\'o point of $P$. The variational principle is due to Martelli, Sparks and Yau \cite{MSYtoric,MSY}, and the connection with the Santal\'o point was made explicit by Moraga and S\"u{\ss} \cite[arXiv v1, after Corollary~3.7]{MoragaSuess}.

Consequently, the normalized volume and the minimum polar area generate the same number field. The problem of bounding the algebraic degree of a Sasaki--Einstein volume thus leads to a question in convex geometry that can be studied independently of its geometric origins. How large can the algebraic degree of the minimum polar area of a rational convex polygon be, and how does it depend on the number of vertices?

\subsection{The planar extremum}

Let $\mathcal R_n$ consist of convex hulls of finite rational plane
sets with nonempty interior and exactly $n$ extreme vertices,
$n\ge3$. For $P\in\mathcal R_n$, using ordinary area in the dual plane, put
\[
 \Phi_P(z)=\Area\{u:\langle p-z,u\rangle\le1\ \text{for every }p\in P\},
 \qquad V(P)=\min_{z\in\interior P}\Phi_P(z).
\]
Write $z_P=(x_P,y_P)$ for the Santal\'o point where the minimum
is attained. We compare the field of the minimum with the field
of the minimizing point. As subfields of $\R$ they are given,
together with their degrees, by
\[
 K_V=\Q(V(P)),\quad K_P=\Q(x_P,y_P),\qquad
 \delta(P)=[K_V:\Q],\quad \eta(P)=[K_P:\Q].
\]
Multiplying the minimum by the area of $P$ gives the same field,
since this factor is nonzero rational. Put
\[
 B(n)=2(n-3)^2+(n-3)+1=2n^2-11n+16.
\]

To pass back to metrics we need more than rational vertices.
Let $\mathcal L_n$ consist of the polygons in $\mathcal R_n$ with
integral vertices $p_i$, listed in positive cyclic order.
In $\mathcal A_n\subseteq\mathcal L_n$ we require each edge
vector $e_i=p_{i+1}-p_i$ to be primitive, for smoothness away
from the cone apex, and the vertex differences together to
generate $\Z^2$, for simple connectivity of the link. In
$\mathcal U_n\subseteq\mathcal A_n$ we also require a unimodular
corner, that is, $|\det(e_i,e_{i+1})|=1$ for some $i$.

In a rational height frame $A$ the primitive inward normals are
$u_i=(p_i,1)A$. The change of variables in the dual volume
element contributes $|\det A|^{-1}$ in \eqref{eq:toric-polar}, giving
\[
 n=k+3,\qquad b=3(x_P,y_P,1)A,\qquad
 v=\frac{\Vol_g(Y)}{\pi^3}=\frac{2V(P)}{27|\det A|}.
\]
Here $b$ gives the Reeb generator in an integral torus basis.
Thus $\Q(v)=K_V$, and the coordinates of $b$ together generate
$K_P$.
In particular the same planar calculation will give both
degree bounds for the metric. Proving sharpness requires a polygon
that attains the planar bounds and meets the lattice conditions
at the same time.

\paragraph{Why eleven?}
Consider the critical equations for the polar area of a generic
pentagon. Clearing denominators gives two sextics. Of their $36$
complex intersections counted with multiplicity, five lie at the
vertices and each of the five crossings of nonadjacent supporting
lines contributes four. The area function is undefined at all ten
crossings. Removing them leaves
\[
                   36-5-4\cdot5=11 .
\]
This is the sort of complex count that arises in the study of
algebraic degree in optimization \cite{NieRanestad}. Here we need
to show that a single real number, the area at the unique interior
minimum of a rational pentagon, can have eleven distinct conjugates.

Even a count of eleven simple points would leave room for several
Galois orbits, and different points can have the same area value.
For instance, in Example~\ref{ex:square-length} a quadrilateral
has four simple valid critical points but only three values.
The two points with equal values are outside the polygon, and
at the interior minimum both fields are $\Q$. In the other
direction, a generic count alone gives no uniform bound when
supporting lines become parallel. Section~\ref{sec:04} treats
the multiplicities and the intersections at infinity.

The same polynomial $B(n)$ appears in the work of Pavlov and
Telen on Santal\'o points and Wachspress likelihoods. They obtain
the polar system by setting all logarithmic weights equal to one
\cite[\S4 and \S6.1]{PavlovTelenV2}. For the statistical degree
they conjecture the formula in arXiv v1
\cite[Conjecture~5.7]{PavlovTelenV1} and state it conditionally
in v2 \cite[Proposition~5.8]{PavlovTelenV2}. Likelihood data impose
linear relations on the logarithmic weights. The distinction
matters even for quadrilaterals. On a common generic set the
fixed polar equations and the equations with general independent
logarithmic weights each give four points, whereas general
likelihood data give two (Appendix~\ref{sec:C}).

We state the two sharp bounds together in Theorems~\ref{thm:A}
and~\ref{thm:C} before turning to the criterion for equality
in Theorem~\ref{thm:B}. The critical algebra $A_P$ records
the affine critical points at which the rational function is
defined and nonzero. Its dimension counts them with multiplicity.

\Needspace{12\baselineskip}
\pdfbookmark[2]{Theorem A. Sharp polar degrees}{resultA}
\begin{principal}[Sharp polar degrees]\label{thm:A}
Every $P\in\mathcal R_n$ has a unique interior minimizer with
$V(P)>0$. With the critical algebra $A_P$ of \eqref{eq:valid-algebra},
\[
 K_V\subseteq K_P,\qquad
 \delta(P)\le\eta(P)\le\dim_\Q A_P\le B(n).
\]
For each $\mathcal E\in\{\mathcal R_n,\mathcal L_n,\mathcal A_n,\mathcal U_n\}$,
\[
       \max_{P\in\mathcal E}\delta(P)
       =\max_{P\in\mathcal E}\eta(P)=B(n).
\]
One polygon in $\mathcal U_n$ with successive vertices
$(0,1),(0,0),(1,0)$ realizes all these maxima simultaneously.
At every polygon with $\delta(P)=B(n)$ we have $K_V=K_P$.
\end{principal}

For the anchor triangle the minimizer is $(1/3,1/3)$ and the
area is $27/2$. For larger polygons the last assertion has more
content. At maximal area degree one can recover both coordinates
of the minimizing point as rational functions of the area over $\Q$.

\subsection{A maximum for metrics}
For an integer $k\ge0$ let $\mathcal G_k$ consist of nonempty compact
connected simply connected smooth five-manifolds $Y$ without boundary,
Hausdorff and second countable, with the following data. There is a
Sasaki--Einstein structure with $\Ric_g=4g$, and a smooth effective
structure-preserving three-torus action whose Lie algebra contains
a real generator $b$ of the Reeb vector field. Thus the positive metric
cone carries a parallel orthogonal complex structure $J$ taking
$R\partial_R$ to the Reeb vector field at radius one. We require
$\dim_\Q H_2(Y;\Q)=k$ in ordinary singular homology.
Irregular flows are included. Using Riemannian volume and an integral
torus basis with angles of period $2\pi$, put
\[
 v=\Vol_g(Y)/\pi^3,\qquad K_b=\Q(b_1,b_2,b_3),\qquad
 D(k)=B(k+3)=2k^2+k+1.
\]

\setcounter{principal}{2}
\Needspace{11\baselineskip}
\pdfbookmark[2]{Theorem C. Sharp degrees and Reeb rank}{resultC}
\begin{principal}[Sharp degrees and Reeb rank]\label{thm:C}
On $\mathcal G_k$ the field $K_b$ is independent of the integral
basis. The two degrees satisfy
\[
 \Q(v)\subseteq K_b,\qquad [\Q(v):\Q]\le [K_b:\Q]\le D(k).
\]
Both maxima are $D(k)$ and are attained together. Every maximizer
of the volume degree satisfies $\Q(v)=K_b$.
At rank one both degrees are one, and $k=0$ forces rank one.
For $k\ge1$ we have
\[
 r\le2\quad\Longrightarrow\quad [\Q(v):\Q]\le [K_b:\Q]\le 2k+1 .
\]
For $k\ge1$ every maximizer of either degree therefore has rank three.
On this stratum both maxima are still $D(k)$, attained together.
\end{principal}

The difference between the two bounds has a simple geometric
origin. In the height frame,
$r=\dim_\Q\Span_\Q\{1,x_P,y_P\}$, so at rank at most two the
minimizer lies on a rational line. Restricting the critical
equations to this line gives the linear bound
$2n-5=2k+1$ for $n\ge4$ (Proposition~\ref{prop:line}).
We make no assertion of sharpness at rank two.
The gap $D(k)-(2k+1)=k(2k-1)$ is positive for $k\ge1$.
For $k\ge2$ the maximum at rank three also exceeds the predicted
degree four in \eqref{eq:prediction}.

Theorem~\ref{thm:C} also has a consequence for holographic conformal anomalies. Under the assumptions described in Section~\ref{sec:13}, the common leading large-flux coefficient of the central charges is $a_0=1/(4v)$. Since $a_0$ and $v$ generate the same number field, the topology of the internal manifold $Y\in\mathcal G_k$ imposes the bound
\[
 [\Q(a_0):\Q]\leq 2k^2+k+1.
\]

In particular, for $k\geq1$, a degree exceeding $2k+1$ forces the Reeb rank to be three. Conversely, the existence of geometries attaining the bound raises the question of whether the same extremal degrees can be recovered directly from anomaly calculations in explicit dual field theories.

\subsection{How much of the critical scheme reaches the minimum?}
We return to the planar problem to describe when the degree
of one value accounts for the entire count. For this purpose we
must specify which solutions survive clearing denominators.

Choose a rational interior origin $o$ and write the facet inequalities
as $a_i\cdot(p-o)\le1$ in cyclic order. With $w=z-o=(X,Y)$ put
$\ell_i=1-a_i\cdot w$. Use the particular numerator and denominator
\[
 D=\prod_i\ell_i,\qquad
 N=\tfrac12\sum_i\det(a_i,a_{i+1})\prod_{j\notin\{i,i+1\}}\ell_j.
\]
Then $\Phi_P(o+w)=N/D$ on the interior. Write
$(g,h)=D\nabla N-N\nabla D$ as a pair of polynomials, and set
\[
 A_P=(\Q[X,Y]/(g,h))[1/(ND)],\qquad v_P=N/D\in A_P.
\]
A valid critical point is an affine solution with $ND\ne0$.
This condition keeps the minimum. The choice of presentation
matters because inserting a common factor could remove solutions.

\setcounter{principal}{1}
\Needspace{14\baselineskip}
\pdfbookmark[2]{Theorem B. Length and equality}{resultB}
\begin{principal}[Length and equality]\label{thm:B}
For every such presentation the whole algebra $A_P$ has finite
dimension $L\le B(n)$, counting multiplicities. Evaluation at
$z_P-o$ has image $K_P$ and takes $v_P$ to $V(P)$. Let $F_P(T)$ be
the monic characteristic polynomial of multiplication by $v_P$
on $A_P$. The following conditions are equivalent.
\begin{enumerate}[label=\textup{(\roman*)}]
\item $\delta(P)=B(n)$.
\item $L=B(n)$, $A_P$ is a field and $\Q[v_P]=A_P$.
\item $\deg F_P=B(n)$ and $F_P$ is irreducible over $\Q$.
\end{enumerate}
The polynomial $F_P$ can be recovered by a finite rational
certificate from the input without selecting the minimizing point.
\end{principal}

The field condition puts all the geometric points in one Galois
orbit and rules out multiplicities. The generation condition says
that the value distinguishes the points on this orbit. Together
they explain why the last test, which uses the entire algebra,
can decide equality without locating the real minimum.

\paragraph{The length bound.}
For generic inputs, Telen's smoothness theorem for affine adjoints
\cite[Corollary~7.14]{TelenAdjoints} and logarithmic counting
\cite[Theorem~5]{CataneseEtAlML} give a route to the length once
the boundary has been analyzed. Our intersection calculation
\eqref{eq:generic-budget} subtracts the multiplicities at excluded
crossings, just as for the pentagon. The uniform bound must also
allow for a common component at infinity. Formula~\eqref{eq:two-losses}
separates a shortfall in length from the losses incurred in forming
$\Q[v_P]$ and evaluating at the minimum.

\paragraph{Recovering the point from its value.}
We first let the supporting rows vary independently.
In the coordinates of the moving polar, stationarity means
that the signed first moment vanishes. Translation then gives
a parametrization of the incidence scheme and shows that the
generic critical algebra is a field (Theorem~\ref{thm:generic-field}).
To see why the area generates it, move all the rows by the same
infinitesimal vector $u$. The critical point $w$ moves too, but
stationarity removes its velocity from the derivative of the
critical value $f$. What remains is
\[
                 \partial_u f=3(u\cdot w)f .
\]
By separability the derivative belongs to the field generated
by $f$ over the parameter field. Since $f\ne0$, taking the two
coordinate directions recovers $w$. This argument must precede
specialization to rational rows, which removes the parameters.

\paragraph{Specializing with a prescribed corner.}
Clearing denominators in the minimal polynomial of $f$ gives an
identity on the entire valid incidence scheme. In particular it
holds at the real minimum. If the specialized polynomial remains
irreducible of degree $B(n)$, every root has that degree, whichever
root gives the minimum. Hilbert irreducibility yields dense
attainment in the real row chamber (Proposition~\ref{prop:density}).

Simply clearing vertex denominators can destroy edge primitivity.
Yet fixing three vertices at the outset risks putting the whole
family in an exceptional set. We restore the six missing parameters
by introducing a reversible affine change of frame
(Theorem~\ref{thm:tall}). In the original frame the integral
parametrization makes every edge primitive. We first choose a
product of arithmetic progressions that preserves irreducibility
and avoids exceptional parameters. Within these progressions we
can then bend the chain of vertices to obtain a convex polygon of
arbitrarily large height. The height will control both the volume and the supply of regular
characters.

\subsection{What a single character detects}

The volume determines the leading holographic central charges, whereas the Reeb vector carries more detailed information about the protected spectrum. Under the operator correspondence discussed in Section~\ref{sec:13}, the scaling dimension of a mesonic chiral primary is given by the Reeb weight of a regular monomial on the cone. This suggests a further question. How much of the arithmetic information contained in the volume can be recovered from a single protected operator?

Geometrically, the coordinates of $b$ together generate $K_b$, while a regular monomial probes only one integral linear combination of these coordinates. Can a single such combination generate the entire field?

Let $M_T$ be the character lattice, $\mathcal C$ the closed moment
cone and $S=\mathcal C\cap M_T$. Thus the monomials of the associated
affine toric variety are indexed by $S$. An exponent is indecomposable
if it is nonzero and is no sum of two nonzero elements of $S$.

\setcounter{principal}{3}
\Needspace{11\baselineskip}
\pdfbookmark[2]{Theorem D. Characters on extremal links}{resultD}
\begin{principal}[Characters on extremal links]\label{thm:D}
For every member of $\mathcal G_k$ and every $0\ne m\in S$,
the weight $\Delta_m=\langle b,m\rangle$ is positive and
\[
 \Q(\Delta_m)\subseteq K_b,\qquad
 [\Q(\Delta_m):\Q]\le [K_b:\Q]\le D(k).
\]
On each such cone some regular character generates $K_b$ by its
weight. The maximum weight degree over all such pairs is $D(k)$.
At rank three the weight map is injective on all of $M_T$.

For all integers $k,h\ge1$ and all real $\varepsilon>0$, one
member of $\mathcal G_k$ of rank three has $0<v<\varepsilon$
and at least $h$ indecomposable regular characters with pairwise
distinct numerical weights, each satisfying
\[
          \Q(\Delta_m)=K_b=\Q(v),\qquad [K_b:\Q]=D(k).
\]
\end{principal}

The order of choices matters. Each cone has only finitely many
indecomposable exponents, its Hilbert basis. Given $k,h$ and
$\varepsilon$, we choose the bend high enough to make the volume
small and to produce a long row of indecomposable exponents on
one face. Of the integer slopes indexing this row, at most $D(k)-1$
can fail to give a generating weight. The resulting link may depend on all three
parameters.

There is a related distinction between the optimizer and its
value in Kato's determinant cubic
\cite[Theorems~9.1 and~9.2]{Kato}. Fix the barycenter of the
vertex parameters and their sum $s$. At an interior barycenter
the maximizing parameters divided by $s$ are its Wachspress
coordinates, from which one recovers the point. The maximum
itself is inversely proportional to the polar area about that
point.

At maximal volume degree, Theorems~\ref{thm:C} and~\ref{thm:D} bring these two aspects of the geometry together. The normalized volume generates the entire Reeb coordinate field, and this field can in turn be generated by the weight of a single regular character. In the holographic setting, this establishes an arithmetic connection between conformal anomalies and the protected mesonic spectrum. If such a character corresponds to a surviving mesonic chiral primary, its scaling dimension alone generates the number field of the leading central-charge coefficient. Section~\ref{sec:13} examines the physical assumptions behind this conclusion and the prospects for testing it in explicit quiver gauge theories.

\Needspace{14\baselineskip}
\pdfbookmark[2]{Organization of the paper}{paperGuide}
\subsection*{Organization of the paper}
Table~\ref{tab:ranks} compares four diagrams, including the two
pentagons in Theorem~\ref{thm:comparisons}. For the planar problem,
Sections~\ref{sec:03}--\ref{sec:06} establish the bound and the
equality test. Sections~\ref{sec:05}--\ref{sec:08} pass from the
generic critical field to the real minimum and then to a prescribed
lattice corner. The alternative count in Section~\ref{subsec:log-count}
is independent of specialization. Appendices~\ref{sec:A}
and~\ref{sec:B} give the arithmetic certificates.

Readers interested in the geometry can take Theorem~\ref{thm:A},
Proposition~\ref{prop:line} and the height assertion of
Theorem~\ref{thm:tall} directly to Sections~\ref{sec:09}--\ref{sec:12}
for the metric construction, rank restrictions, examples and
characters. For the holographic interpretation one can start with
Sections~\ref{sec:cubic} and~\ref{sec:13}, which relate the cubic
to the reciprocal volume and specify what is needed to interpret
a weight as a charge.

\section{Reeb rank and two field degrees in four diagrams}\label{sec:02}

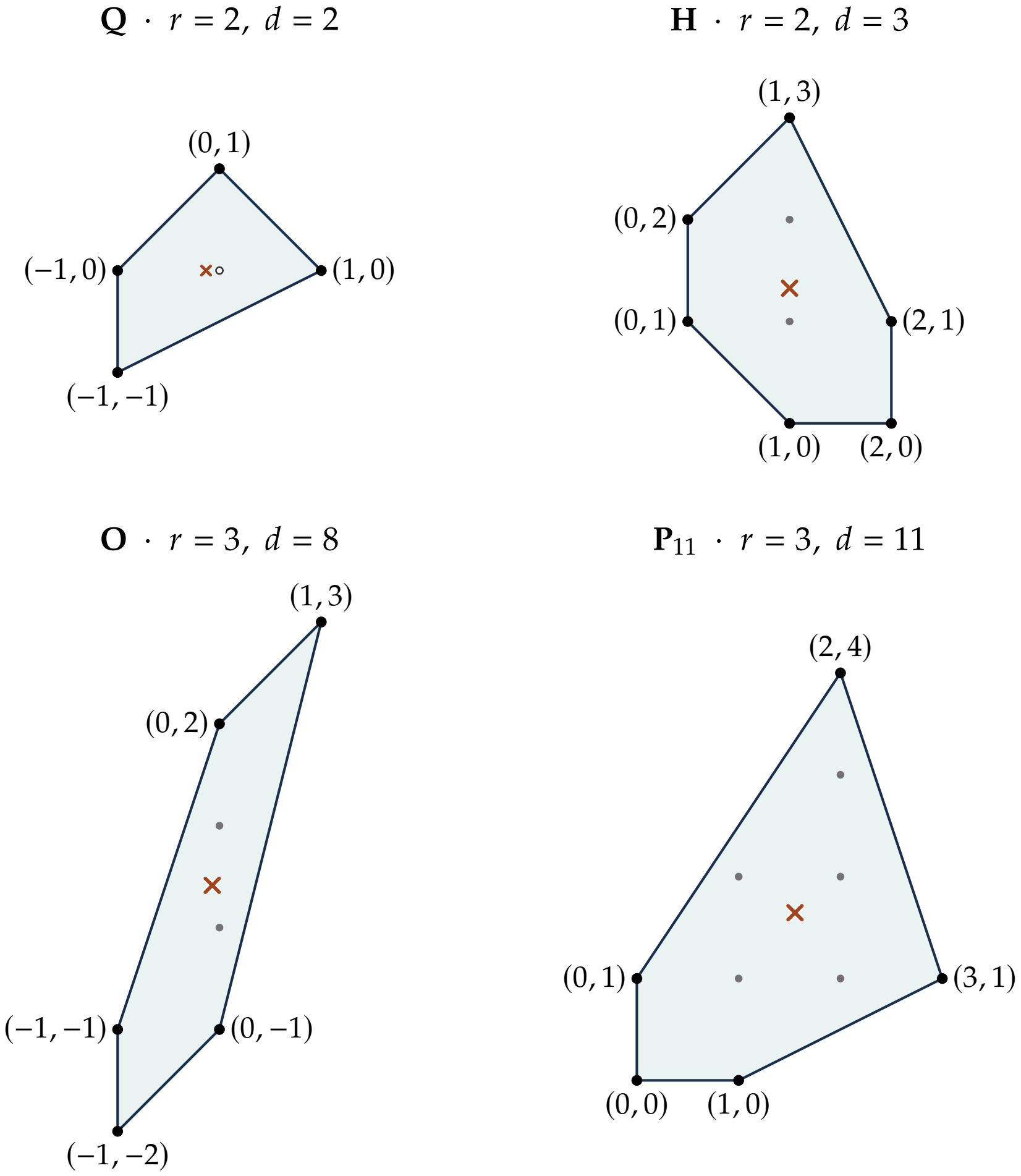
\begin{figure}[htbp]
\centering
\begin{tikzpicture}[
  x=31pt,y=31pt,
  outline/.style={draw=navy,line width=.78pt,fill=pine!8,line join=round},
  coord/.style={font=\footnotesize,inner sep=3pt},
  heading/.style={font=\small,inner sep=2pt},
  markpoint/.style={draw=clay,line width=1.1pt,line cap=round,
      preaction={draw=white,line width=1.9pt}}
]
\newcommand{\cornerlabel}[3]{%
  \fill (#1,#2) circle[radius=1.65pt];
  \node[coord,#3] at (#1,#2) {$(#1,#2)$};}
\newcommand{\santalopoint}[2]{%
  \draw[markpoint] (#1,#2) +(-2.1pt,-2.1pt) -- +(2.1pt,2.1pt)
                           +(-2.1pt,2.1pt) -- +(2.1pt,-2.1pt);}
\newcommand{\latticepoint}[2]{\fill[black!55] (#1,#2) circle[radius=1.18pt];}

\node[heading] at (0,2.45) {$\mathbf{Q}$\enspace $\cdot$\enspace $r=2,\ d=2$};
\node[heading] at (5.6,2.45) {$\mathbf{H}$\enspace $\cdot$\enspace $r=2,\ d=3$};
\begin{scope}
  \path[outline] (-1,0) -- (-1,-1) -- (1,0) -- (0,1) -- cycle;
  \cornerlabel{-1}{0}{left}
  \cornerlabel{-1}{-1}{below}
  \cornerlabel{1}{0}{right}
  \cornerlabel{0}{1}{above}
  \draw[black!80,fill=white,line width=.48pt] (0,0) circle[radius=1.05pt];
  % Use a compact cross at the computed point to keep the ring distinct.
  \draw[clay,line width=.93pt,line cap=round] (-.131482908,0)
    +(-1.35pt,-1.35pt)--+(1.35pt,1.35pt)
    +(-1.35pt,1.35pt)--+(1.35pt,-1.35pt);
\end{scope}
\begin{scope}[shift={(4.6,-1.5)}]
  \path[outline] (1,3) -- (0,2) -- (0,1) -- (1,0) -- (2,0) -- (2,1) -- cycle;
  \cornerlabel{1}{3}{above}
  \cornerlabel{0}{2}{left}
  \cornerlabel{0}{1}{left}
  \cornerlabel{1}{0}{below}
  \cornerlabel{2}{0}{below}
  \cornerlabel{2}{1}{right}
  \latticepoint{1}{1}
  \latticepoint{1}{2}
  \santalopoint{1}{1.326375905}
\end{scope}

\node[heading] at (0,-2.65) {$\mathbf{O}$\enspace $\cdot$\enspace $r=3,\ d=8$};
\node[heading] at (5.6,-2.65) {$\mathbf{P}_{11}$\enspace $\cdot$\enspace $r=3,\ d=11$};
\begin{scope}[shift={(0,-6.45)}]
  \path[outline] (-1,-2) -- (0,-1) -- (1,3) -- (0,2) -- (-1,-1) -- cycle;
  \cornerlabel{-1}{-2}{below}
  \cornerlabel{0}{-1}{right}
  \cornerlabel{1}{3}{above}
  \cornerlabel{0}{2}{left}
  \cornerlabel{-1}{-1}{left}
  \latticepoint{0}{0}
  \latticepoint{0}{1}
  \santalopoint{-0.070657928}{0.414888073}
\end{scope}
\begin{scope}[shift={(4.1,-7.95)}]
  \path[outline] (0,0) -- (1,0) -- (3,1) -- (2,4) -- (0,1) -- cycle;
  \cornerlabel{0}{0}{below}
  \cornerlabel{1}{0}{below}
  \cornerlabel{3}{1}{right}
  \cornerlabel{2}{4}{above}
  \cornerlabel{0}{1}{left}
  \latticepoint{1}{1}
  \latticepoint{1}{2}
  \latticepoint{2}{1}
  \latticepoint{2}{2}
  \latticepoint{2}{3}
  \santalopoint{1.553248125}{1.645948498}
\end{scope}
\end{tikzpicture}
\caption{The four height-one diagrams at a common lattice scale.
Black dots mark vertices, gray dots (a ring in $Q$) mark interior lattice points and
crosses mark the Santal\'o points $z_P$. Each row compares links of
equal Reeb rank $r$, with $d=[\Q(v):\Q]$. The lower row gives
two structures on $\#_2(S^2\times S^3)$.}
\label{fig:diagrams}
\end{figure}

The two rows of Figure~\ref{fig:diagrams} give two comparisons.
The quadrilateral $Q$ and the hexagon $H$ have the same Reeb rank
but different second Betti numbers. The pentagons $O$ and $P_{11}$
give different volume degrees even at fixed rank on the same smooth
manifold (Theorem~\ref{thm:comparisons}).

To read Table~\ref{tab:ranks}, let $(x,y)$ be the Santal\'o point.
The dimension of the rational span of $1,x,y$ gives the rank $r$.
Allowing products as well as rational linear combinations gives
the coordinate field $K_b=\Q(x,y)$. The normalized volume $v$ is
a rational function of $x,y$, so $\Q(v)\subseteq K_b$. Equality
in each row requires proof.

\begin{table}[htbp]
\centering
\caption{Reeb rank and field degrees for the diagrams in
Figure~\ref{fig:diagrams}. Compare the prediction $2^{r-1}$
in \eqref{eq:prediction} with the observed volume degree in the
next column. The maximum $D(k)$ allows all ranks at $k=n-3$.}
\label{tab:ranks}
\begin{tabular}{@{}lcccrrrr@{}}
\toprule
Diagram & $n$ & $k$ & $r$ & $2^{r-1}$ & $[\Q(v):\Q]$ & $[K_b:\Q]$ & $D(k)$\\
\midrule
$Q$ &4&1&2&2&2&2&4\\
$H$ &6&3&2&2&3&3&22\\
\addlinespace
$O$ &5&2&3&4&8&8&11\\
$P_{11}$ &5&2&3&4&11&11&11\\
\bottomrule
\end{tabular}
\end{table}

For $Q$ and $H$ the calculations fit in Section~\ref{sec:rank-two}.
For each pentagon we express successive powers of $v$ in a power
basis of $K_b$. The determinants are $2\bmod 5$ for $O$ and
$18\bmod 23$ for $P_{11}$, so these powers span the whole field.
A separate three-column minor tests rational independence of the
frequencies. Appendix~\ref{sec:pent-tests} explains the tests.
Sections~\ref{sec:pent-witnesses}--\ref{sec:pent-degrees} give the
witnesses, isolate the real minima and verify both determinants
for each pentagon.

\subsection{The data}\label{sec:diagrams}
In the height-one convention the rays have last coordinate one.
We give their first two coordinates in counterclockwise order,
starting at index zero.
\begin{align*}
 Q&:\quad(-1,0),\,(-1,-1),\,(1,0),\,(0,1),\\
 H&:\quad(1,3),\,(0,2),\,(0,1),\,(1,0),\,(2,0),\,(2,1),\\
 O&:\quad(-1,-2),\,(0,-1),\,(1,3),\,(0,2),\,(-1,-1),\\
 P_{11}&:\quad(0,0),\,(1,0),\,(3,1),\,(2,4),\,(0,1).
\end{align*}
For an edge $e_i=p_{i+1}-p_i$ write $L_i(z)=\det(e_i,z-p_i)$
and $w_i=\det(e_{i-1},e_i)$. In the same order, at $z=(x,y)$,
the slacks are
\begin{align*}
 Q&:\quad 1+x,\,1-x+2y,\,1-x-y,\,1+x-y,\\
 H&:\quad 2+x-y,\,x,\,x+y-1,\,y,\,2-x,\,5-2x-y,\\
 O&:\quad 1-x+y,\,1-4x+y,\,2+x-y,\,2+3x-y,\,1+x,\\
 P_{11}&:\quad y,\,1-x+2y,\,10-3x-y,\,2+3x-2y,\,x .
\end{align*}
Substitution gives zero at the two endpoints and strictly positive
values at every other listed vertex. The linear coefficients of each
slack are coprime, and the lists of turns are respectively
\[
 (1,2,3,2),\qquad (3,1,1,1,1,1),\qquad (1,3,3,2,1),\qquad
 (1,1,7,9,2).
\]
Thus each list defines a polygon in $\mathcal U_n$. A unit turn
already gives two differences generating the full lattice.

% Data from scripts/verify.py, entries Q,H,O,P. The output "Rounded x, y, rho"
% gives the first two coordinates below by 80 steps of rational bisection.

Here and in Appendix~\ref{sec:A} we use unscaled slacks. For a
diagram $D_0$ write
\begin{equation}\label{eq:slack-example}
 J_*=\prod_i L_i,\qquad
 N_*=\sum_i w_i\prod_{j\notin\{i-1,i\}}L_j,\qquad
 2\Phi_{D_0}=N_*/J_*.
\end{equation}
Indeed the polar vertices are the clockwise quarter-turns of $e_i$
divided by $L_i$, so the ordinary triangle area formula gives the
factor two. Define
$(F,G)=J_*\nabla N_*-N_*\nabla J_*$.
By Lemma~\ref{lem:polar-minimum}, a common zero with positive slacks
gives the unique minimum. At this point the geometric formulas proved
in Proposition~\ref{prop:toric-realization} and
Lemma~\ref{lem:reeb-rank} read
\begin{equation}\label{eq:example-dictionary}
 b=3(x,y,1),\qquad v=\frac{N_*}{27J_*},\qquad
 r=\dim_\Q\Span_\Q\{1,x,y\}.
\end{equation}
The next computations are purely planar until these identifications
are applied in Section~\ref{sec:11}.

\subsection{A quadratic and a cubic}\label{sec:rank-two}
For the quadrilateral $Q$ one finds $N_*=4x-2y+8$ and
\[
 (F,G)(T/3,0)=\tfrac1{27}(-4,2)(T^2-9)(T^2+8T+3).
\]
The root $t=-4+\sqrt{13}$ is strictly between $-3$ and $3$, so
$(t/3,0)$ is interior. Substitution gives
\[
 b=(t,0,3),\qquad v=\frac{24+4t}{(9-t^2)^2}
      =\frac{46+13\sqrt{13}}{324}.
\]
The unimodular affine change $(x,y)\mapsto(x+1-y,x+1)$ takes $Q$
to the $Y^{2,1}$ diagram of Martelli and Sparks
\cite[(7.1)]{MartelliSparks}. Our value of $v$ agrees with their
volume formula \cite[(8.4)]{MartelliSparks} and with the calculation
of Conlon and Nghiem \cite[Example~3.9]{CN}.

For $H$ the numerator is
$-2x^3-4x^2y+x^2+6xy+10x-2y^2+10y$. This time
\[
 (F,G)(1,3T)=243(1,2)T(T-1)(2T^3-6T^2+1).
\]
Both derivatives vanish at the unique root $t$ of the cubic in
$(0,1)$, where the slacks are all positive. Indeed the cubic
decreases strictly from $1$ to $-3$ on this interval. Reduction
using $2t^3=6t^2-1$ gives
\[
 b=(3,9t,3),\qquad
 v=\frac{1+4t-2t^2}{243t^2(1-t)^2}
   =\frac{20+52t-20t^2}{243}.
\]
None of $\pm1,\pm1/2$ is a root of the cubic. The value is
irrational since a nonconstant quadratic in this cubic generator
cannot be rational. Its degree is therefore three by the tower law.
Both examples have rational span dimension two.

In height-first coordinates the generator for $H$ is $(3,3,9t)$.
The cubic and volume are already present in the $Z^{3,2}$ specialization
of Oota and Yasui \cite[(3.1)--(3.3) and (3.9)]{OY}. See also
\cite[beginning of \S4]{CFO} for existence. Thus this short
obstruction to the rank prediction is implicit in known formulas.
The contrast between the two pentagons requires further work. For $O$, divisibility alone would still allow a volume degree
of one, two or four in the octic coordinate field.

\subsection{Small sharp values}
At $n=3$ the unit triangle has degree one. At $n=4$ the smaller
degree of $Q$ can be contrasted with the quadrilateral
\[
 W=((0,0),(1,0),(3,1),(1,2)),
\]
whose minimum has degree four by Appendix~\ref{sec:W-scalar}.
The unimodular affine map $(x,y)\mapsto(x+y-3,5-x-2y)$ takes $W$
to the toric diagram of Butti, Forcella and Zaffaroni
\cite[arXiv v3, Fig.~5]{BFZL}. See also Polytope~18 of Bao, Beaney
Colverd and He \cite[\S4.13, (4.116)]{BaoColverdHe}.
Appendix~\ref{sec:C} uses $W$ to compare the polar and statistical problems. The example
$P_{11}$ realizes the next sharp value. One can read the two bounds in parallel,
\[
 \begin{array}{lrrrrrr}
 n &3&4&5&6&7&8\\
 k=n-3 &0&1&2&3&4&5\\ \hline
 B(n)=D(k)&1&4&11&22&37&56
 \end{array}
\]
We turn to the intersection calculation that explains these numbers.

\section{From exposed edges to the critical scheme}\label{sec:03}

Moving the origin inside a polygon rescales the vertices of its
polar. This gives a rational formula for the area and hence polynomial
equations for the Santal\'o point. Clearing denominators also creates
solutions at crossings of the supporting lines. To distinguish these
from the critical points, we first determine the restriction of the
area numerator to each line, including its point at infinity.

\subsection{The chamber of normalized facets}\label{subsec:rows}

We write $[a,b]=a_1b_2-a_2b_1$ and
$\tau(a,b,c)=[b-a,c-a]$. We use the ordinary coordinate pairing to
identify the plane and its dual in this section. All cyclic indices
run from $0$ to $n-1$, with $n\ge 3$.
Let $p_i$ be the extreme vertices of a full-dimensional polygon $P$
in counterclockwise order. Choose an interior origin $o$.
If $P$ is the hull of a finite rational set, its extreme vertices
belong to that set, since a convex combination of distinct points
with positive coefficients cannot be extreme. In that case take $o$
rational, for instance the average of the vertices. Each supporting
inequality is strict at this average.

Scale each supporting inequality so that its right side is one
in coordinates centered at $o$. The resulting row $a_i$ then serves
both as an outward normal and as a vertex of the polar. Writing
$J(s,t)=(t,-s)$ for the clockwise quarter-turn, we obtain
\begin{equation}\label{eq:normal-slack}
 a_i=\frac{J(p_{i+1}-p_i)}{J(p_{i+1}-p_i)\cdot(p_i-o)},\qquad
 \ell_i(w)=1-a_i\cdot w,\qquad w=(X,Y).
\end{equation}
The denominator is the unscaled slack $L_i(o)$ of
Section~\ref{sec:diagrams}, positive since $o$ lies to the left of
every directed edge. Thus $\ell_i(w)=L_i(o+w)/L_i(o)$ and
$P-o=\{w:\ell_i(w)\ge0\text{ for all }i\}$. Rational vertices and
origin give rational coefficients. In the notation of
\eqref{eq:slack-example} the area denominator and numerator become
$D=J_*/\prod_i L_i(o)$ and $N=N_*/(2\prod_i L_i(o))$, respectively,
with the starred polynomials evaluated at $o+w$.

\begin{proposition}\label{prop:strict-chamber}
The normalized rows of such real polygons are precisely the tuples in
the open chamber
\begin{equation}\label{eq:strict-chamber}
 [a_i,a_{i+1}]>0,\qquad
 \tau(a_i,a_{i+1},a_j)>0 \quad (j\ne i,i+1)
\end{equation}
for all $i$. The polygon with these rows and origin zero has vertex $i$
at the intersection of supports $i-1,i$. In particular rational rows
give rational vertices. No three distinct rows are collinear.
\end{proposition}

\begin{proof}
The positive turns of the primal edges imply the first inequalities,
since rotation and positive rescaling preserve their signs.
The vertices of $(P-o)^\circ$ are the $a_i$. Indeed, taking the polar
of their convex hull gives $P-o$, and the row hull contains zero in its
interior by boundedness of $P-o$. If a nonzero vector paired
nonpositively with every row, its positive ray would lie in $P-o$.
The bipolar identity now gives the asserted hull. Each row is exposed
by pairing with the midpoint of its primal edge relative to $o$.
Pairing with $p_{i+1}-o$ exposes just the segment joining
$a_i$ to $a_{i+1}$ in the row hull.
Its orientation puts zero on its left by the first inequality.
All remaining rows lie strictly on that side. Three collinear extreme
points would have one between the other two.

Conversely, \eqref{eq:strict-chamber} exposes the successive segments
of the row hull, with precisely their two endpoints on the respective
lines. These are all its edges, since the cycle already uses two at
each vertex. Zero lies strictly on the inner side of every edge.
The functional taking value one on $a_{i-1},a_i$ is represented by
\[
 u_i=\frac{J(a_i-a_{i-1})}{[a_{i-1},a_i]}.
\]
Since $a\cdot Jb=[a,b]$, for each remaining row $a_j$,
\[
 1-a_j\cdot u_i
   =\frac{\tau(a_{i-1},a_i,a_j)}{[a_{i-1},a_i]}>0.
\]
Thus $u_i$ is a vertex of the polar, and every vertex arises in this way
since the rows tight there expose an edge. Consecutive vertices
$u_i,u_{i+1}$ have positive determinant by the positive turns
of the rows. The edge they span therefore has the prescribed
orientation and normalized normal $a_i$.
\end{proof}

The chamber is nonempty, as seen by taking a regular polygon centered
at zero. The determinant of two \emph{nonconsecutive} rows may vanish.
For instance, opposite sides of a square give parallel supports.

\subsection{The real minimum}\label{subsec:real-minimum}

For $z=o+w\in\operatorname{int}P$ the vertices of $(P-z)^\circ$
are $q_i=a_i/\ell_i(w)$ in the same cyclic order. This follows
by normalizing each supporting inequality at the new origin.
Triangulation from zero gives
\begin{equation}\label{eq:polar-row-area}
 \Phi_P(o+w)=f(a,w):=\frac12\sum_i[q_i,q_{i+1}]
 =\frac12\sum_i\frac{[a_i,a_{i+1}]}{\ell_i(w)\ell_{i+1}(w)}.
\end{equation}
This is the planar dual-volume formula in the normalization where
the unit square has area one. For a chamber formulation in arbitrary
dimension see \cite[Corollary~2.6]{PavlovTelenV2}.

\begin{lemma}\label{lem:polar-minimum}
The function $\Phi_P$ is strictly convex on $\operatorname{int}P$
and tends to infinity at the boundary. It attains its positive minimum
at the unique stationary point in the interior.
\end{lemma}

\begin{proof}
On the positive quadrant the function $(s,t)\mapsto 1/(st)$
has positive definite Hessian. Its first diagonal entry is
$2/(s^3t)$ and its determinant is $3/(s^4t^4)$.
Each pair of adjacent slacks is an invertible affine change of variables,
so every term of \eqref{eq:polar-row-area} is strictly convex.
At a boundary point some slack tends to zero, while its neighbor is
bounded above throughout $P$. The corresponding positive term tends
to infinity. A minimizing sequence has a convergent subsequence in the
compact polygon and its limit must be interior. Differentiability and
strict convexity give the claim.
\end{proof}

\subsection{The numerator and its line restrictions}\label{subsec:apex}

The area formula initially gives a numerator of degree at most $n-2$.
Triangulating from one of the polar vertices instead of zero lowers
this bound by one. To see the cancellation at infinity we homogenize
the normalized slacks. In the critical equations $L_i$ denotes the homogeneous
form of $\ell_i$, in place of the unscaled affine slack of
Section~\ref{sec:02}. Thus
\[
 L_i=Z-a_i\cdot (X,Y),\qquad D_h=\prod_i L_i.
\]
Treat the rows as independent variables. For any index $b$ define
a homogeneous form of degree $n-3$ by
\begin{equation}\label{eq:apex-form}
 2N_h=\sum_{i:\, b\notin\{i,i+1\}}
 \tau(a_b,a_i,a_{i+1})\prod_{j\notin\{b,i,i+1\}}L_j .
\end{equation}
Empty products equal one. The following factor of $Z$ accounts for
the cancellation.

\begin{lemma}\label{lem:apex}
The form $N_h$ is independent of $b$ and satisfies
\begin{align}
 2ZN_h&=\sum_i[a_i,a_{i+1}]\prod_{j\notin\{i,i+1\}}L_j,
 \label{eq:apex-telescope}\\
 2N_h&\equiv\tau(a_{i-1},a_i,a_{i+1})
   \prod_{j\notin\{i-1,i,i+1\}}L_j\pmod{L_i}.
 \label{eq:apex-line}
\end{align}
\end{lemma}

\begin{proof}
For $L(a)=Z-a\cdot(X,Y)$ use the identity
\[
 Z\tau(a,c,d)=[c,d]L(a)+[a,c]L(d)-[a,d]L(c).
\]
The coefficients of $X,Y$ on the right vanish by the two-dimensional
determinant identity. Divide by $L(a)L(c)L(d)$ and sum with
$(a,c,d)=(a_b,a_i,a_{i+1})$ around the cycle. The two terms
involving the bracket with $a_b$ telescope, and the terms on the left
with a repeated row vanish. Multiplication by $D_h$ gives the polynomial
identity \eqref{eq:apex-telescope}, which also proves independence
of $b$. Taking $b=i-1$ in \eqref{eq:apex-form} leaves just one
summand modulo $L_i$, giving \eqref{eq:apex-line}.
\end{proof}

For the normalized rows no three lines $L_i=0$ meet in the projective
plane, since the determinant of three augmented rows $(-a_i,1)$
is the corresponding $\tau$. Thus on each line the restriction of
$N_h$ is nonzero and vanishes simply at exactly the intersections with
nonadjacent lines. In the terminology of adjoints, these are the
residual points of the arrangement. For $n\ge4$ the projective
arrangement is simple, so the uniqueness theorem of
Kohn and Ranestad \cite[Theorem~1.5]{KohnRanestad} identifies our
degree-$(n-3)$ equation, up to scale, with the polygon adjoint.
The simple zeros in \eqref{eq:apex-line} will determine the local
multiplicities at finite crossings after differentiation. The identity
itself holds for arbitrary rows, even outside the real chamber.
This freedom to replace a single row will be essential in
Lemma~\ref{lem:boundary}.

\subsection{The valid affine algebra}\label{subsec:valid}

Write $N=N_h(X,Y,1)$ and $D=D_h(X,Y,1)$. By
\eqref{eq:apex-telescope}, $f=N/D$. The restriction
\eqref{eq:apex-line} shows that no slack divides $N$, so the
denominator records precisely the supporting lines. Keeping this
presentation matters when we invert $ND$. An extra common factor
would leave the rational function unchanged but would exclude its
own zero set from the calculation. With the rows held fixed, put
\begin{equation}\label{eq:valid-forms}
 F_s=D_h\partial_s N_h-N_h\partial_s D_h\quad(s=X,Y),\qquad
 g=F_X(X,Y,1),\quad h=F_Y(X,Y,1).
\end{equation}
On $D\ne0$ the two partial derivatives of $f$ are $g/D^2,h/D^2$.
We call an affine critical point \emph{valid} if $ND\ne0$.
The condition $D\ne0$ removes the poles. The further condition
$N\ne0$ allows division by the critical value when recovering
the coordinates in Section~\ref{subsec:value-differential}.
At the actual minimizer
$w_P=z_P-o$, all slacks and the area are positive, so
\begin{equation}\label{eq:minimum-valid}
 g(w_P)=h(w_P)=0,\qquad N(w_P)D(w_P)\ne0,\qquad f(a,w_P)=V(P).
\end{equation}
For rational input set
\begin{equation}\label{eq:valid-algebra}
 A_P=\bigl(\Q[X,Y]/(g,h)\bigr)[1/(ND)],\qquad
 v_P=N/D=N^2(ND)^{-1}\ \text{in }A_P .
\end{equation}
On this open set the two equations also generate the ideal of the
coefficients of $\dd f/f$, since these coefficients are $g/(ND)$ and
$h/(ND)$. Localization removes all the crossings and preserves the
entire local ring at each valid point, where $ND$ is already a unit.
This matters for specialization. Several points can coalesce, and
passing to the radical would lose the resulting multiplicity.

We always use the homogenization \eqref{eq:valid-forms}, of prescribed
degree $m=2n-4$. The actual affine degrees can drop. In that event
the two forms may share a component at infinity, so we must account
for that component before using a complete-intersection count.

\subsection{A minimizer on a rational line}

A rational affine relation between the coordinates of the minimum
allows us to restrict both critical equations to a line. Each
restriction has degree at most $2n-4$. For a quadrilateral this is
still $B(4)=4$. Saving one more degree will exclude rank two at the
maximum even in this case.

\begin{proposition}[Rational-line restriction]\label{prop:line}
If $P\in\mathcal R_n$, $n\ge4$, and $1,x_P,y_P$ are linearly
dependent over $\Q$, then
\[
                  \delta(P)\le\eta(P)\le 2n-5 .
\]
\end{proposition}

\begin{proof}
The given relation remains rational after translation by $o$.
Solve it for either coordinate with nonzero coefficient and use
the other as parameter. Thus $w_P=w(t_*)$ on a line
$w(t)=a+tu$ with $a,u\in\Q^2$, $u\ne0$. Conversely a coordinate
with $u_j\ne0$ recovers $t_*=(w_{P,j}-a_j)/u_j$. Hence
$K_P=\Q(t_*)$, including for a vertical line or a rational
minimizer, and evaluation of $N/D$ gives $K_V\subseteq K_P$.

Use a subscript $L$ for restriction to the line. A constant
restricted slack is positive at $t_*$ and its row lies in
$u^\perp$. At most two rows lie there by
Proposition~\ref{prop:strict-chamber}. Consequently
\[
 d=\deg D_L\ge n-2,\qquad 0\le e=\deg N_L\le n-3
\]
by Lemma~\ref{lem:apex} and positivity at $t_*$. The directional
combination
\[
 H=u_1g_L+u_2h_L=D_LN_L'-N_LD_L'
\]
vanishes at $t_*$ but has degree $d+e-1$. Its leading coefficient
is $(e-d)\operatorname{lc}(D_L)\operatorname{lc}(N_L)$, nonzero
even when $e=0$.

We first look for a degree saving in $H$ itself. If any slack
is constant, $d\le n-1$ and $H$ already has degree
at most $2n-5$. Otherwise all roots of $D_L$ are rational. If
one of them, say $c$, is repeated, both $D_L$ and $D_L'$ vanish
there. Divide $H$ by $t-c$. This saves a degree without removing
$t_*$, since $D_L(t_*)>0$. Both arguments allow a component of
the restricted gradient numerator to vanish identically.

It remains to consider distinct finite roots $c_i$ of the slacks.
Here the degree estimate for $H$ gives only $2n-4$. We cancel the top
coefficient between $g_L$ and $h_L$. We must check that this
cannot cancel the entire polynomial. At $c_i$, \eqref{eq:apex-line} gives
$N_L(c_i)\ne0$. Differentiating the product $D$ before restriction
gives
\[
 (g_L,h_L)(c_i)=N_L(c_i)\Bigl(\prod_{j\ne i}\ell_{j,L}(c_i)\Bigr)a_i .
\]
The vectors obtained at two adjacent indices are nonzero multiples
of independent rows. Thus no nontrivial constant linear combination
of $g_L,h_L$ vanishes identically. Take any nonzero rational pair
annihilating the vector of coefficients of $t^{2n-4}$, even if
that vector is zero. The resulting combination is a nonzero
polynomial of degree at most $2n-5$ vanishing at $t_*$.

In every case the minimal polynomial of $t_*$ divides a polynomial
of degree at most $2n-5$. For $n=4$ this gives three, strictly
below $B(4)=4$.
\end{proof}

\section{The uniform length bound}\label{sec:04}

\begin{theorem}\label{thm:uniform-length}
For every rational polygon of nonempty interior with $n$ extreme
vertices, and for every choice of positive cycle and rational interior
origin, $A_P$ is finite-dimensional and
\[
 1\le \dim_{\Q} A_P\le B(n)=2n^2-11n+16.
\]
\end{theorem}

For generic rows the length can also be computed by logarithmic
intersection theory \cite[Theorem~5]{CataneseEtAlML}, as we explain
in Section~\ref{subsec:log-count}. The theorem above concerns
\emph{every} rational input. In a special fiber the boundary can
change and the two equations might a priori acquire a common curve.
Before estimating the residual length we must rule out such a curve
on the valid open.

Both gradient numerators vanish at every crossing of the supporting
lines. At finite crossings the local intersection length is one for
adjacent lines and four for nonadjacent lines. When all crossings are
finite, subtracting these contributions from the product of the two
degrees gives
\begin{equation}\label{eq:generic-budget}
 (2n-4)^2-n-4\biggl(\binom n2-n\biggr)=B(n).
\end{equation}
Parallel supports move some crossings to infinity. There the two
equations may even share the entire line at infinity. We first remove
any common factor. To bound the remaining length from above, it
suffices to account for a \emph{lower} bound on the length at the
crossings. We do this by imposing independent conditions on forms
of high degree. Finally we lift any finite family of elements of
$A_P$ into the kernel of these conditions. A common multiplier,
invertible on the valid open, ensures that every linear relation
among the lifts descends to the original elements.

\subsection{The local ideals at finite crossings}\label{subsec:finite-crossings}

At a finite crossing of two lines $L_i=0$ and $L_j=0$,
the affine slacks $u=\ell_i$, $v=\ell_j$ are coordinates since
$[a_i,a_j]\ne0$. Write $D=uvW$, so $W$ is a unit locally.
Subscript $0$ denotes the value at the crossing in these coordinates.

\begin{lemma}\label{lem:crossing-ideal}
In the local ring of the affine plane at this crossing one has
\[
 (g,h)=
 \begin{cases}
 (u,v)&\text{if the indices are adjacent},\\
 (u^2,v^2)&\text{otherwise}.
 \end{cases}
\]
In particular the two equations have no common curve through
a finite crossing.
\end{lemma}

\begin{proof}
The numerators for $\partial_u,\partial_v$ are invertible constant
linear combinations of $g,h$. At an adjacent crossing $N_0\ne0$
by \eqref{eq:apex-line}. Both numerators belong to $(u,v)$, and their
linear terms are $-N_0W_0v$ and $-N_0W_0u$, respectively.
The coefficient matrix on $u,v$ is therefore invertible in the local
ring.

At a nonadjacent crossing write $N=uA+vC$. Such a decomposition exists
because $N_0=0$, and $A_0C_0\ne0$ because the restrictions to the two
lines have simple zeros. For any derivation $\partial$ the product
rule gives
\begin{equation}\label{eq:mixed-cancel}
\begin{aligned}
 D\partial N-N\partial D
 &=-W\bigl(Cv^2\partial u+Au^2\partial v\bigr)\\
 &\quad +u^2v(W\partial A-A\partial W)
            +uv^2(W\partial C-C\partial W).
\end{aligned}
\end{equation}
The mixed terms of degree two cancel. The two numerators now belong
to $(u^2,v^2)$, with initial terms $-W_0C_0v^2$ and
$-W_0A_0u^2$. Again the matrix on the indicated generators has unit
determinant in the local ring. The two local quotients are
zero-dimensional, as asserted.
\end{proof}

\begin{figure}[htbp]
\centering
\begin{tikzpicture}[x=1cm,y=1cm,>=Stealth,
  txt/.style={font=\small}, lab/.style={font=\footnotesize},
  basis/.style={circle,fill=teal!85!black,inner sep=2.35pt},
  zero/.style={circle,draw=black!62,inner sep=2pt}]
\foreach \x/\name/\ide in {0/Adjacent/{(u,v)},5.75/Nonadjacent/{(u^2,v^2)}}{
  \begin{scope}[shift={(\x,0)}]
    \node[txt] at (2.35,2.96) {\name\ lines};
    \draw[black!65] (0.08,1.98)--(1.63,0.47);
    \draw[black!65] (0.06,0.61)--(1.65,1.84);
    \node[lab,above] at (.10,1.97) {$u=0$};
    \node[lab,above] at (1.62,1.87) {$v=0$};
    \fill[teal!85!black] (.855,1.225) circle (2.3pt);
    \draw[->,black!55] (1.77,1.225)--(2.39,1.225);
    \foreach \i in {0,1,2}{
       \draw[black!35] (2.76+.8*\i,.48)--++(0,1.6);
       \draw[black!35] (2.76,.48+.8*\i)--++(1.6,0);
    }
    \foreach \i in {0,1,2}{
      \foreach \j in {0,1,2}{
        \node[zero] at (2.76+.8*\i,.48+.8*\j) {};
      }
    }
    \node[basis,label={[lab]above right:$1$}] at (2.76,.48) {};
    \node[lab] at (2.35,-.06) {Local ideal $\ide$};
  \end{scope}
}
\begin{scope}[shift={(5.75,0)}]
 \node[basis,label={[lab]above right:$u$}] at (3.56,.48) {};
 \node[basis,label={[lab]above right:$v$}] at (2.76,1.28) {};
 \node[basis,label={[lab]above right:$uv$}] at (3.56,1.28) {};
\end{scope}
\end{tikzpicture}
\caption{Finite crossings of the supports. The grids show exponents of
$u$ horizontally and $v$ vertically, starting at $(0,0)$ in the lower
left. Filled dots give the local basis. At a nonadjacent crossing the
mixed term cancels in the equations, leaving $uv$ in the quotient.}
\label{fig:crossings}
\end{figure}
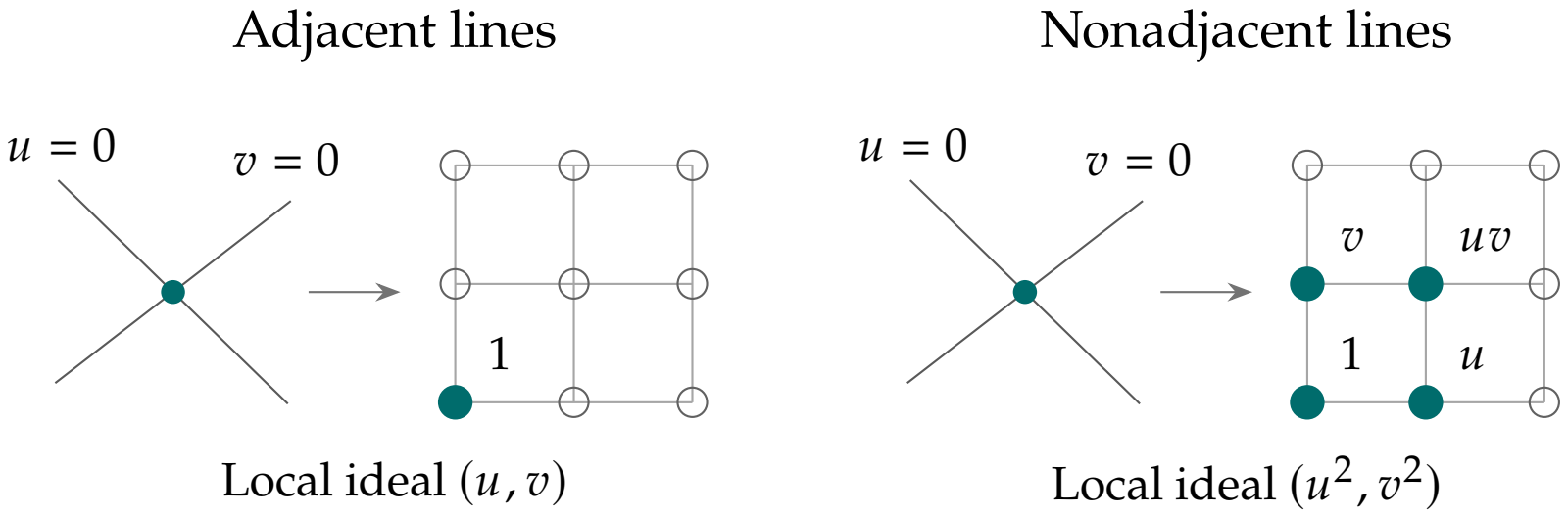

Only the constant survives at an adjacent crossing. At a nonadjacent
crossing the cancellation in \eqref{eq:mixed-cancel} leaves $uv$
independent of $1,u,v$, accounting for the fourth unit of length
in Figure~\ref{fig:crossings}. The proof uses only the independence
of the two rows at a finite crossing and the nonvanishing of the
three-row determinants. It therefore also applies over the coefficient
field of Section~\ref{sec:05}.

% Schematic local-coordinate axes and standard monomials for
% Lemma \ref{lem:crossing-ideal}. Filled dots denote nonzero basis classes.

\FloatBarrier
\subsection{The common component at infinity}\label{subsec:common-component}

Any common curve must meet each projective supporting line.
Away from crossings at least one gradient numerator is nonzero
on that line, and Lemma~\ref{lem:crossing-ideal} excludes finite
crossings. Thus a common curve can meet each support only at its
point at infinity. The restrictions below also control the order
of contact.

\begin{lemma}\label{lem:gradient-gcd}
Write $N_h=Z^e M$ with $Z\nmid M$. Then $e\le1$, and
\[
 F_X=Z^eG,\qquad F_Y=Z^eH,
\]
where $G,H$ are nonzero coprime forms of degree $d=m-e>0$.
\end{lemma}

\begin{proof}
The restriction of each gradient numerator is
\begin{equation}\label{eq:gradient-line}
 F_s\equiv a_{is} N_h\prod_{j\ne i}L_j\pmod{L_i}
 \qquad(s=X,Y),
\end{equation}
where $a_{iX},a_{iY}$ are the two components of $a_i$.
For every $i$ at least one restriction is nonzero by
\eqref{eq:apex-line}. For each $s$ there is a nonzero restriction
since adjacent rows span the plane. Thus neither form vanishes
identically, and no $L_i$ is a common divisor.

Suppose $Q$ is a common irreducible factor. It is homogeneous, since
the lowest and highest nonzero degrees each add under multiplication.
On each projective line $L_i=0$ it restricts to a nonzero binary form
of its own degree. By \eqref{eq:apex-line} and \eqref{eq:gradient-line}
this restriction is a product, up to a scalar, of restrictions of
other lines, each with exponent at most two. A factor from a finite
crossing would make $Q$ vanish there, contrary to
Lemma~\ref{lem:crossing-ideal}. Indeed its affine germ would divide
both generators of one of the two displayed local ideals.

A line has at most one parallel partner, since no three concur at
infinity. The partner restricts to a nonzero multiple of $Z$ on
that line. It follows that $\deg Q\le2$ and
\[
 Q\equiv c_i Z^{\deg Q}\pmod{L_i}\qquad(c_i\ne0).
\]
If some line has no parallel partner there can be no such $Q$.
Otherwise evaluating at successive adjacent crossings, all finite,
gives $c_i=c_{i+1}$ for every $i$. Denote this common value by $c$.
Every $L_i$ divides $Q-cZ^{\deg Q}$, hence so does $D_h$.
Since $\deg Q\le2<n$, this forces $Q=cZ^{\deg Q}$. Thus $Z$ is
the only possible common irreducible factor up to scale.

To determine the exponent, observe first that $Z^e$ divides both
forms because the two derivatives hold $Z$ fixed. On each line,
\eqref{eq:apex-line} has at most one factor proportional to the
restriction of $Z$, with exponent one. Thus $e\le1$. Removing
$Z^e$ from the gradients gives $G=D_h\partial_XM-M\partial_XD_h$
and the analogous formula for $H$. Euler's identity gives
\[
 XG+YH=-(3+e)MD_h-Z(D_h\partial_ZM-M\partial_ZD_h).
\]
The right side is nonzero modulo $Z$, because $Z$ divides neither
$M$ nor any $L_i$. This exhausts all common factors.
\end{proof}

\subsection{Independent conditions at the crossings}\label{subsec:jet-count}

We count the conditions independently of any assumption about the
length of $A_P$. After removing $Z^e$, coprimality determines the
dimension in high degree. We then compute how many dimensions are
already accounted for by the crossings.

Let $S=\Q[X,Y,Z]$ with $S_j$ its homogeneous component of degree $j$.
For $j\ge 2d$ the space
\[
 Q_j=S_j/(GS_{j-d}+HS_{j-d})
\]
has dimension $d^2$. In fact, coprimality implies that every relation
$GU+HV=0$ in this degree has $(U,V)=(HW,-GW)$ with
$W\in S_{j-2d}$. Hence
\begin{equation}\label{eq:graded-count}
 \dim_{\Q} Q_j
 =\binom{j+2}{2}-2\binom{j-d+2}{2}+\binom{j-2d+2}{2}=d^2 .
\end{equation}

For each pair of lines take homogeneous coordinates $u=L_i,v=L_l,T$,
where $T$ completes them to a rational basis of linear forms.
In the chart $T=1$ the crossing is at $u=v=0$. We will use either the
residue field $\Q$ or the algebra
\[
 J_{il}=\Q[u,v]/(u^2,v^2)
\]
as a target for restriction to this chart followed by projection.
A form nonzero at the crossing maps to a unit in either target, since
the ideal $(u,v)$ in $J_{il}$ has cube zero. At a finite crossing we
can take $T=Z$ and use the local quotient in
Lemma~\ref{lem:crossing-ideal}. Both $G,H$ map to zero there.

A crossing at infinity comes from a parallel, hence nonadjacent, pair.
The restriction formula gives $N_h\in(u,v)$ in the homogeneous ring.
Writing $N_h=uA+vC$ and $D_h=uvW$ shows by
\eqref{eq:mixed-cancel}, now for homogeneous polynomials and the
ambient partials, that $F_X,F_Y\in(u^2,v^2)$. If $e=0$ we may
therefore use $J_{il}$ at this crossing as well. This gives a
quotient of the local intersection algebra, sufficient for the bound.

If $e=1$, both $\partial_Z F_X$ and $\partial_Z F_Y$ vanish at
the crossing because the original forms belong to $(u,v)^2$.
Differentiating $F_X=ZG$ and $F_Y=ZH$ shows that $G,H$ vanish
at the crossing. Here we use just the residue field, avoiding
division by $Z$ in the local ring at infinity. We thus count three
fewer conditions per parallel pair, but the drop in degree of both
equations reduces the ambient dimension by $m^2-(m-1)^2=4n-9$.

\begin{lemma}\label{lem:residual-kernel}
For $j\ge\max\{2d,2n-2\}$ the product of the preceding restriction
maps induces a surjection from $Q_j$ onto the direct product of the
chosen targets. Its kernel has dimension at most $B(n)$ and contains
every class represented by a multiple of $D_h^2$.
\end{lemma}

\begin{proof}
The maps descend by the vanishing just proved. To prescribe the
component at a single pair $\{i,l\}$ use the separator
\[
 E_{il}=\prod_{r\notin\{i,l\}}L_r^2 .
\]
Its image is a unit at that pair and zero at every other pair, since
each other pair contains at least one of the squared factors.
Multiply the desired component by the inverse of the image of
$E_{il}$. Represent the result by a linear combination of
$1,u,v,uv$ and homogenize it with $T$ to degree $j-(2n-4)$,
which is at least two. Multiplying by $E_{il}$ gives a lift in
degree $j$ supported on the chosen component. Summing such lifts
proves surjectivity. The factor $D_h^2$ kills every target.

Let $p$ count parallel pairs. Since each line has at most one partner,
$2p\le n$. There are $n$ adjacent crossings and
$n(n-3)/2$ remaining crossings. Subtracting the respective target
dimensions gives the kernel dimensions in Table~\ref{tab:scheme-count}.
For $n\ge4$, $4n-9\ge 3n/2\ge 3p$. For $n=3$ the numerator is a
nonzero constant, $p=e=0$, and the dimension left after imposing the
three residue conditions is one.
\end{proof}

% Entries follow from the graded dimension and the targets of Lemma
% \ref{lem:residual-kernel}, with e=p=0 in the generic column.
\begin{table}[htbp]
\centering
\small
\caption{The dimension count for $j\ge\max\{2d,2n-2\}$ and $m=2n-4$.
The two right columns allow arbitrary rational polygons with $p$
parallel pairs and common factor $Z^e$. The kernel bounds the valid
length. For independent rows, $p=e=0$ and the bound is exact by
Proposition~\ref{prop:generic-length}.}
\label{tab:scheme-count}
\begin{tabular}{@{}lrrr@{}}
\toprule
 & Generic & $e=0$ & $e=1$\\
\midrule
Ambient quotient & $m^2$ & $m^2$ & $(m-1)^2$\\
Adjacent targets & $n$ & $n$ & $n$\\
Other finite targets & $2n(n-3)$ & $2n(n-3)-4p$ & $2n(n-3)-4p$\\
Targets at infinity & $0$ & $4p$ & $p$\\
\midrule
Kernel & $B(n)$ & $B(n)$ & $B(n)-(4n-9)+3p$\\
\bottomrule
\end{tabular}
\end{table}

The kernel need not have the same dimension as $A_P$. For the
square in Example~\ref{ex:square-length}, $N_h=2Z$ and $p=2$,
so Table~\ref{tab:scheme-count} gives a kernel of dimension
$4-7+6=3$, whereas the valid length is one.

\FloatBarrier
\subsection{Passing to arbitrary localized elements}\label{subsec:lifts}

To use the kernel bound we need only lift a finite list at a time.
Clearing denominators puts the list in a common polynomial ring.
Multiplication by $D_h^2$ then forces every lift into the kernel
without losing any linear independence on the valid open.

\begin{proof}[Proof of Theorem~\ref{thm:uniform-length}]
Take any $B(n)+1$ elements $\alpha_i$ of $A_P$. There exist a common
$q\ge0$ and polynomials $p_i\in\Q[X,Y]$ whose images in $A_P$ are
$(ND)^q\alpha_i$, obtained by clearing all denominators at once.
Choose $t$ at least as large as the degrees of the nonzero $p_i$
and large enough that $j=t+2n\ge\max\{2d,2n-2\}$. Homogenize all
$p_i$ to degree $t$ using $Z$, with the zero lifts allowed, obtaining
forms $P_i$. The classes of $D_h^2P_i$ belong to the same kernel
of Lemma~\ref{lem:residual-kernel}. Thus
\[
 \sum_i c_i D_h^2P_i=GU+HV
\]
for some $c_i\in\Q$, not all zero, and some forms $U,V$.
Set $Z=1$ and pass to $A_P$. The dehomogenizations of $G,H$ are
exactly $g,h$, so
\[
 D^2(ND)^q\sum_i c_i\alpha_i=0.
\]
The common multiplier is a unit in $A_P$. Cancelling it gives
a nontrivial rational dependence.

This argument applies even if one starts without a finite spanning
set. Choosing vectors successively outside their predecessors' span
must stop by the time $B(n)$ vectors have been chosen. This proves
finite dimensionality and the upper bound. The evaluation in
\eqref{eq:minimum-valid} gives a unital map to $\R$, so $A_P\ne0$.
\end{proof}

After scalar extension to $\C$, the dimension is the sum of the
lengths of all valid local rings, with any nilpotents included.
Over $\Q$ each local length is weighted by its residue degree.
How much of this dimension is visible in the coordinates of
one prescribed point, and how much remains in its value?

\section{Equality at a specified polygon}\label{sec:06}

Fix a rational polygon $P$ with $n$ extreme vertices, a positive
cycle and a rational interior origin $o$. Multiplication by the area
element $v_P$ on $A_P$ records all valid critical values with their
multiplicities. The powers of $v_P$ may span only a proper subalgebra.
Evaluating at the real minimizer sends this subalgebra onto the
value field and the whole algebra onto the coordinate field. These
two images let us determine when the minimum has as many conjugates
as the length bound permits.

\subsection{The evaluation image}\label{subsec:evaluation}

\begin{proposition}\label{prop:point-image}
Evaluation at $w_P=z_P-o$ induces a unital homomorphism
$e:A_P\to\R$ with
\[
 e(A_P)=K_P,\qquad e(v_P)=V(P),\qquad e(\Q[v_P])=K_V.
\]
In particular, for $L=\dim_{\Q}A_P$,
\begin{equation}\label{eq:both-degrees}
 \Q\subseteq K_V\subseteq K_P,\qquad
 1\le\delta(P)\le\eta(P)\le L\le B(n).
\end{equation}
If $\delta(P)=B(n)$ then $K_P=K_V$.
\end{proposition}

\begin{proof}
By \eqref{eq:minimum-valid} the evaluation on the polynomial ring
kills $g,h$ and carries $s=ND$ to a nonzero real number. It therefore
extends uniquely from the quotient to the localization, with
\[
 e\bigl(\overline q/\overline s^{\,k}\bigr)
       =q(w_P)/s(w_P)^k.
\]
Indeed any extra power of $s$ used in an equality of fractions can be
cancelled after evaluation. Theorem~\ref{thm:uniform-length} gives
finite dimension for $A_P$ and hence for its image. That image is
a domain, so multiplication by any nonzero element is injective
and therefore surjective. Taking a preimage of one gives the inverse.

This field contains both components of $w_P$, the images of $X,Y$.
Conversely the formula for fractions puts it inside the field generated
by these two components. Adding back the rational coordinates of $o$
identifies the latter field with $\Q(x_P,y_P)=K_P$.
Since $Dv_P=N$, evaluation gives $e(v_P)=V(P)$. The image of
$\Q[v_P]$ is $\Q[V(P)]$, again a finite-dimensional domain and hence
the field $K_V$. Taking dimensions proves \eqref{eq:both-degrees}.
If the outer upper bound is attained by $\delta(P)$, the inclusion
of the two fields is an inclusion of spaces of equal dimension.
\end{proof}

Thus every scalar maximizer of degree $B(n)$ recovers the minimizing
point over its value field, regardless of how the polygon was obtained.
This conclusion uses the inclusion in \eqref{eq:both-degrees}.
Equality of the degrees of two arbitrary fields would give no such
identification.

\subsection{A polynomial test for the real minimum}\label{subsec:charpoly}

The evaluation map depends on the minimizing point. To test equality
without finding that point, consider multiplication by $v_P$ on the
\emph{whole} space $A_P$. Denote this operator by $m_{v_P}$ and put
\begin{equation}\label{eq:special-charpoly}
 F_P(T)=\det(TI-m_{v_P})\in\Q[T].
\end{equation}
This characteristic polynomial belongs to the specified input $P$.
It is monic of degree $L$ and independent of the rational basis,
since conjugation leaves the determinant unchanged.
To see which roots are counted, extend
scalars to an algebraic closure $\overline{\Q}$ and write the
resulting finite algebra as the product of its local rings at
the valid points $\xi$. On a local factor the image of $v_P-f(a,\xi)$
belongs to the maximal ideal, which is nilpotent. Thus multiplication
on this factor is a scalar plus a nilpotent endomorphism. Writing
$\lambda_\xi$ for the dimension of the factor gives
\begin{equation}\label{eq:eigenvalue-length}
 F_P(T)=\prod_\xi (T-f(a,\xi))^{\lambda_\xi}.
\end{equation}
This is the multiplication eigenvalue formula
\cite[Theorem~1.2 and (1.2)]{CoxEigenvalue}, with the monic sign
convention. A repeated factor can come from length at a point or from
agreement of values at different points.

\begin{proposition}\label{prop:equality-test}
For every such presentation of $P$ the following are equivalent.
\begin{enumerate}[label=\textup{(\roman*)}]
\item $\delta(P)=B(n)$.
\item $L=B(n)$, the algebra $A_P$ is a field, and $\Q[v_P]=A_P$.
\item $F_P$ is irreducible over $\Q$ and $\deg F_P=B(n)$.
\end{enumerate}
\end{proposition}

\begin{proof}
Set $C_P=\Q[v_P]$ and $c=\dim_\Q C_P$. We can reach $K_V$ either
by evaluating all of $A_P$ and taking the field generated by the
value, as in \eqref{eq:both-degrees}, or by forming $C_P$ first
and then evaluating. In the latter order Proposition~\ref{prop:point-image}
gives
\[
 \delta(P)\le c\le L\le B(n).
\]
Under (i) this chain and \eqref{eq:both-degrees} force
$c=\eta(P)=L=B(n)$. The surjection $A_P\to K_P$
then has trivial kernel, so $A_P$ is a field. As $c=L$, we obtain
$C_P=A_P$. Conversely under (ii) the kernel of the unital evaluation
is a proper ideal of a field, hence zero. Its image is
$e(C_P)=K_V$, which now has dimension $B(n)$.

To compare (i) and (iii), we follow polynomial relations through
these operations. By Cayley--Hamilton, $F_P(m_{v_P})=0$. Applying
this identity to
$1$ gives $F_P(v_P)=0$ and applying $e$ gives $F_P(V(P))=0$.
Let $\mu_{v_P},\mu_{V(P)}$ denote the least-degree monic annihilators
of the indicated elements. Division with remainder gives
\[
 \mu_{V(P)}\mid\mu_{v_P}\mid F_P,\qquad
 \deg\mu_{V(P)}=\delta(P),\qquad\deg\mu_{v_P}=c.
\]
Indeed the powers of an element up to one less than its minimal
degree span its generated algebra by division and are independent
by minimality. Since $V(P)$ lies in a field, $\mu_{V(P)}$ is
irreducible. Under (i), monicity and the bound on $L$ force
$F_P=\mu_{V(P)}$, giving (iii). Under (iii) the same identity
follows since $\mu_{V(P)}$ is a divisor of positive degree.
\end{proof}

This proves the equivalences of Theorem~\ref{thm:B}. The entire polynomial
$F_P$ is independent of the starting vertex and the rational interior origin.

Moving the origin to $o+d$ replaces each slack by
$\ell_i(w'+d)/\ell_i(d)$, where $w'=w-d$. Thus the translated
$N,D$ acquire the same nonzero rational factor $\prod_i\ell_i(d)^{-1}$
and $g,h$ its square. Translation therefore identifies the localized
algebras and intertwines multiplication by their area elements.

For a triangle $B(3)=1$, so all three
conditions always hold. For larger $n$, even a squarefree polynomial
of degree $B(n)$ may have several rational irreducible factors.
The existence of the real evaluation is what allows the test to
refer to the minimum without selecting a root of $F_P$.

\subsection{Two accounts of the loss in degree}\label{subsec:loss}

\begin{proposition}\label{prop:degree-loss}
With the notation above, the scalar shortfall is given by either line
of the following identity, with all dimensions over $\Q$.
\begin{equation}\label{eq:two-losses}
\begin{aligned}
 B(n)-\delta(P)
 &= (B(n)-L)+\dim\ker e+\bigl(\eta(P)-\delta(P)\bigr)\\
 &= (B(n)-L)+(L-c)+\dim\ker(e|_{C_P}).
\end{aligned}
\end{equation}
All terms on the right are nonnegative.
\end{proposition}

\begin{proof}
Rank--nullity for $e$ and its restriction gives
$L-\eta(P)=\dim\ker e$ and $c-\delta(P)=\dim\ker(e|_{C_P})$.
Substitute these into the two lines and use the two chains of
dimension inequalities.
\end{proof}

The common term $B(n)-L$ measures the shortfall in valid length
before we select any point. The first line then measures what we
lose by evaluating at the minimizing point. Every nilpotent belongs
to $\ker e$,
and a nontrivial product decomposition over $\Q$ forces a nonzero
kernel, since one of the complementary idempotents must map to zero.
In fact injectivity is equivalent to $A_P$ being a field. The final
term of that line detects a proper inclusion $K_V\subsetneq K_P$.

The second line asks first whether powers of $v_P$ span $A_P$.
Two different maps from $A_P$ to a common extension field agreeing
on $v_P$ would agree on $C_P$, proving $c<L$. Distinct valid points
with equal values give just such maps, since their coordinates
distinguish them. The last term of the second line measures the
remaining loss on evaluation of the generated algebra. The two lines
require no ordering of $c$ and $\eta(P)$. They give tests for
obstructions without asserting that every obstruction occurs.

\begin{example}\label{ex:square-length}
Take $P=[-1,1]^2$ and $o=0$. The rows in order are $(1,0),(0,1)$,
$(-1,0),(0,-1)$. Formula~\eqref{eq:polar-row-area} gives
\[
 N=2,\qquad D=(1-X^2)(1-Y^2),\qquad
 g=4X(1-Y^2),\qquad h=4Y(1-X^2).
\]
Both factors of $D$ are units on the valid open, so the equations
generate $(X,Y)$ there. Hence $L=c=\eta(P)=\delta(P)=1$,
$F_P(T)=T-2$, and the entire loss of three occurs in the first
term. At the other extreme, the quadrilateral $W$ of
Appendix~\ref{sec:W-scalar} has value degree four and all terms in
\eqref{eq:two-losses} vanish.

A third quadrilateral illustrates a collision of values at full
length. Take the rows
$(-3,-14),(3,-14),(2,16),(-2,16)$ with $o=0$.
Their consecutive brackets are $84,76,64,76$ and the oriented
triangle determinants in increasing index order are all $120$ or
$180$, so \eqref{eq:strict-chamber} holds. Formula~\eqref{eq:polar-row-area}
gives
\[
 N=150-600Y,\qquad
 D=\bigl((1+14Y)^2-9X^2\bigr)\bigl((1-16Y)^2-4X^2\bigr).
\]
Direct substitution in \eqref{eq:valid-forms} gives $g=h=0$ at
\[
 (0,0),\qquad (0,37/112),\qquad
 (\pm\sqrt{1469}/38,13/76).
\]
The respective denominators are $1,455625/784,-900/361$ (the last
for both signs), and the values are $150,-56/675,-19,-19$.
Thus all four points are valid. They exhaust the bound $B(4)=4$,
so each has length one. The repeated root $-19$ of $F_P$ comes
entirely from two distinct points. Both lie outside the chamber
of positive slacks, since $1-16Y<0$ there. This collision occurs
away from the minimizing point. Since the algebra is reduced, the
minimal polynomial of $v_P$ is the product of the three distinct
linear factors, giving $c=3$. The origin is stationary and interior,
so $\eta(P)=\delta(P)=1$. The second line of \eqref{eq:two-losses}
now reads $3=0+1+2$. The collision costs one dimension in the
span of the powers, yet the value and coordinate fields at the
minimum are both $\Q$.
\end{example}

\subsection{Determination from the input}\label{subsec:certificate}

\begin{proposition}\label{prop:certificate}
From a finite rational generating set for $P$ one can determine
$F_P$ for a fixed choice of presentation by a finite certificate
using rational arithmetic. The certificate checks a multiplication
table, polynomial representatives of a basis and finitely many
polynomial identities. Every successful certificate gives
\eqref{eq:special-charpoly}, and one exists. In particular the
equality test of Proposition~\ref{prop:equality-test} is decidable
from the generating set.
\end{proposition}

The proof in Appendix~\ref{sec:B} keeps all multiplicities. The
two tasks are to verify that the proposed vectors span the localized
algebra and to rule out a quotient losing part of its length.
Neither test takes the minimizing point as input. We give no
estimate for the certificate size or search time. The procedure
detects full degree without classifying the lower-degree strata.
If $F_P$ has several distinct irreducible factors, factorization
alone need not identify the one containing the minimum. Positivity
suffices in the collision example above.

To construct polygons that pass the test, we next vary the supporting
rows. Theorem~\ref{thm:generic-field} gives a common open set of
parameters on which the length is maximal and the area separates
the points. To realize the maximum at a rational input we must
also secure irreducibility over $\Q$.

\section{The generic critical field and recovery of the point}\label{sec:05}

To turn the upper bound into an arithmetic maximum we need two facts
about the family before specialization. All the length in
\eqref{eq:generic-budget} must survive on the valid open, and one
critical \emph{value} must generate the field of a critical
\emph{point}. The first fact concerns the boundary of a plane
intersection. For the second we vary the supporting rows and
differentiate the critical value in two parameter directions.

Take the entries of all $n$ rows to be algebraically independent,
keeping just their cyclic indexing. Put
\[
 R=\Q[a_{ij}:0\le i<n,\ 1\le j\le 2],\qquad K=\Frac R .
\]
In particular the parameters differ from those in a family obtained
by varying offsets of a fixed matrix, as in the study of Santal\'o
patches in \cite[\S\S2 and~4]{PavlovTelenV2}. A simultaneous
translation will recover the point from its value. Independent
variation also lets us change just one row to rule out unwanted
boundary intersections. The polynomials of
Section~\ref{sec:03} now have coefficients in $R$.
The incidence ring and its projection are
\begin{equation}\label{eq:incidence-ring}
 T=\bigl(R[X,Y]/(g,h)\bigr)[1/(ND)],\qquad
 \pi:\Spec T\longrightarrow\Spec R .
\end{equation}
The regular function $f=N/D$ on $\Spec T$ is the signed area from
\eqref{eq:polar-row-area}. We impose no ordering inequalities in
\eqref{eq:incidence-ring}. In particular this definition retains the
entire valid scheme over every choice of the coefficients.

\Needspace{18\baselineskip}
\pdfbookmark[2]{Theorem 6.1. The area generates the generic critical field}{resultField}
\begin{theorem}[The area generates the generic critical field]\label{thm:generic-field}
The incidence scheme $\Spec T$ is isomorphic to a nonempty principal
open of $\A^{2n}_{\Q}$. The projection $\pi$ is dominant and generically
finite. The graph of the real interior minima over
\eqref{eq:strict-chamber} is Zariski dense in $(\Spec T)_{\R}$.
With the field structure induced by $\pi$, one has
\[
 K\otimes_R T=E:=\Frac T=K(X,Y)=K(f),
 \qquad [E:K]=B(n).
\]
Over a nonempty principal open of $\Spec R$, the entire inverse image
is finite \'etale of rank $B(n)$, and $f$ separates the points of each
geometric fiber. This open meets the strict real chamber. At every
real tuple in their intersection, the minimum polar area occurs among
those $B(n)$ distinct values.
\end{theorem}

\subsection{Excluding further boundary points}\label{subsec:generic-boundary}

The crossings account for precisely the length we can afford
to lose. An additional zero at infinity or on the zero set of
the numerator would reduce the count. Both possibilities lead
to the same derivative test below.

For $n=3$ the adjoint is empty. For $n\ge4$ see also the
discussion of smoothness for a general polygon by Kohn and
Ranestad \cite[arXiv v3, Example~1.13]{KohnRanestad}. The affine
smoothness needed here has a precedent for polygons with fixed
normal fan. Telen proves that Warren's affine adjoint is smooth
for generic offsets in the deformation cone of a fixed cyclic ray
matrix \cite[Lemma~4.4, Theorem~7.11 and Corollary~7.14]{TelenAdjoints}. When $4\mid n$ the result requires that the two
alternating products of the absolute consecutive minors differ.
For independent rows this holds generically, since the two products
involve different irreducible minors and the signs of the consecutive
brackets are fixed in the chamber. Writing the inequalities as
$b_i-r_i\cdot w\ge0$ with $b_i>0$ gives $a_i=r_i/b_i$.
This normalization scales both products by the same factor and
changes the adjoint polynomial only by a nonzero scalar, as is seen
by clearing the slacks in \eqref{eq:polar-row-area}.

We give a direct argument for independent rows that also controls
transversality to the line at infinity. Work over an algebraic closure
$\Omega$ of $K$. All pair determinants
and all triangle determinants on distinct indices are nonzero.
Each is a nonzero polynomial, as seen by assigning the two standard
vectors to a pair and zero to the remaining rows. The same assignment
on a consecutive pair shows $N(0,0)\ne0$ by
\eqref{eq:apex-telescope}. Since $n\ge3$ the reversed pair does not
occur as another consecutive pair.

\begin{lemma}\label{lem:boundary}
The two forms $F_X,F_Y$ have no common projective zero on $Z=0$.
Their common affine zeros with $ND=0$ are precisely the
$\binom n2$ crossings.
\end{lemma}

\begin{proof}
At a point where exactly one line vanishes,
\eqref{eq:apex-line} makes $N_h$ nonzero and
\eqref{eq:gradient-line} excludes a common zero. At a crossing both
forms vanish since $D_h$ and its first partials vanish. There are
no triple crossings and all crossings are finite by the determinant
conditions just checked.

It remains to exclude possible zeros off $D_h=0$. We claim that
there is no projective point there satisfying
\begin{equation}\label{eq:sing-adjoint}
 N_h=\partial_X N_h=\partial_Y N_h=0 .
\end{equation}
Scale $Z$ to one when it is nonzero, so $Z$ is a constant in
$\{0,1\}$. Suppose \eqref{eq:sing-adjoint} holds at a point
$(X_0,Y_0,Z)$ with coordinates in $\Omega$.
Each partial derivation of $K$ in a row entry extends to $\Omega$.
Indeed for a root $\theta$ of a separable minimal polynomial $p$,
the required value is
\begin{equation}\label{eq:algebraic-deriv}
 \partial\theta=-p^\partial(\theta)/p'(\theta),
\end{equation}
where $p^\partial$ differentiates only the coefficients. The
derivation so defined annihilates the relation and descends to the
simple extension. Uniqueness gives compatible extensions over
algebraic towers in characteristic zero.

Differentiate $N_h(X_0,Y_0,Z)=0$ with respect to either entry of
$a_0$. The derivatives of $X_0,Y_0$ are multiplied by the two
vanishing spatial derivatives. Thus both coefficient derivatives
of $N_h$ vanish at the point. With $b=0$ in \eqref{eq:apex-form},
$N_h$ is affine in the two entries of $a_0$, since no product in
that expression involves $L_0$. Consequently replacing $a_0$ by
\emph{any} row in $\Omega^2$ still gives zero at the same point.

Now $(X_0,Y_0)\ne(0,0)$, as the only possible exception would be
the affine origin, where $N$ is nonzero. Choose a new $a_0$ on
the line
\[
 a_0\cdot(X_0,Y_0)=Z
\]
and off the line through $a_{n-1},a_1$. This is possible since neither
neighbor satisfies the displayed equation. Only the new $L_0$ vanishes
at the point, and its neighboring triangle determinant is nonzero.
The polynomial identity \eqref{eq:apex-line} makes the new $N_h$
nonzero there, a contradiction. This proves the claim.

Finally at $Z=0$, Euler's identity yields
$XF_X+YF_Y=-3N_hD_h$. Off $D_h=0$, a common zero at infinity would
therefore force $N_h=0$ and then both spatial derivatives to vanish.
An affine common zero off the poles with $N=0$ would likewise satisfy
\eqref{eq:sing-adjoint}. This proves both assertions.
\end{proof}

\subsection{The exact affine length}\label{subsec:generic-length}

\begin{proposition}\label{prop:generic-length}
Over $K$, the full affine quotient $K[X,Y]/(g,h)$ has dimension
$m^2$, where $m=2n-4$. Its localization at $ND$ has dimension $B(n)$.
\end{proposition}

\begin{proof}
The restrictions of $F_X,F_Y$ to $Z=0$ are relatively prime binary
forms by Lemma~\ref{lem:boundary}. Both are nonzero, since a
single binary form of positive degree has a projective zero over
$\Omega$. It follows that $F_X,F_Y$ are relatively prime as well.
A common homogeneous factor of positive degree would either vanish
identically at infinity or restrict to a common factor there.

For completeness, the graded count computes the full affine length
here because the ideal $(F_X,F_Y)$ is saturated with respect to $Z$.
In fact, if $ZP=UF_X+VF_Y$, reduction modulo $Z$ writes
$(U,V)$ modulo $Z$ as a multiple of $(-F_Y,F_X)$ by coprimality
of the binary forms. Subtract a lift of this syzygy, then cancel $Z$.
Iterating proves saturation.

Use \eqref{eq:graded-count} over $K$ with $d=m$ for the pair
$F_X,F_Y$. Setting $Z=1$ embeds the degree-$j$ graded quotient
into $K[X,Y]/(g,h)$. To see injectivity, homogenize an affine
ideal relation to a common degree at least $j$, padding both
coefficient polynomials with powers of $Z$ as needed. Homogeneous
forms of that degree are determined by their values as polynomials
at $Z=1$. The resulting relation puts a power of $Z$ times the
original form in $(F_X,F_Y)$, so saturation proves the assertion.
The images for successive $j$ are nested by multiplication by $Z$.
They have constant dimension $m^2$ for $j\ge2m$ and exhaust the
affine quotient, giving its dimension.

A finite algebra over a field is the product of its Artinian local
rings. Localization deletes exactly the factors in which $ND$ is in
the maximal ideal, since there it is nilpotent, and keeps the other
factors unchanged. By Lemma~\ref{lem:boundary} the deleted factors
are the crossings, each rational over $K$ as it solves two independent
linear equations over $K$. Lemma~\ref{lem:crossing-ideal} gives the
local lengths one and four. Their subtraction is precisely
\eqref{eq:generic-budget}.
\end{proof}

\subsection{The incidence chart}\label{subsec:moment-chart}

Even a reduced scheme of length $B(n)$ could consist of several
Galois orbits. We prove irreducibility by parametrizing the total
incidence scheme. In the moving polar coordinates, stationarity
simply centers the first moment at zero. Translation then eliminates
both equations.

For a cyclic tuple $q$ define its signed area and first moment by
\[
 H(q)=\frac12\sum_i[q_i,q_{i+1}],\qquad
 M(q)=\frac16\sum_i[q_i,q_{i+1}](q_i+q_{i+1}).
\]
These polynomial expressions satisfy
\begin{equation}\label{eq:moment-translation}
 H(q+u)=H(q),\qquad M(q+u)=M(q)+H(q)u
\end{equation}
for common translation by $u$. For real tuples forming a strictly
convex polygon around zero and small $u$, triangulation from zero
computes the two expressions as the area and the integral of position.
This proves the identities on a nonempty Euclidean open set of pairs
$(q,u)$ and hence as polynomial identities over $\Q$.

The coordinate change $q_i=a_i/\ell_i(w)$ has inverse
$a_i=q_i/(1+q_i\cdot w)$ since $1+q_i\cdot w=1/\ell_i(w)$.
At fixed rows, differentiation in the direction $u$ of $w$
gives $\partial_u q_i=q_i(q_i\cdot u)$. Therefore
\begin{equation}\label{eq:moment-gradient}
 f=H(q),\qquad \nabla_w f=3M(q).
\end{equation}
The ideal of \eqref{eq:incidence-ring} in the changed coordinates
is generated by the two components of $M(q)$. This follows directly
from \eqref{eq:moment-gradient} since $D^2$ is invertible. The
remaining open conditions are $H(q)\ne0$ and $1+q_i\cdot w\ne0$
for all $i$.

Centering seems to discard the very point we wish to recover.
We can store it as the centroid of a translated tuple. For this
coordinate construction alone we identify the plane with its
dual by the chosen coordinate bases, so the column of $w$ can
also serve as a translation vector in the dual plane.
Set $s_i=q_i+w$. Equations \eqref{eq:moment-translation} give
$M(s)=H(s)w$. Conversely the formulas
\begin{equation}\label{eq:moment-inverse}
 w=\frac{M(s)}{H(s)},\qquad q_i=s_i-w,\qquad
 a_i=\frac{q_i}{1+q_i\cdot w}
\end{equation}
are regular on the principal open of $\A^{2n}_{\Q}$ given by
\[
 H(s)\prod_i\bigl(H(s)^2+(H(s)s_i-M(s))\cdot M(s)\bigr)\ne0.
\]
In fact each factor in parentheses is $H(s)^2(1+q_i\cdot w)$.
The formulas give $M(q)=0$ and invert the original map. All
calculations are identities of regular functions with invertible
denominators. They establish the scheme isomorphism, including the
defining ideals.

This open is nonempty because any real tuple in the chamber has
an interior minimum by Lemma~\ref{lem:polar-minimum}, giving a
point of the incidence scheme. Hence $\Spec T$ is smooth,
geometrically integral and of dimension $2n$. The projection of
the graph of these real minima contains the entire real chamber,
which is Zariski dense in the parameter space. Thus $\pi$ is
dominant. The closure of the graph inside $(\Spec T)_{\R}$
has dimension at least $2n$ by dominance, so it equals the whole
irreducible scheme.

In particular $R\to T$ is injective. Via this map $K\otimes_R T$
is a localization of a domain, and by Proposition~\ref{prop:generic-length}
it has finite dimension $B(n)$ over $K$. It is a field since every
injective multiplication by a nonzero element is then surjective.
Consequently it is $\Frac T$, which is generated over $K$ by
$X,Y$ by \eqref{eq:incidence-ring}. The projection in this argument
is the map recovering the $a_i$ in \eqref{eq:moment-inverse}.
Fixing the new coordinates $s_i$ would give a different fiber.

\subsection{Differentiating the critical value}\label{subsec:value-differential}

For a fixed finite set, differentiating a characteristic polynomial
in the coefficients of a variable affine form can encode the
coordinates of its points \cite[Lemma~3.1]{JKSS}. Here the
function whose value is prescribed is the area itself, and the
set on which we evaluate it changes with the rows.
Related inverse-gradient identities occur in the multiplicative
Legendre transform of Etingof, Kazhdan and Polishchuk
\cite[arXiv v2, \S3.3, Proposition~3.5(i)]{EKP} and in Klartag's
recovery of a Santal\'o point from a Legendre transform
\cite[arXiv v2, p.~23, before Proposition~6.3]{Klartag}.
Here we use such an identity over the generic critical field.

The point field could still be larger than the value field. To
recover the coordinates, we compute the response of the area to a
common displacement of the supporting rows. The critical point moves
as well, but its velocity drops out of the derivative.
Indeed, to first order the polar vertices undergo a common
translation, a linear deformation and a variation of the polar
center. Only the trace of the linear deformation survives in
the area.

Let $u\in\Q^2$. Vary all the rows in the same direction by taking
the derivation $\partial$ of $K$ with $\partial a_i=u$ for every $i$.
Extend it to $E$ as in \eqref{eq:algebraic-deriv}. In particular
$\partial f\in K(f)$ because the formula for $\partial f$ uses
only $f$ and coefficients in $K$. More explicitly, for its minimal
polynomial $p$ we have $\partial f=-p^\partial(f)/p'(f)$, with
$p'(f)\ne0$ by separability. Write $t=u\cdot w$.
Differentiating $q_i$ now includes the change in $w$ and gives
\begin{equation}\label{eq:row-differential}
 \partial q_i=u+(uw^{\mathsf T}+tI)q_i
               +q_i\bigl(q_i\cdot(\partial w+tw)\bigr),
\end{equation}
where vectors are written as columns. Indeed,
$\partial\ell_i=-t-a_i\cdot\partial w$ and $1/\ell_i=1+q_i\cdot w$.

\Needspace{10\baselineskip}
In the differential of $H(q)$ the first term of
\eqref{eq:row-differential} contributes zero by translation
invariance. A common linear variation $Lq_i$ contributes
$\tr(L)H(q)$, by differentiating the determinant of each pair.
Here $\tr(uw^{\mathsf T}+tI)=3t$. The last term contributes
$3M(q)\cdot(\partial w+tw)$ by the computation in
\eqref{eq:moment-gradient}, and stationarity kills it. Hence
\begin{equation}\label{eq:value-recovery}
 \partial f=3(u\cdot w)f,\qquad
 u\cdot w=\frac{\partial f}{3f}\in K(f).
\end{equation}
This uses the exclusion of zero values. Taking the two coordinate
directions proves $E=K(X,Y)=K(f)$. Thus the relative change
in area in each direction gives three times the corresponding
coordinate. This recovery uses the variable rows as parameters.
After specialization to rational numbers the derivations of
\eqref{eq:value-recovery} are no longer available.

\subsection{One open for the whole fiber}\label{subsec:generic-open}

A chart obtained by discarding a locus in the incidence scheme
might omit the real minimum. We must arrange that every exclusion
is made downstairs, in the row space.

\begin{proof}[Conclusion of the proof of Theorem~\ref{thm:generic-field}]
Let $p(U)$ be the monic minimal polynomial of $f$ over $K$.
It has degree $B(n)$ and is separable. The $K$-embeddings of $E$
in $\Omega$ take $f$ to its $B(n)$ distinct roots. These embeddings
are precisely the geometric points of the generic fiber, by
\eqref{eq:incidence-ring} and $K\otimes_R T=E$.

Express $X,Y,(ND)^{-1}$ in $E$ as polynomials in $f$ over $K$.
Choose $\gamma\in R\setminus\{0\}$ clearing all their coefficient
denominators, those of $p$, and those in a B\'ezout identity
for $p,p'$. The expressions hold in $T[1/\gamma]$ because this
ring embeds in $E$. Thus evaluation at $f$ induces
\[
 R[1/\gamma][U]/(p)\ \xrightarrow{\ \sim\ }\ T[1/\gamma].
\]
Surjectivity follows from the three expressions. For injectivity,
divide by the monic polynomial $p$ and use its minimality over
$K$ on the remainder. The left side is finite free of rank $B(n)$,
and $p'$ is invertible in it. This proves the asserted finite
\'etale statement. In each geometric fiber $f$ corresponds to $U$
and hence separates all points. Only a polynomial in the
\emph{parameters} has been inverted.

The nonzero polynomial $\gamma$ cannot vanish on the entire strict
real chamber. At every tuple of that chamber where $\gamma\ne0$,
\eqref{eq:minimum-valid} puts the actual minimum among the distinct
values of the complex fiber.
\end{proof}

\subsection{The fixed logarithmic count}\label{subsec:log-count}
Readers interested in attainment can continue directly to
Section~\ref{sec:07}. The following alternative count explains
why a logarithmic formula applies even though the polar weights
are prescribed.

The boundary checks also allow us to deduce the generic localized
length from Catanese, Ho\c{s}ten, Khetan and Sturmfels
\cite[Theorem~5 and Corollary~6]{CataneseEtAlML}. Embed $K$ in $\C$ by choosing
algebraically independent complex row entries and view $f=Z^3N_h/D_h$
on $\PP^2$. For $r=n-3>0$ the adjoint
is smooth and meets infinity transversely by the exclusion of
\eqref{eq:sing-adjoint} off the supports. On the supports its only
intersections are simple restriction zeros at the nonadjacent
crossings, all finite. Each such crossing is therefore an ordinary
triple point of the boundary. For $r=0$ the adjoint is empty.

Blow up each triple point once. The exceptional order of $f$ is
$1-1-1=-1$. The orders on the strict transforms of infinity, the
adjoint when present and the supports are respectively $3,1,-1$.
Thus the reduced divisor of zeros and poles has simple normal
crossings and comprises the entire boundary. It meets every complete
curve because the complement $\{ND\ne0\}\subset\A^2$ is affine.
The cited theorem now counts the zeros of $\dd f/f$ with multiplicity
by the top logarithmic Chern number for these \emph{fixed} exponents.

On a surface this number equals the Euler characteristic of the
complement. Indeed, writing $\mathcal D=\sum_i C_i$ for the reduced boundary
on the blown-up surface $S$, the cited corollary gives
\[
\begin{aligned}
 \int_S c_2\bigl(\Omega^1_S(\log\mathcal D)\bigr)
 &=\int_S c_2(S)+\sum_i (K_S+C_i)\cdot C_i
                +\sum_{i<j} C_i\cdot C_j\\
 &=\chi(S)-\sum_i\chi(C_i)+\sum_{i<j}\#(C_i\cap C_j)
\end{aligned}
\]
by Gauss--Bonnet and adjunction, with $K_S$ the canonical class.
The last line is $\chi(S\setminus\mathcal D)$ by inclusion--exclusion.
Compute this characteristic in the original affine plane. The $n$ lines
leave Euler characteristic $1-n+\binom n2$. The smooth projective
adjoint has Euler characteristic $r(3-r)$ by adjunction and loses
$r$ points at infinity and $nr/2$ distinct crossings. Thus the count is
\[
 1-n+\binom n2-\bigl(r(2-r)-nr/2\bigr)=B(n),
\]
also valid for $r=0$. This calculation depends on the generic
boundary geometry. Section~\ref{sec:04} instead controls the length
through parallelisms and degree drops.

\section{Specialization at the real minimum}\label{sec:07}

A finite \'{e}tale algebra over $\Q$ can split into several fields, even
when all its geometric values are different. To pass from the degree
in Theorem~\ref{thm:generic-field} to the degree of a real minimum, we
will preserve irreducibility. There are two choices to make in doing so.
We need a relation which can be evaluated on the minimizing branch,
and enough freedom in the specialized coefficients to impose real
inequalities. The second requirement becomes more stringent when we
prescribe a lattice corner.

\subsection{An identity before specialization}\label{sec:descent}

At a specified polygon the characteristic polynomial $F_P$
of \eqref{eq:special-charpoly} records all values with multiplicity.
Over the parameter field the monic minimal polynomial $p$ of
Section~\ref{subsec:generic-open} already has full degree.
Its coefficients, however, are rational functions of the rows.
For specialization we use a third polynomial, obtained by
clearing these denominators before evaluating anything.

Write $a$ for the $2n$ row entries, $R=\Q[a]$, $K=\Frac R$, and
$\mathscr T$ for the coordinate ring of the entire valid incidence
scheme of Section~\ref{sec:05}. In particular $R\hookrightarrow
\mathscr T\hookrightarrow\Frac\mathscr T$ are injections. Recall
that $f=N/D$ belongs to $\mathscr T$. Multiply its monic minimal
polynomial over $K$ by a common denominator and divide out the content
in the UFD $R$. This gives a polynomial
\begin{equation}\label{eq:primitive-relation}
  \mathscr F(a,T)\in R[T],\qquad
  \deg_T\mathscr F=B(n),\qquad
  \mathscr F(a,f)=0\quad\text{in }\mathscr T.
\end{equation}
Indeed, the last equality holds first in the fraction field, and the
element on its left belongs to the ring. This descent matters because
evaluation at a given row tuple and point need not extend to the
fraction field.

For any characteristic-zero field, any specialization of the rows
and any solution of the two critical equations in that field at which
$ND\ne0$, the quotient and localization give a homomorphism out of
$\mathscr T$. Thus \eqref{eq:primitive-relation} still holds, possibly
as a zero polynomial in $T$. If $a$ is rational in the strict chamber
of Proposition~\ref{prop:strict-chamber}, we can apply this statement
over $\R$ to the unique interior minimizer of
\[
 P(a)=\{p\in\R^2:a_i\cdot p\le1\ \text{for all }i\}.
\]
Consequently
\begin{equation}\label{eq:good-specialization}
 \mathscr F(a,T)\text{ irreducible over }\Q\text{ of degree } B(n)
 \quad\Longrightarrow\quad \delta(P(a))=B(n).
\end{equation}
No analytic continuation of a chosen critical point is involved.
Every root of the specialized irreducible polynomial has the same degree.

\subsection{A congruence form of Hilbert irreducibility}

An entire product progression will let us impose inequalities
and divisibility conditions \emph{after} the arithmetic choice. For the history of specialization along progressions,
including Schinzel's theorem, see Zannier
\cite[arXiv v1, p.~4]{Zannier}.
We give the thin-set argument for the form we use.

\begin{lemma}\label{lem:progression}
Let $s=(s_1,\ldots,s_d)$ be independent variables, $d\ge1$.
Suppose $G\in\Q[s][T]$ has positive $T$-degree and is irreducible
over $\Q(s)$, and $g\in\Q[s]$ is nonzero. There exist $a_0\ge1$
and $\rho\in\Z^d$ such that for every $s_*\in\rho+a_0\Z^d$ one has
$g(s_*)\ne0$ and $G(s_*,T)$ is irreducible over $\Q$ of the original
degree.
\end{lemma}

\begin{proof}
We use Serre's thin-set estimates \cite[\S\S3.1--3.3, 3.5--3.6]{SerreDarmon1991}.
First we isolate the thin exceptional set. Then we exclude each
of its finitely many pieces at a separate prime.
Restrict affine space to a principal open where $g$, the leading
coefficient and discriminant are invertible. The splitting field gives
a connected Galois cover over a possibly smaller principal open by
normalization and restriction away from the branch locus. We require
only connectedness over $\Q$, since the splitting field may have
a nontrivial constant field.
The generic Galois group acts transitively on the roots. The finite
\'{e}tale root scheme is the corresponding quotient of this cover by
a root stabilizer, shrinking the base if necessary. By
\cite[Proposition~3.3.1]{SerreDarmon1991} the rational points at which
the Galois fiber fails to be irreducible lie in a thin set. At any other
point its root quotient is connected, which is the desired
irreducibility. This is precisely the polynomial consequence in
\cite[Proposition~3.3.5]{SerreDarmon1991} after making $G$ monic
on the chosen open.

Here is why the excluded set can be avoided by a whole product
progression. By Serre's definition and his remark on irreducible
varieties \cite[Definition~3.1.1, pp.~19--20]{SerreDarmon1991},
we must avoid a proper
closed subset and finitely many images of rational points under
dominant generically finite maps of degree at least two. We can take
the sources geometrically integral. Indeed, for an integral source
which splits geometrically, its rational points lie in intersections
of conjugate components, whose images have smaller dimension. By
shrinking and adding further proper closed exceptions we may take each
map finite \'{e}tale over a principal open. Removed proper subvarieties
of the sources have nondense image since source and target have the
same dimension. We may also take a common such open~$U$.

Spread these maps out over $\Z[1/M]$ for a suitable $M>0$.
For each map $\pi:W\to U$ of degree $m$ choose a different sufficiently large
good prime $p$ splitting completely in the constant field of its
Galois closure. Such primes exist by Chebotarev. The finite-field
estimate \cite[Theorem~3.6.2]{SerreDarmon1991} gives
\[
 \#\pi(W(\mathbb F_p))\le (1-1/m!)p^d+O(p^{d-1/2}),
 \qquad \#U(\mathbb F_p)=p^d+O(p^{d-1}).
\]
The gap $p^d/m!$ dominates both error terms for large $p$.
Choose a residue vector in $U(\mathbb F_p)$ outside the image. An
integral vector with this residue gives a $\Z_p$-point of $U$.
A rational lift would give a $\Q_p$-point over it and hence, by
properness of the finite map, an integral lift. Reduction would
contradict the choice of residue. For the proper closed exception,
including the complement of $U$, take one further prime where a
nonzero polynomial vanishing on it stays nonzero at some residue
vector. Such a vector exists for large primes by the polynomial zero
bound. Combining the specified residues by the Chinese remainder
theorem gives the required class, with modulus the product of
the chosen primes. This argument needs no prime at which the
entire specialized polynomial stays irreducible modulo that prime.
\end{proof}

\subsection{Changing the scale}\label{sec:scale}
For an invertible real matrix $U$ and translation $d$ we have
\[
 (UP+d-(Uz+d))^\circ=U^{-\mathsf T}(P-z)^\circ.
\]
Indeed, evaluating a covector on $U(p-z)$ is evaluation of its
transpose pullback on $p-z$. The change of variables for area, and
the bijection of interiors, give
\begin{equation}\label{eq:covariance}
 z_{UP+d}=Uz_P+d,\qquad
 V(UP+d)=|\det U|^{-1}V(P).
\end{equation}
Thus the scalar field is unchanged for nonzero rational determinant,
and the point field is unchanged for rational invertible affine maps.
In particular any positive integer clearing all vertex denominators
of a rational polygon gives an integral polygon of the same two
degrees. Its normals at the scaled reference point are divided by
that integer.

An arithmetic progression in row space need not meet a small
ball. We can instead approach any rational center by rescaling
points of the progression. The scale changes the area by a
rational factor, preserving its degree.

\begin{proposition}\label{prop:density}
Every nonempty relatively open part of the strict real row chamber
contains rational rows $a$ for which $\delta(P(a))=B(n)$. The scalar
and joint degrees have simultaneous greatest value $B(n)$ on
$\mathcal R_n$ and on $\mathcal L_n$.
\end{proposition}
\begin{proof}
The chamber is open in the real parameter space and invariant under
common positive scaling of the rows, by the two strict determinant
tests. It is nonempty, for instance by taking the vertices of a
regular polygon around the origin as rows. In the requested open part
choose a rational tuple $c$ and $L\ge1$ with $Lc$ integral. Use
Lemma~\ref{lem:progression} on $\mathscr F$ with $g=1$. Put
\[
 t_j=\rho+a_0jLc,\qquad r_j=a_0jL,\qquad j=1,2,\ldots.
\]
Then $t_j/r_j\to c$, so eventually $t_j/r_j$ lies in the requested
open part and $t_j$ lies in the chamber. Apply
\eqref{eq:good-specialization} at $t_j$. Since
$P(t_j/r_j)=r_jP(t_j)$, equation~\eqref{eq:covariance} proves the
desired degree at $t_j/r_j$. We have used irreducibility at the
integral tuple, without assuming that the polynomial stays
irreducible at the divided tuple. Clear the vertices of any such
polygon to obtain the integral case. The bounds and equality of
fields at the extremum follow from Section~\ref{sec:06}.
\end{proof}

This density is in the real space of normalized rows. A dilation
clearing denominators gives no control of primitive edges. Even a
primitive integral edge becomes nonprimitive under integral dilation
by any factor greater than one. We next impose primitivity inside
the parameter family.

\section{Sharpness with a prescribed lattice corner}\label{sec:08}

We now impose primitivity before specialization. Two consecutive edge
vectors will form a lattice basis, and every other edge will be
primitive by construction. The additional height condition below
will control both volume and indecomposable characters in Section~\ref{sec:12}.

\Needspace{14\baselineskip}
\pdfbookmark[2]{Theorem 8.1. Full degree with a prescribed corner and height}{resultTall}
\begin{theorem}[Full degree with a prescribed corner and height]\label{thm:tall}
For every $n\ge4$ and $T>0$ there is a polygon in $\mathcal U_n$
of scalar degree $B(n)$ whose counterclockwise list begins
\[
 (0,1),\quad(0,0),\quad(1,0)
\]
and whose remaining vertices $(x_i,y_i)$ satisfy
\[
 1<x_1<\cdots<x_{n-3},\qquad y_i>T(x_i-1).
\]
\end{theorem}

The three fixed vertices remove six parameters. A direct substitution
into the generic irreducible equation could therefore lower its degree
or split it. We restore the six parameters by introducing an auxiliary
affine frame. The key point is reversibility over $\Q$. We can recover
the frame and the original vertices from the normalized facet rows
of the image, so the change of parameters preserves irreducibility.
Only the original polygon needs to satisfy the lattice conditions.

\subsection{A chain with primitive edges}\label{sec:chain}
To make the vertical increment of each chain edge congruent to one modulo
its horizontal increment, we vary the ordinates by multiples of the
product of all horizontal increments along the chain.
Put $s=n-3$, and use $2s$ integral parameters $(x_i,u_i)$ for
$1\le i\le s$. Complete the list by
$x_0=1$, $x_{s+1}=0$, $u_0=u_{s+1}=0$, and set
\begin{equation}\label{eq:chain}
 d_i=x_{i+1}-x_i,\qquad E=\prod_{i=0}^{s} d_i,\qquad
 y_i=i+s(x_i-1)+Eu_i,\qquad X_i=(x_i,y_i).
\end{equation}
Here $X_0=(1,0)$ and $X_{s+1}=(0,1)$. The proposed cycle is
\[
 p_0=(0,1),\quad p_1=(0,0),\quad p_{2+i}=X_i\quad(0\le i\le s).
\]
The point $X_{s+1}$ is the closing copy of $p_0$. For each
$0\le i\le s$, including the closing step,
\begin{equation}\label{eq:primitive-edge}
 y_{i+1}-y_i
 =1+d_i\left(s+\left(\prod_{j\ne i}d_j\right)(u_{i+1}-u_i)\right).
\end{equation}
Thus every chain difference is primitive. The two other edges
already give a basis of the lattice. We still have to make these segments edges of the hull.
The freedom to do this in \emph{every} residue class is what
will let us reserve the choice of class for irreducibility.

\begin{lemma}\label{lem:bend}
In every prescribed product residue class for the $2s$ coordinates
modulo any integer $a_0\ge1$, one can choose integral parameters
so that the cycle is strictly convex in the indicated order, $E\ne0$
and the inequalities of Theorem~\ref{thm:tall} hold.
\end{lemma}
\begin{proof}
For $x_i$ take its representative between $0$ and $a_0-1$ plus
$a_0(i+2)$. These choices give the required strict order and $E\ne0$.
Start with any prescribed representatives for the $u_i$, giving
initial ordinates $\epsilon_i$. With $q(x)=x(x-1)$ replace $u_i$
by $u_i+a_0ELq(x_i)$, where $L$ is a large positive integer.
The new ordinates are
\begin{equation}\label{eq:bend}
 y_i=\epsilon_i+a_0E^2Lq(x_i).
\end{equation}
The addition fixes all three anchors since $q(0)=q(1)=0$. It preserves
the prescribed residues of the parameters. Since $q(x_i)>0$ at each
moving vertex, one choice of $L$ suffices for all the linear lower
bounds.

For three vertices in increasing index order let the abscissas be
$r_i,r_j,r_l$. Their oriented double area increases by
\[
 a_0 E^2 L (r_j-r_i)(r_l-r_i)(r_l-r_j).
\]
This is the Vandermonde determinant obtained by taking the last
column to be $q(r)$ in the matrix of rows $(1,r,q(r))$. The product
is positive unless the first two vertices are $(0,1),(0,0)$.
In that case the oriented double area is the positive number $r_l$
regardless of $L$. Take one $L$ large enough for all triples and
all height tests. Each cyclic edge now has every other point
strictly to its left, since cyclic permutation preserves the
oriented area. This includes the closing edge. Each exposed
segment is an edge, its endpoints are extreme and there are no
other vertices.
\end{proof}

\begin{figure}[htbp]
\centering
\begin{tikzpicture}[font=\small,pt/.style={circle,fill=navy,inner sep=1.35pt}]
\begin{scope}[x=1.24cm,y=.44cm]
 \draw[navy,fill=pine!7,thick] (0,1)--(0,0)--(1,0)--(2,3)--(3,9)--cycle;
 \draw[clay,very thick] (0,1)--(0,0)--(1,0);
 \foreach \x/\y/\pos in {0/1/left,0/0/below,1/0/below,2/3/right,3/9/above}{
 \node[pt,label=\pos:{$(\x,\y)$}] at (\x,\y) {};}
 \node[pine] at (1.5,-2.25) {Initial chain};
\end{scope}
\draw[->,>=Latex,thick,pine] (4.25,2.2)--node[above,font=\footnotesize] {$+9x(x-1)$} (6.85,2.2);
\begin{scope}[shift={(7.73,0)},x=1.24cm,y=.06285714cm]
 \draw[navy,fill=pine!7,thick] (0,1)--(0,0)--(1,0)--(2,21)--(3,63)--cycle;
 \draw[clay,very thick] (0,1)--(0,0)--(1,0);
 \draw[clay,densely dashed] (1,0)--(3.03,24.36) node[right,font=\footnotesize] {$y=12(x-1)$};
 \fill[navy] (0,1) circle[radius=.65pt];
 \fill[navy] (0,0) circle[radius=.65pt];
 \node[pt,label={[xshift=4pt]above right:{$(2,21)$}}] at (2,21) {};
 \foreach \x/\y/\pos in {1/0/below,3/63/above}{
 \node[pt,label=\pos:{$(\x,\y)$}] at (\x,\y) {};}
 \node[pine] at (1.5,-15.71) {After bending ($y$ scale $\times 1/7$)};
\end{scope}
\begin{scope}[shift={(5.04,.2)},x=1.3cm,y=1.3cm]
 \draw[black!45,rounded corners=1pt] (-.84,-.42) rectangle (1.45,1.15);
 \draw[clay,line width=1.25pt] (0,1)--(0,0)--(1,0);
 \foreach \x/\y in {0/1,0/0,1/0}{\node[pt] at (\x,\y) {};}
 \node[left,font=\scriptsize] at (0,.76) {$(0,1)$};
 \node[below,font=\scriptsize] at (0,0) {$(0,0)$};
 \node[below,font=\scriptsize] at (1,0) {$(1,0)$};
 \node[anchor=west,align=left,font=\scriptsize] at (.05,.59) {Fixed\\corner};
\end{scope}
\end{tikzpicture}
\caption{The anchor triangle stays fixed under \eqref{eq:bend}.
The right panel uses a vertical scale seven times smaller. Both
moving vertices now lie above the dashed line. The inset shows the
three anchors at equal horizontal and vertical scales.
The example illustrates the edge and height constraints only.
It was chosen without an irreducibility condition.}\label{fig:bend}
\end{figure}
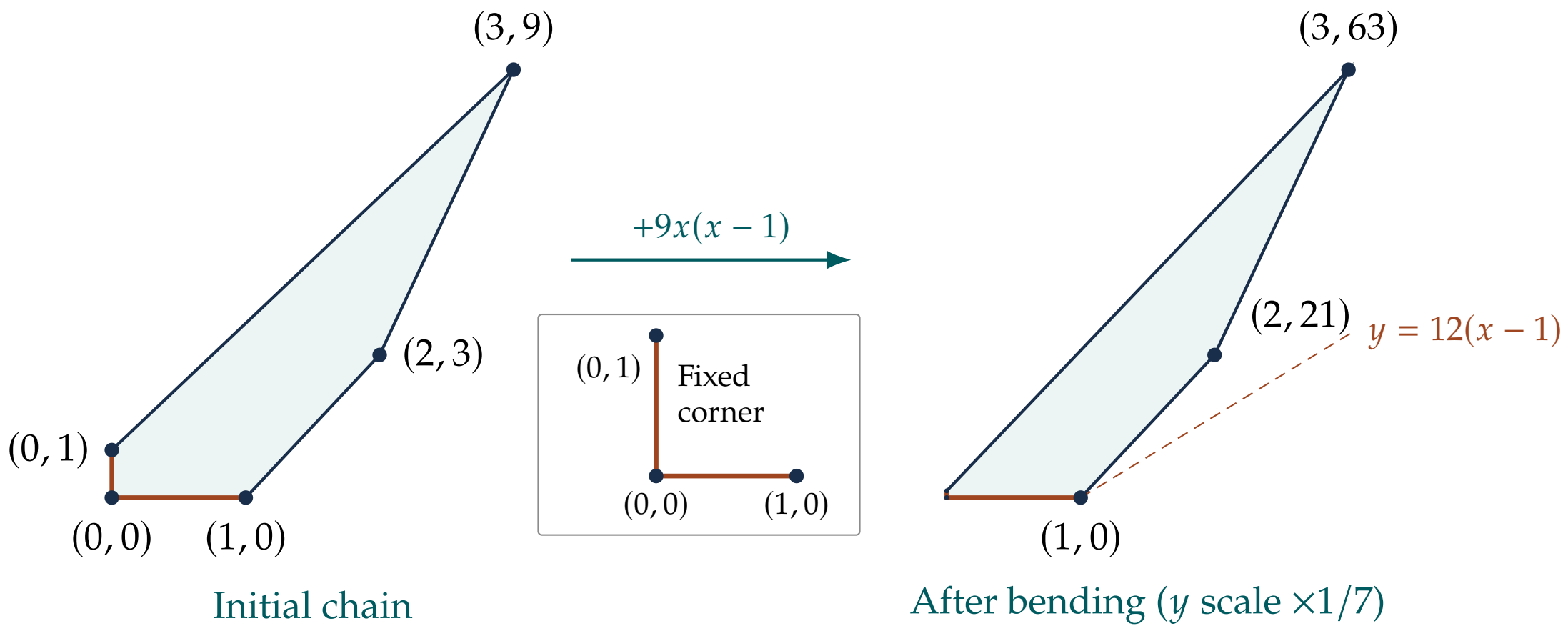

Figure~\ref{fig:bend} illustrates the bend for two moving
vertices. The fixed corner will also let us recover the affine
frame from the transformed chain.

% Bend formula with s=2, x=(2,3), u=(0,-1), E=-3. See scripts/verify.py.

\FloatBarrier

\subsection{Introducing the frame}\label{sec:frame}
Add a matrix $U$ and a column $b_0$ as six independent coordinates,
giving $2n$ parameters $\theta$ altogether. We temporarily regard
plane points as columns. Define
\[
 R_j=Up_j+b_0,\quad e'_j=R_{j+1}-R_j,\quad
 h_j=[R_j,R_{j+1}],\quad a_j(\theta)=J(e'_j)/h_j ,
\]
with indices modulo $n$. As in \eqref{eq:normal-slack}, $J$ is the
clockwise quarter-turn. Thus
$R_j\cdot J(e'_j)=[R_j,e'_j]=h_j$, and the same holds at $R_{j+1}$.
The equation $a_j(\theta)\cdot R=1$ therefore recovers the transformed
support on the open set given by
\begin{equation}\label{eq:frame-open}
 \Omega=E\det(U)\prod_j h_j\prod_j [e'_j,e'_{j+1}]\ne0.
\end{equation}

\begin{lemma}\label{lem:frame-chamber}
Every product residue class for $\theta$ modulo $a_0$ contains
a tuple satisfying \eqref{eq:frame-open} for which the original
polygon has the properties of Lemma~\ref{lem:bend}, $\det U>0$,
and $0$ lies strictly inside the transformed polygon.
\end{lemma}
\begin{proof}
Choose the original vertices first, by Lemma~\ref{lem:bend}. From
representatives $U_0,b'_0$ for the remaining parameters set
\[
 U=U_0+3a_0 K I_2,\qquad b_0=b'_0-a_0K(1,1)^{\mathsf T}.
\]
The leading coefficient of $\det U$ as a polynomial in $K$ is
$9a_0^2$. With $c=(1/3,1/3)^{\mathsf T}$, the coefficient of $K^2$
in $h_j$ is
\[
 9a_0^2[p_j-c,p_{j+1}-c]
 =9a_0^2[p_{j+1}-p_j,c-p_j]>0.
\]
Indeed $c$ is interior to the anchor triangle and thus interior to
the polygon. For sufficiently large integral $K$ the transformation
preserves orientation, the turns are nonzero and all $h_j>0$.
The last inequalities place zero on the interior side of every edge.
In particular the rows $a_j(\theta)$ are in the strict chamber
of Proposition~\ref{prop:strict-chamber}.
\end{proof}

\begin{proposition}\label{prop:frame}
The map $\theta\mapsto a(\theta)$ induces an isomorphism
$\Q(a)\simeq\Q(\theta)$ of the two rational function fields.
\end{proposition}
\begin{proof}
The forward open is nonempty by Lemma~\ref{lem:frame-chamber}
with modulus one. To invert the map on it, first intersect rows
$j-1,j$. They are independent, since
\[
 [a_{j-1},a_j]=[e'_{j-1},e'_j]/(h_{j-1}h_j).
\]
Their two equations with right hand sides one recover $R_j$
rationally by Cramer's rule. Then $b_0=R_1$ and the columns of
$U$ are $R_2-R_1,R_0-R_1$ in that order. Apply $U^{-1}$ to
$R_{2+i}-b_0$ to recover $x_i,y_i$. After forming $E$ from the
abscissas, recover
\[
 u_i=(y_i-i-s(x_i-1))/E.
\]
All denominators used in these rational operations are nonzero
on \eqref{eq:frame-open}. Thus inside $\Q(\theta)$ the entries of
$a(\theta)$ generate every parameter. There are $2n$ entries and
the generated field has transcendence degree $2n$, so the entries
are algebraically independent. This proves the assertion.
\end{proof}

\subsection{Specialize once and return to the lattice}
\begin{proof}[Proof of Theorem~\ref{thm:tall}]
Under the field isomorphism of Proposition~\ref{prop:frame} the
polynomial $\mathscr F$ of \eqref{eq:primitive-relation} becomes
an irreducible polynomial of the same degree in the value variable.
Choose a common denominator $\beta$ which is a sufficiently high
power of $\prod h_j$ and take the content $c_0$ of the resulting
polynomial in $\Q[\theta][T']$. Writing $T'$ for the value variable
to distinguish it from the height threshold, we obtain
\[
 \beta(\theta)\mathscr F(a(\theta),T')=c_0(\theta)G(\theta,T'),
 \qquad 0\ne c_0\in\Q[\theta].
\]
Here $G$ is primitive and irreducible over $\Q(\theta)$. The
identity is a polynomial identity after expanding the left side.
At a tuple with $\Omega\beta c_0\ne0$ we may evaluate all the
fractions in it.

The order of the choices now matters. Apply
Lemma~\ref{lem:progression} to $G$ with the single exclusion
$g=\Omega\beta c_0$. In the resulting class choose the chain, the
bend and finally the frame by Lemma~\ref{lem:frame-chamber}.
For this tuple $\theta_*$, the polynomial
$\mathscr F(a(\theta_*),T')$ is a nonzero rational multiple of
$G(\theta_*,T')$, hence irreducible of degree $B(n)$.
The origin is interior to the image $UP+b_0$. Its genuine
minimum therefore has degree $B(n)$ by \eqref{eq:good-specialization}.
Since $V(P)=\det(U)V(UP+b_0)$ by \eqref{eq:covariance} and $\det(U)$
is positive rational, the original $P$ has the same value field.
It has the required heights, primitive edges and prescribed corner,
by \eqref{eq:primitive-edge} and Lemma~\ref{lem:bend}.
\end{proof}

\begin{proof}[Completion of the proof of Theorem~\ref{thm:A}]
For $n=3$ the anchor triangle has slacks $x,y,1-x-y$. Its polar
area is $1/(2xy(1-x-y))$, minimized at $(1/3,1/3)$ by the
arithmetic--geometric mean inequality, with value $27/2$. Both
degrees are $1=B(3)$. For $n\ge4$ Theorem~\ref{thm:tall}
provides the scalar witness in the smallest class. The chain of
bounds of Section~\ref{sec:06} forces the joint degree to equal
the same bound on this polygon and forces the two embedded fields
to coincide at every scalar maximizer. The inclusions
$\mathcal U_n\subseteq\mathcal A_n\subseteq\mathcal L_n
\subseteq\mathcal R_n$ finish the proof.
\end{proof}

\section{From a toric Einstein metric to a polar minimum}\label{sec:09}

To pass from the arithmetic of polygons to that of metrics, we
must recover both the number of vertices and the minimizing point
from the given torus action. The first is determined by the topology
of the link. The second encodes its Reeb vector in a rational frame.
We use the volume minimization principle of Martelli, Sparks and Yau
\cite{MSYtoric,MSY}. Moraga and S\"u{\ss} explicitly identify the
correspondence between the minimizing Reeb ray and the Santal\'o
point \cite[journal version, \S4.1, Lemma~4.2]{MoragaSuess}.
We give a direct argument on the given metric to specify the height,
the lattice measure and the scale of the Reeb vector.

There are two uses of the cone. For the upper bound the metric
is given. We deduce a height functional and a minimizing polygon
from the action. For attainment we start with an integral polygon,
vary trial generators and keep the minimizing generator fixed
during the Einstein deformation. Only this second direction calls
for an existence theorem.

\subsection{Moment cone and number of facets}

Fix $(Y,g)$ with the structure and action of $\mathcal G_k$
in Section~\ref{sec:01}. Keep $\Ric_g=4g$ and angles of period
$2\pi$ throughout. For the given torus and its lattices write
\[
 T=(N_T\otimes_{\Z}\R)/(2\pi N_T),\qquad
 M_T=\Hom(N_T,\Z),\qquad \mathfrak t=N_T\otimes_{\Z}\R.
\]
We regard elements of $\mathfrak t$ as rows and elements of
$\mathfrak t^*$ as columns. Write $X_u$ for the infinitesimal action
of $u\in\mathfrak t$, extended radially to the positive cone.
The Reeb vector field is $X_b$ for a real $b\in\mathfrak t$.
Set $\eta=g(X_b,\cdot)$ and let $\nu$ be Riemannian measure on $Y$.
The K\"ahler cone has metric $G=\dd R^2+R^2g$ on
$(0,\infty)\times Y$, parallel orthogonal complex structure $J$ and
$J(R\partial_R)=X_b$. It is Ricci flat by the cone curvature formula.
With $\omega=G(J\cdot,\cdot)=\tfrac12\dd(R^2\eta)$ the homogeneous
moment map is given by
\begin{equation}\label{eq:hom-moment}
 \langle u,\mu(R,p)\rangle=\tfrac12R^2\eta_p(X_u),\qquad
 \dd\langle u,\mu\rangle=-\iota_{X_u}\omega .
\end{equation}
Indeed the action preserves $R^2\eta$. In particular
$\langle b,\mu\rangle=R^2/2$. Let $\mathcal C$ be the image with
the origin adjoined and put $\sigma=\mathcal C^\vee$, using
nonnegative pairings. Futaki, Ono and Wang use $R^2\eta(X_u)$ to agree
with their contact moment map \cite[after Proposition~6.6, before (40)]{FOW}. Their moment is $2\mu$.
This leaves the cone $\mathcal C$ unchanged and places the unit
link at cutoff one in their coordinates and $1/2$ in ours.

\begin{proposition}\label{prop:contact-facets}
The cone $\mathcal C$ is full-dimensional, pointed and rational
polyhedral. Its primitive inward facet normals $u_0,\ldots,u_{n-1}$
generate $N_T$ as a lattice, and
\[
 H_2(Y;\Z)\simeq\Z^{n-3},\qquad n=k+3.
\]
Over the interior of $\mathcal C$, the fibers of $\mu$ are single free
$T$-orbits. Along the relative interior of a facet the stabilizer is
the circle of its primitive normal, acting with weight one on the
complex normal line.
\end{proposition}

\begin{proof}
The contact action is of Reeb type since $\eta(X_b)=1$.
The moment cone is strictly positive on pairing with $b$ away from
the origin. Its section at $\langle b,\mu\rangle=1/2$ is compact.
The action cannot be free everywhere. Otherwise the classification
in \cite[Theorem~2.18(3)]{Lerman} would give a principal $T$-bundle
over $S^2$, and simple connectivity would require a surjection
$\pi_2(S^2)\to\pi_1(T)=\Z^3$. Part~(4) of the same theorem gives a
good rational polyhedral cone. In particular, the primitive normals
at each nonzero face extend to an integral basis.

For clarity, the orbit assertions follow from the normalized contact
moment map. Divide $\eta$ by the norm of its contact moment, which is
everywhere positive. Its moment now records the direction of $\mu$.
By Lerman's lemma \cite[Lemma~4.3]{Lerman}, the fibers of this map
are orbits since $\dim Y>3$. On each such orbit the original contact moment is
constant, and the radius on the cone is recovered from
$\langle b,\mu\rangle$. The contact slice theorem gives a connected
stabilizer of dimension $j$ with $j$ independent unit rotation
weights forming a basis of its weight lattice
\cite[Lemma~3.13 and Theorem~3.14]{Lerman}. After restoring the radial direction,
the local moment image has $j$ independent half-space constraints
from the squared moduli of these slice coordinates. This is the germ
of the entire image there. Indeed the fiber is one orbit and the
map is proper near any nonzero value by compactness and the radius
formula. Hence at interior points $j=0$ and on an open facet $j=1$.
The open stratum has full dimension, and the other strata have
positive real codimension. Equivalently the free interior stratum
is dense, as follows also from these slice coordinates.
The generator on a facet has the inward sign because at a point on it
$\langle u_i,\mu\rangle$ vanishes and is nonnegative. Its Hessian
on the normal line is the metric times the signed weight, by
\eqref{eq:hom-moment}. The weight is therefore $+1$.

Finally, Lerman's homotopy theorem \cite[Theorem~1.1]{LermanHom}
applies to this compact connected contact toric manifold of Reeb
type. Dividing its period lattice and primitive normals by $2\pi$
gives
\[
 \pi_1(Y)\simeq N_T/\textstyle\sum_i\Z u_i,\qquad
 \pi_2(Y)\simeq\Z^{n-3}.
\]
Simple connectivity gives lattice generation. The integral
Hurewicz theorem identifies $\pi_2(Y)$ with $H_2(Y;\Z)$, so
$k=\dim_{\Q}H_2(Y;\Q)=n-3$.
\end{proof}

\subsection{Charge and variation of the cap}

The height must do two jobs. It must put every primitive
normal at level one and prescribe the slice on which volume is
minimized. A single divergence on the original cone does both.
The local circle weights give its values at the normals, while
integration over the link controls all trial directions. All divergences on the cone are
real divergences. Define
\[
 Y_u=-JX_u=\nabla_G\langle u,\mu\rangle,\qquad
 \lambda_{\rm ht}(u)=\tfrac12\operatorname{div}_G Y_u .
\]

\begin{lemma}\label{lem:height-mean}
The right side defining $\lambda_{\rm ht}$ is constant on the cone.
It gives a linear functional on $\mathfrak t$ satisfying
\begin{equation}\label{eq:height-mean}
 \lambda_{\rm ht}(u_i)=1,\qquad \lambda_{\rm ht}(b)=3,\qquad
 \frac{1}{\nu(Y)}\int_Y\eta(X_u)\,\dd\nu
       =\frac{\lambda_{\rm ht}(u)}{3}.
\end{equation}
\end{lemma}

\begin{proof}
Write $A_Z(w)=\nabla_w Z$ for the cone connection. For $X=X_u$,
$A_X$ is skew-adjoint because $X$ is Killing. It commutes with $J$
as an endomorphism because $\mathcal L_XJ=0$ and $\nabla J=0$.
Thus $\operatorname{div}_G X=0$ and $A_{Y_u}=-A_XJ$.
Use the curvature convention
\[
 \mathcal R(w,v)Z=(\nabla_w A_Z)v-(\nabla_v A_Z)w .
\]
Sum this identity for $(v,Z)=(v,Y_u)$ and $(Jv,X)$. The terms
involving $\nabla_w$ cancel. Taking the trace in $w$ gives
\[
 0=\Ric_G(v,Y_u)+\Ric_G(Jv,X)
   =-v(\operatorname{div}_G Y_u)-(Jv)(\operatorname{div}_G X).
\]
This proves constancy by connectedness. Dependence on $u$ is linear.
For $u=b$ the vector field $Y_b$ is $R\partial_R$, whose covariant
derivative is the identity in real dimension six. At a point above
the open facet of $u_i$, $X_{u_i}=0$ and its linearization is $J$
on the normal line and zero on the fixed subspace, by
Proposition~\ref{prop:contact-facets}. The covariant derivative of
$Y_{u_i}$ there is the projection onto this real two-plane.

Put $a_u=\eta(X_u)$. Taking the gradient of $R^2a_u/2$ gives
$Y_u=Ra_u\partial_R+\tfrac12\nabla_g a_u$, with the second term
lifted from the link. The cone volume density is $R^5\dd R\,\dd\nu$.
Consequently
\[
 2\lambda_{\rm ht}(u)=6a_u+\tfrac12\operatorname{div}_g\nabla_g a_u .
\]
Integration over the closed link proves the last identity.
\end{proof}

In particular $\lambda_{\rm ht}$ is integral and primitive, since
the $u_i$ generate $N_T$ and all have height one. For
$c\in\operatorname{int}\sigma$ define the cap mass
\[
 I(c)=\operatorname{Vol}_G
       \{(R,p):\langle c,\mu(R,p)\rangle\le1/2\}.
\]
Let $\operatorname{vol}_{M_T}$ be Lebesgue measure in which a
fundamental parallelepiped of $M_T$ has volume one.

\begin{lemma}\label{lem:cap}
The mass satisfies
\begin{equation}\label{eq:cap-mass}
 I(c)=\frac16\int_Y a_c^{-3}\,\dd\nu
     =(2\pi)^3\operatorname{vol}_{M_T}
       \{q\in\mathcal C:\langle c,q\rangle\le1/2\}.
\end{equation}
On the slice $\lambda_{\rm ht}(c)=3$, it is minimized at $b$ with
$I(b)=\nu(Y)/6$.
\end{lemma}

\begin{proof}
The function $a_c$ is positive on the compact link. Integrating
$R^5\dd R$ up to $a_c^{-1/2}$ gives the first formula. For the
second, the free orbits above the interior are Lagrangian by
invariance of the three Hamiltonians and the dimension count.
The moment map has rank three there by nondegeneracy of $\omega$.
In an integral basis write $q_j$ for its components and choose
local angles $\theta_j$ from a section of the orbit projection.
Contraction with each angular vector shows that $\omega$ differs
from $\sum_j\dd q_j\wedge\dd\theta_j$ by a form in the $\dd q_j$
alone. Such terms do not contribute to $\omega^3/3!$. Thus the
Riemannian density pushes forward to $(2\pi)^3\dd q$ on the
interior. The lower-dimensional strata have measure zero by the
slice description above. This gives the angular factor of
\cite[(2.72)--(2.74)]{MSYtoric} without a quotient by the Reeb flow.

If $\lambda_{\rm ht}(c)=3$, the mean of $a_c$ is one by
Lemma~\ref{lem:height-mean}. Now $t^{-3}\ge 1-3(t-1)$ on $t>0$,
so $I(c)\ge\nu(Y)/6$, with equality at $b$ since $a_b=1$.
\end{proof}

\subsection{A rational frame and the volume factor}

Since the height is primitive, a lattice basis of its kernel
together with any one height-one normal gives a unimodular
frame. It is often more convenient to work directly with three
normals. We keep track of the resulting volume factor.

Choose three linearly independent facet normals and denote them,
after relabelling, by $u_0,u_1,u_2$. In an integral basis put
\[
 A=\begin{pmatrix}u_0-u_2\\u_1-u_2\\u_2\end{pmatrix},
 \qquad \Delta_A=|\det A|.
\]
The rows denote vectors in $\mathfrak t$. More generally the following
calculation works for any invertible rational $A$ whose first two
rows have height zero and whose last row has height one. Define
$p(u)\in\R^2$ by
\[
 uA^{-1}=(p(u),\lambda_{\rm ht}(u)),\qquad
 P=\conv\{p(u_i):0\le i<n\}.
\]

\begin{proposition}\label{prop:toric-polar}
The polygon $P$ belongs to $\mathcal R_n$. Writing
$v=\Vol_g(Y)/\pi^3$, we have
\begin{equation}\label{eq:toric-polar}
 b=3(x_P,y_P,1)A,\qquad v=\frac{2V(P)}{27\Delta_A}.
\end{equation}
In particular the two expressions use the same minimizing point.
\end{proposition}

\begin{proof}
The rays of $\sigma$ are precisely the rays through the $u_i$
by irredundancy of the facets. They have height one, so slicing
at that height gives a polygon with exactly these vertices.
It is two-dimensional because $\sigma$ is full-dimensional,
and its vertices in the chosen coordinates are rational.
The positive vectors of height three are therefore
$c(z)=3(z,1)A$ for $z\in\operatorname{int}P$.

Take a moment column $q$ and write $Aq=(w,t)^{\mathsf T}$, where
$w$ denotes the first two components. Shear to
$s=t+z\cdot w$. Then
\[
 \langle u_i,q\rangle=s+(p(u_i)-z)\cdot w,\qquad
 \langle c(z),q\rangle=3s .
\]
Thus the cap is given by $0\le s\le1/6$ and
$-w\in s(P-z)^\circ$. Indeed $z$ is interior, so the inequalities
force $s\ge0$ and $s=0$ forces $w=0$. The sign on $w$ comes from
taking inward normals. Its reflection preserves area. The shear
has determinant one, and the volume element in the original
dual lattice is $\Delta_A^{-1}\dd w\,\dd s$. Hence
\begin{equation}\label{eq:cap-integral}
 I(c(z))=\frac{(2\pi)^3}{\Delta_A}\Phi_P(z)
                  \int_0^{1/6}s^2\,\dd s
         =\frac{(2\pi)^3}{648\Delta_A}\Phi_P(z).
\end{equation}
Lemma~\ref{lem:cap} and uniqueness of the polar minimum give
$b=c(z_P)$. Multiplying \eqref{eq:cap-integral} at this point by
$6/\pi^3$ proves the volume identity.
\end{proof}

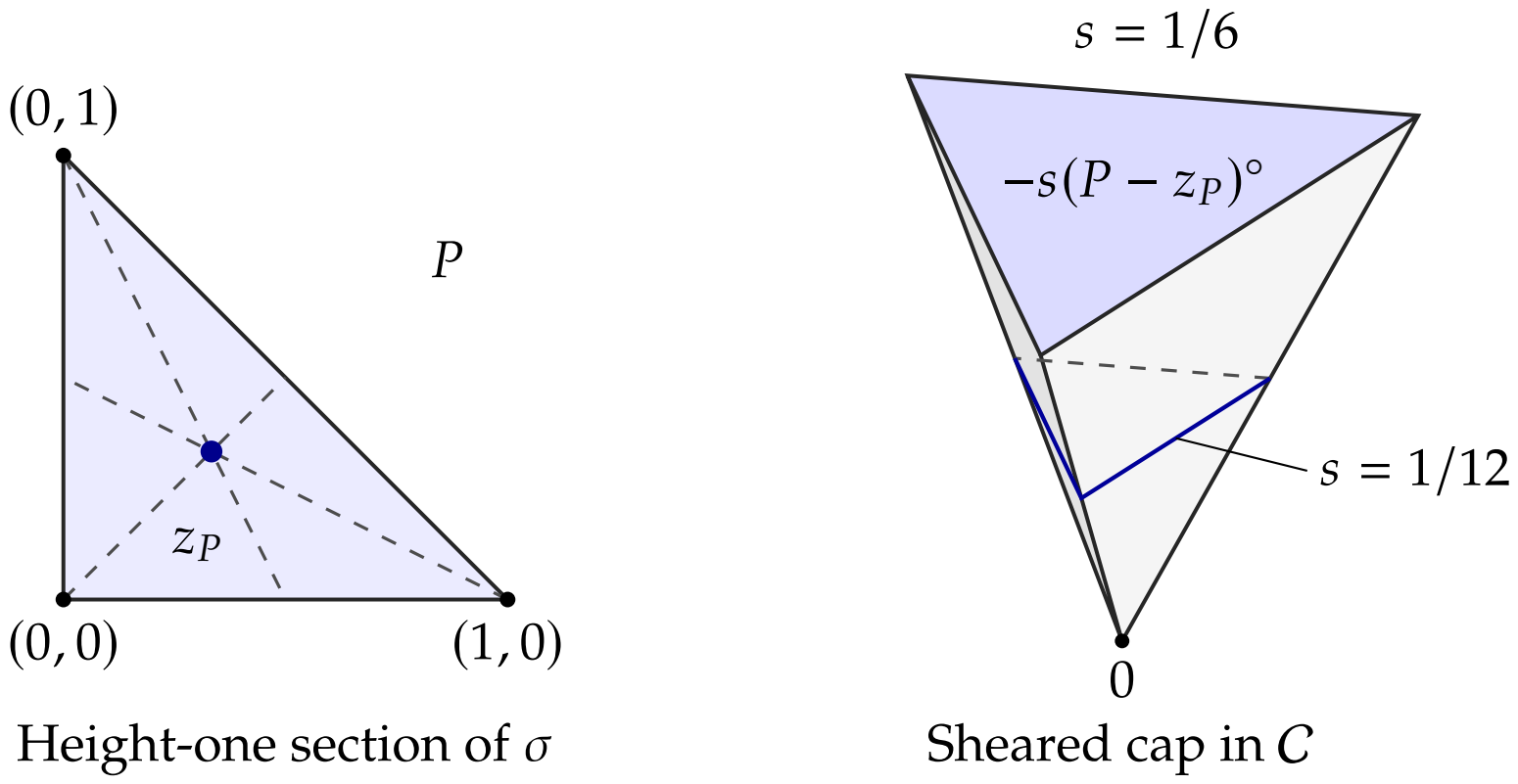
\begin{figure}[htbp]
\centering
\begin{tikzpicture}[x=1cm,y=1cm,font=\small,
   edge/.style={line width=.75pt,black!85},
   guide/.style={semithick,dashed,black!70}]
\begin{scope}[shift={(0,.28)}]
  \coordinate (tO) at (0,0);
  \coordinate (tA) at (3,0);
  \coordinate (tB) at (0,3);
  \coordinate (tZ) at (1,1);
  \path[fill=blue!8] (tO)--(tA)--(tB)--cycle;
  \draw[edge] (tO)--(tA)--(tB)--cycle;
  \draw[guide] (tO)--(1.5,1.5) (tA)--(0,1.5) (tB)--(1.5,0);
  \fill (tO) circle (1.5pt) node[below] {$(0,0)$};
  \fill (tA) circle (1.5pt) node[below] {$(1,0)$};
  \fill (tB) circle (1.5pt) node[above] {$(0,1)$};
  \fill[blue!55!black] (tZ) circle (2.1pt)
     ;
  \node[inner sep=.7pt] at (.91,.37) {$z_P$};
  \node at (2.6,2.3) {$P$};
\end{scope}
\begin{scope}[shift={(7.15,0)}]
  \coordinate (o) at (0,0);
  \coordinate (a) at (2,3.55);
  \coordinate (b) at (-1.45,3.82);
  \coordinate (c) at (-.55,1.93);
  \path[fill=black!4] (o)--(a)--(c)--cycle;
  \path[fill=black!11] (o)--(c)--(b)--cycle;
  \path[fill=blue!14] (a)--(b)--(c)--cycle;
  \draw[edge] (o)--(a)--(b)--cycle (o)--(c)--(a) (c)--(b);
  \draw[guide] ($(o)!.5!(a)$)--($(o)!.5!(b)$);
  \draw[blue!60!black,thick] ($(o)!.5!(a)$)--($(o)!.5!(c)$)--($(o)!.5!(b)$);
  \fill (o) circle (1.4pt) node[below] {$0$};
  \node at (.08,3.1) {$-s(P-z_P)^\circ$};
  \node[anchor=south] at (.23,3.8) {$s=1/6$};
  \draw[thin] (.3625,1.37)--(1.25,1.15) node[right,inner sep=2pt] {$s=1/12$};
\end{scope}
\node at (1.5,-.73) {Height-one section of $\sigma$};
\node at (7.15,-.73) {Sheared cap in $\mathcal C$};
\end{tikzpicture}
\caption{The unit triangle and the cap for $3(z_P,1)$. In the
right panel the section at $s=1/6$ has $w$-vertices
$(1/2,0),(0,1/2),(-1/2,-1/2)$. Halving $s$ divides its area by
four. The integral uses area in the $w$-plane, independent of the
oblique projection used for the drawing.}
\label{fig:metric-cap}
\end{figure}

For the unit triangle, $V=27/2$ and $\Delta_A=1$ give
$v=1$, as required for the unit round sphere. Figure~\ref{fig:metric-cap}
shows the change in cross-sectional area that enters the integral.

% Exact unit triangle, z=(1/3,1/3), A=I_3.
% In the sheared chart the right panel projects (w_1,w_2,s) to
% 2 w_1 (2,.45)+2 w_2 (-1.45,.72)+6s(0,3.1).

For comparison, denote by $U(a,h;z)$ the ordinary three-volume in
the dual lattice of the cap $\langle a(z,1)A,q\rangle\le h$ in
$\mathcal C$, where $a,h>0$. Integrating up to $s=h/a$ gives
\[
 U(a,h;z)=\frac{h^3}{3a^3\Delta_A}\Phi_P(z).
\]
The first row of Table~\ref{tab:toric-cuts} gives the toric
singularity normalization. In integral height-one coordinates
($A=I_3$), the factor $2$ is $2!$ for the two-dimensional polygon
at index one \cite[journal version, proof of Lemma~4.2,
(3) and its conclusion]{MoragaSuess}. Changing from
height one to charge three divides the cap volume by $3^3$.
Halving the cutoff then divides it by $2^3$, exactly offset by
the angular factor $(2\pi)^3/\pi^3$ in the metric normalization.

\begin{table}[htbp]
\centering
\caption{Charge, moment cutoff and volume conversion. The last
multiplier is $6(2\pi)^3/\pi^3$.}
\label{tab:toric-cuts}
\begin{tabular}{@{}lccc@{}}
\toprule
Convention & $a$ & $h$ & Quantity at $z=z_P$\\
\midrule
Height one, unit cut & $1$ & $1$ & $6U=2V(P)/\Delta_A$\\
Charge three, unit cut & $3$ & $1$ & $6U=2V(P)/(27\Delta_A)$\\
Unit radius in the metric & $3$ & $1/2$ & $48U=2V(P)/(27\Delta_A)$\\
\bottomrule
\end{tabular}
\end{table}

\FloatBarrier
\subsection{Realizing the admissible polygons}

The reverse construction explains the two lattice hypotheses in
$\mathcal A_n$. Primitive edges ensure smoothness away from the
apex. Generation by the vertex differences ensures simple
connectivity of the link. A dilation preserving the arithmetic
degree can destroy both properties.

\Needspace{11\baselineskip}
\begin{proposition}\label{prop:toric-realization}
For every $P\in\mathcal A_n$ with cyclic vertices $p_i$, the lifts
$u_i=(p_i,1)$ are the primitive inward normals of the moment cone
of a member of $\mathcal G_{n-3}$. In the original basis it has
\begin{equation}\label{eq:toric-forward}
 b=3(x_P,y_P,1),\qquad v=\frac{2V(P)}{27}.
\end{equation}
The link has $H_2(Y;\Z)\simeq\Z^{n-3}$ and
$c_1(\ker\eta)=0$ in integral cohomology.
\end{proposition}

\begin{proof}
\pdfbookmark[2]{The lattice and the smooth link}{realize0}
\emph{The lattice and the smooth link.}
Take $N_T=\Z^3$ and put $\sigma=\operatorname{cone}(u_i)$,
$\mathcal C=\sigma^\vee$. Both cones are full-dimensional and pointed.
All the $u_i$ are primitive, and each defines a facet of $\mathcal C$
since $p_i$ is extreme. The facets through any ray of $\mathcal C$
correspond to the endpoints of an edge of $P$. The difference
$u_{i+1}-u_i=(p_{i+1}-p_i,0)$ extends to a basis of the horizontal
lattice by primitivity. Adjoining $u_i$ and undoing the subtraction
shows that $u_i,u_{i+1}$ extend to a basis of $N_T$. This proves
the good cone condition of \cite[Definition~2.17]{Lerman} at every
nonzero face, as in the height-one criterion of
\cite[Proposition~4.1]{CFO}. Smoothness at the apex is unnecessary.

The global lattice condition plays a different role. Since all the
vertex differences together generate $\Z^2$, the $u_i$ generate
$N_T$. In the toric reduction of \cite[Proposition~3.4]{CFO} the
map $\Z^n\to N_T$ sending the $i$th standard basis vector to
$u_i$ is thus surjective.
The kernel of the induced torus map is connected, and the quotient
torus is precisely $T$ with its given lattice. In our angle and
moment conventions the zero level for this kernel consists of
$w\in\C^n$ with
\[
 |w_i|^2/2=\langle u_i,q\rangle\quad(0\le i<n)
 \qquad\text{for some }q\in\mathcal C .
\]
At $w\ne0$ the coordinate circles of the vanishing entries form a
subtorus mapping injectively into $T$ by the face condition.
Hence the reducing kernel acts freely there. The residual action
is effective, as is clear over the interior where no coordinate
vanishes.

\pdfbookmark[2]{Trial generators and charge}{realize1}
\emph{Trial generators and charge.}
For each $c\in\operatorname{int}\sigma$, the same toric
reduction \cite[Proposition~3.4]{CFO} gives a compact connected toric Sasaki
five-manifold with Reeb generator $c$ and moment cone $\mathcal C$.
The slice $\langle c,q\rangle=1/2$ is compact by strict positivity
on $\mathcal C\setminus\{0\}$, even for irrational $c$.
The primitive covector $\lambda=(0,0,1)^{\mathsf T}$ pairs to one
with every $u_i$. Thus the toric diagram has height one, with
$\gamma=-\lambda$ in \cite[Definition~3.2]{CFO}.
By \cite[Definition~2.14, Remark~2.15 and Proposition~2.16]{CN},
the primitive edges and the height condition identify the completed
complex cone, up to equivariant biholomorphism for the complexified
torus, with
\[
 X_\sigma=\Spec\C[\mathcal C\cap M_T].
\]
On the dense torus with character coordinates $t_1,t_2,t_3$ put
\[
 \Omega=\chi^\lambda
     \frac{\dd t_1}{t_1}\wedge\frac{\dd t_2}{t_2}
                         \wedge\frac{\dd t_3}{t_3}.
\]
In a basis adapted to a proper face of $\sigma$, each vanishing
coordinate contributes a logarithmic pole cancelled by exponent
one in $\chi^\lambda$. This gives a nowhere vanishing holomorphic
form on the punctured cone, with
$\mathcal L_{X_c}\Omega=i\langle c,\lambda\rangle\Omega$.

To apply the Chern class criterion, choose the normalized trial
generator
\[
 c_0=\frac{3}{n}\sum_{i=0}^{n-1}u_i,\qquad
 \langle c_0,\lambda\rangle=3,\qquad \langle c_0,\gamma\rangle=-3 .
\]
For $0\ne q\in\mathcal C$ the summands $\langle u_i,q\rangle$
are nonnegative and cannot all vanish since the $u_i$ span.
Thus $c_0\in\operatorname{int}\sigma$. The compact toric Sasaki
link for $c_0$ has real dimension five, and these pairings verify
the condition in \cite[Theorem~1.2(b)]{CFO} with height one. Part~(a) gives positivity
of the basic first Chern class and vanishing of the real first
Chern class of the contact distribution. The same argument works
for every $c$ on the normalized slice
\[
 \Sigma=\{c\in\operatorname{int}\sigma:\langle c,\lambda\rangle=3\}
       =\{3(z,1):z\in\operatorname{int}P\}.
\]
In the notation of Futaki, Ono and Wang
\cite[arXiv v5, \S6, (49), (52)]{FOW}, the two conditions are
$\langle u_i,\gamma\rangle=-1$ and
$\langle c,\gamma\rangle=-(m+1)$ with $2m+1=5$.

\pdfbookmark[2]{The minimizing generator and the Einstein metric}{realize2}
\emph{The minimizing generator and the Einstein metric.}
The choice of $c_0$ imposes no minimality condition. To find the
minimizer, take the trial metric $g_c$ with Reeb generator
$c=3(z,1)\in\Sigma$. Its unit ball on the cone is the preimage
of the cap $\langle c,q\rangle\le1/2$, and its volume is one sixth
of the link volume. The angular integration in \eqref{eq:cap-mass}
and the shear in \eqref{eq:cap-integral} with $A=I_3$ give
\[
 \frac{\Vol_{g_c}(Y_c)}{\pi^3}
   =\frac{6(2\pi)^3}{\pi^3}
       \operatorname{vol}_{M_T}\{q\in\mathcal C:\langle c,q\rangle\le1/2\}
   =\frac{2}{27}\Phi_P(z),
\]
where $Y_c$ is the trial link. These integrations use only the
toric K\"ahler cone and the free interior orbits. In particular
they do not use the Einstein mean identity \eqref{eq:height-mean}.
The unique minimizer on $\Sigma$ is therefore $c_*=3(z_P,1)$.

The Chern conditions above allow us to apply the toric existence
theorem of Futaki, Ono and Wang \cite[Theorems~1.1 and~1.2]{FOW}
(see also \cite[Corollary~1.4]{CFO}). Futaki, Ono and Wang
identify the normalized slice, show that volume depends only on
the generator and prove that the transverse Futaki invariant
vanishes at the minimum \cite[Propositions~8.2, 8.9 and~8.10]{FOW}. Starting with the trial metric for $c_*$, the
transverse Einstein deformation keeps that generator fixed
\cite[proof of Theorem~1.2]{FOW}. In the equivalent formulation of
Conlon and Nghiem \cite[Lemma~3.1, Definition~3.2 and Theorem~3.5]{CN},
we obtain a toric Ricci-flat K\"ahler cone metric on the same complex
cone with the same Reeb vector field as the minimizing trial metric.
Their positive Gorenstein covector is $\lambda$.

Indeed, for the two cone radii $R$ and $\widetilde R$ the
Euler fields agree since both equal $-JX_{c_*}$. Thus
$\log(\widetilde R/R)$ is constant along the common radial flow.
It is $T$-invariant and hence also constant along the Reeb flow.
On the link it defines a $T$-invariant basic deformation.
The moment cone is therefore unchanged by
\cite[Proposition~6.6]{FOW}. The radial
identification of the two unit links is $T$-equivariant. Thus the resulting
Sasaki--Einstein metric has $\Ric_g=4g$, the original torus and
lattice, and $b=c_*$. The regular characters of the cone are still indexed
by $\mathcal C\cap M_T$. Applying the cap calculation at this
generator gives \eqref{eq:toric-forward}. This argument requires
neither closed Reeb orbits nor uniqueness of the Einstein metric.

Finally, Lerman's homotopy theorem \cite[Theorem~1.1]{LermanHom} gives
$\pi_1(Y)=N_T/\sum_i\Z u_i=0$ and $\pi_2(Y)\simeq\Z^{n-3}$.
Integral Hurewicz gives the asserted second homology. Along the
link, the complex tangent bundle of the punctured cone splits as
$\ker\eta$ and the trivial complex line generated by $R\partial_R$.
Since $\Omega$ trivializes the canonical line,
$c_1(\ker\eta)=0$ integrally.
\end{proof}

\subsection{The dimension seen by the flow}
\begin{lemma}\label{lem:reeb-rank}
For a member of $\mathcal G_k$ the closure of a generic Reeb orbit
has dimension
\[
 r=\dim_{\Q}\operatorname{span}_{\Q}\{b_1,b_2,b_3\}.
\]
In every rational height frame of Proposition~\ref{prop:toric-polar},
\begin{equation}\label{eq:rank-height}
 r=\dim_{\Q}\operatorname{span}_{\Q}\{1,x_P,y_P\}.
\end{equation}
\end{lemma}

\begin{proof}
Take a point on the dense open free stratum of
Proposition~\ref{prop:contact-facets}. The orbit map from $T$
is an injective immersion and, by compactness, an embedding with
closed image. It carries the subgroup $tb\bmod 2\pi N_T$ onto
the Reeb orbit by uniqueness of the flow. Its closure is therefore
the image of the closure of this subgroup.

To identify the latter torus explicitly, take a $\Z$-basis
$\omega_1,\dots,\omega_d$ of the subgroup of $\R$ generated by
the $b_i$. This finitely generated torsion-free group has rank
equal to the indicated rational dimension. With rows we have
$b=\omega U$ and $\omega=bW$ for integral matrices $U,W$.
Independence gives $UW=I_d$. Thus $U$ embeds the $d$-torus in
$T$. The flow with frequencies $\omega$ is dense in that
$d$-torus. Indeed each nonconstant character has time average
zero, by integration of an exponential of nonzero frequency.
Uniform approximation by trigonometric polynomials gives the
Haar average for every continuous function, excluding any missed
open set in the closure. Thus $r=d$.
Finally $b=3(x_P,y_P,1)A$ and its rational inverse identify the
two spans in \eqref{eq:rank-height} even when $A$ is
nonunimodular.
\end{proof}

\section{Rank and the two extremal degrees}\label{sec:10}

Martelli, Sparks and Yau \cite[\S5, after (5.1)]{MSY} establish
algebraicity of the Reeb coordinates and express the normalized
volume as a rational function of them. At every fixed $k\ge1$,
Cho, Futaki and Ono \cite[Theorem~1.5]{CFO} construct infinitely
many inequivalent structures on the connected sum of $k$ copies of
$S^2\times S^3$. We now determine the largest degrees of the two
fields at each $k$. The key point is that the rational frame in
Section~\ref{sec:09} is invertible over $\Q$, while its determinant
contributes only a nonzero rational factor to the volume.

\begin{proof}[Proof of Theorem~\ref{thm:C}]
Fix a member of $\mathcal G_k$. An integral change of basis expresses the new coordinates of
$b$ as integral linear combinations of the old ones and conversely.
Thus $K_b=\Q(b_1,b_2,b_3)$ is independent of the chosen integral
basis. For the frame in Proposition~\ref{prop:toric-polar},
\[
 b=3(x_P,y_P,1)A,\qquad (x_P,y_P,1)=\tfrac13 bA^{-1}.
\]
Since $A$ and $A^{-1}$ are rational and $2/(27\Delta_A)$ is
nonzero rational, we have equalities of subfields of $\R$,
\begin{equation}\label{eq:metric-fields}
 K_b=K_P,\qquad \Q(v)=\Q(V(P))=K_V .
\end{equation}
In particular $v$ and all the $b_i$ are algebraic, and
$\Q(v)\subseteq K_b$. Proposition~\ref{prop:contact-facets}
gives $n=k+3$. Theorem~\ref{thm:A} now gives
\begin{equation}\label{eq:metric-bound}
 [\Q(v):\Q]\le [K_b:\Q]\le B(n)=B(k+3)=2k^2+k+1.
\end{equation}
These estimates include irregular Reeb flows, since the cap
calculation integrates over the full torus.

The span in \eqref{eq:rank-height} contains $1$, so rank one
makes both coordinates rational. For a triangular slice the
minimizer is the affine image of the centroid of the standard
triangle by \eqref{eq:covariance}, hence rational. This covers
every member when $k=0$.

For $k\ge1$ we have $n=k+3\ge4$. If $r\le2$, the span relation
and Proposition~\ref{prop:line} give
\[
 [\Q(v):\Q]\le [K_b:\Q]=\eta(P)\le2n-5=2k+1 .
\]
Since
$D(k)-(2k+1)=k(2k-1)>0$, equality at $D(k)$ in \emph{either}
degree requires rank three.

Conversely, fix $k\ge1$ and choose
$P\in\mathcal U_{k+3}$ with $\delta(P)=B(k+3)$ as in
Theorem~\ref{thm:A}. Since $P\in\mathcal A_{k+3}$, we can apply
Proposition~\ref{prop:toric-realization} in the original lattice.
It produces a link in $\mathcal G_k$ with $v=2V(P)/27$. Hence the
leftmost degree in \eqref{eq:metric-bound} is already $B(k+3)$,
forcing equality throughout on this same link. By the strict
gap it has rank three, proving simultaneous attainment also
when the maximum is taken over that stratum.

At $k=0$ the bound is one. The round unit $S^5$ with its coordinate
torus, $b=(1,1,1)$ and $v=1$, belongs to this class. In the
height-one basis the three coordinate rays become the lifts of the
unit triangle by a unimodular transformation. Their sum is then
$(1,1,3)$, in agreement with $z_P=(1/3,1/3)$, and $2(27/2)/27=1$.
Finally, at any $k$ and for \emph{every} link with
$[\Q(v):\Q]=D(k)$, inclusion and equality of dimensions in
\eqref{eq:metric-bound} imply $\Q(v)=K_b$.
\end{proof}

The conclusion controls the field generated by all the frequencies
of the Reeb action. Their linear span, measured by
Lemma~\ref{lem:reeb-rank}, can have much smaller dimension. The
next examples illustrate the difference even with the smooth
manifold fixed.

\section{What rank and smooth type leave undetermined}\label{sec:11}

The rational span of the Reeb coordinates determines the generic
orbit rank. The field they generate can have different degrees even
at fixed rank and on the same manifold. Put
$M_0=(S^2\times S^3)\mathbin{\#}(S^2\times S^3)$.

\begin{theorem}\label{thm:comparisons}
There are smooth compact simply connected toric Sasaki--Einstein
five-manifolds of Reeb rank two with normalized volume degrees two
and three. On $M_0$ there are two toric Sasaki--Einstein structures
of Reeb rank three with normalized volume degrees eight and eleven,
respectively. In each of the four examples the normalized volume
generates the field $K_b$ of all Reeb coordinates.
\end{theorem}

\begin{proof}
Each diagram in Table~\ref{tab:ranks} passes the edge and lattice
tests of Section~\ref{sec:diagrams}. Proposition~\ref{prop:toric-realization}
and Lemma~\ref{lem:reeb-rank} therefore identify all three quantities
in \eqref{eq:example-dictionary} on the same link for each diagram.
For $Q$ and $H$ the calculations of Section~\ref{sec:rank-two}
give rank two and show that the normalized volumes generate the
quadratic and cubic coordinate fields, respectively.

For the two pentagons, Sections~\ref{sec:pent-witnesses}--\ref{sec:pent-degrees}
supply the witnesses for the tests in Appendix~\ref{sec:pent-tests}.
They give a real
algebraic parameter $t$ of degree eight for $O$ and eleven for
$P_{11}$. The first Reeb component is $t$ and $3t$, respectively.
In each case the other components lie in $\Q(t)$.
The power determinants in Appendix~\ref{sec:pent-degrees} show that the normalized
values generate these same fields. The nonzero frequency minors
give rank three by Lemma~\ref{lem:reeb-rank}.

For each pentagon the integral second homology is free of rank
$5-3=2$. The contact bundle $\mathcal D=\ker\eta$ has vanishing
integral first Chern class by the height-one construction in
Proposition~\ref{prop:toric-realization}. Since $TY=\mathcal D\oplus\R X_b$, one has
$w_2(TY)=c_1(\mathcal D)\bmod 2=0$. The contact orientation
and simple connectivity allow us to apply Smale's classification
of the spin case with torsion-free second homology, in the form of
\cite[Theorem~2.7]{Sparks}. Both links are diffeomorphic to $M_0$.
Pulling each structure back to $M_0$ and conjugating its torus
action preserves both the metric volume and the generic orbit
closure dimension.
\end{proof}

For the pentagons, rank three also follows from Theorem~\ref{thm:C}.
Both volume degrees exceed $2k+1=5$, the bound for $r\le2$
when $k=2$.

The prediction \eqref{eq:prediction} gives degree two at rank two
and four at rank three. The two pairs exclude any law depending
only on dimension and rank. The pentagons also exclude such a law
with the number of extreme vertices or the smooth manifold added.
Theorem~\ref{thm:C} identifies the second pentagon as extremal even
when the rank restriction is dropped, since $D(2)=11$. We do not
identify the two contact distributions or the two actions.

\subsection{Comparison with earlier coordinate calculations}
Translating $O$ by $(1,2)$ gives the example
$(0,0),(1,1),(2,5),(1,4),(0,1)$ in the even case of the proof
of \cite[Theorem~1.5]{CFO}. The map $(x,y)\mapsto(x+1,x-y+2)$
identifies it in its original coordinates with the $X^{3,1}$
diagram in \cite[Figure~12]{HKW}. See also the diagrams for
$X^{3,1}$ and $Z^{3,2}$ in \cite[Figures~104 and~289]{SeongCatalogue}.
In the proof of Proposition~5.5, Conlon and Nghiem report a
\emph{Mathematica} irreducibility check for the octic in v1
\cite[p.~33]{CNvOne}. In v2 they use a revised parametrization
and exclude rational roots under a congruence hypothesis that
holds for $O$ \cite[Proposition~5.5 and Example~5.7]{CN}.
The degree of a coordinate alone determines neither the Reeb rank
nor the degree of the volume in general.

Bao, Beaney Colverd and He report degrees eight and three for the
\emph{coordinate fields} of $O$ and $H$, respectively
\cite[Table~3, rows 5.2 and 6.1]{BaoColverdHe}. To compare their volume functions (5.20) and (6.9)
in the journal version, write our Reeb vector as $(a,b',3)$.
The substitutions for their first two components are
$(3+3a-b',a)$ and $(b'-3,3-a)$, respectively, as one can check
in \eqref{eq:slack-example} with $z=(a,b')/3$ and the factor
$1/27$ in \eqref{eq:example-dictionary}. Their row 5.1 reports
coordinate degree eleven for a different pentagon with two interior
lattice points. Our $P_{11}$ has five. Their volume functions
\cite[(5.10) and (5.20)]{BaoColverdHe} also allow a comparison
of degrees eleven and eight by additional exact arithmetic.
For our two pentagons the tests in Appendix~\ref{sec:A} determine separately
the rational span and the field generated by the \emph{value}.
We now ask which other individual quantities can detect the whole field.

\section{Regular characters and Hilbert bases}\label{sec:12}

The field $K_b$ is defined using three coordinates, any one of
which can depend on the choice of basis. Can one recover it from
the weight of a single regular function? For a toric monomial the
problem has two parts. One must separate the embeddings of the
field and keep the exponent in a prescribed lattice cone.

\subsection{The semigroup and its weights}

Retain the lattices of Section~\ref{sec:09}. The affine toric cone
associated to the moment cone $\mathcal C$ has coordinate ring
\[
 \C[S],\qquad S=\mathcal C\cap M_T
   =\{m\in M_T:\langle u_i,m\rangle\ge0\ \text{for all }i\}.
\]
Here $\sigma=\mathcal C^\vee$ is the cone of the fan. See
\cite[(3.35) and (7.1)--(7.9)]{MSY}, where the moment cone is
denoted by $C^*$. The character $\chi^m$ of the dense complex
torus extends to a regular monomial precisely for $m\in S$.
Indeed these monomials constitute the semigroup basis, and
distinct Laurent monomials on the torus are linearly independent.
In particular, exponents on the boundary are allowed. The angle
convention gives
\begin{equation}\label{eq:character-weight}
 \mathcal L_{X_b}\chi^m=i\Delta_m\chi^m,\qquad
 \Delta_m=\langle b,m\rangle .
\end{equation}
For $m\ne0$ in $S$, interiority of $b$ gives $\Delta_m>0$.
The pairing is an integral linear combination of the Reeb
coordinates. Thus
\begin{equation}\label{eq:weight-field}
 \Q(\Delta_m)\subseteq K_b,\qquad
 [\Q(\Delta_m):\Q]\le [K_b:\Q]\le D(k).
\end{equation}

At rank three, equality of two weights gives an integral
relation among the three rationally independent coordinates
of $b$. Thus the map $m\mapsto\Delta_m$ is injective on the
\emph{entire} character lattice, including outside $S$. The
lattice here is the dual of $N_T$. In a rational frame the
pairing is $3(x_P,y_P,1)Am$, so replacing $Am$ by an arbitrary
integral column could change the semigroup. Even on a rank-three
link with integral height-one normals the height character has
weight three, which cannot generate $K_b$ at that rank.

A nonzero $m\in S$ is \emph{indecomposable} if it cannot be
written as a sum of two nonzero elements of $S$. As $\mathcal C$
is a pointed rational polyhedral cone, these exponents form its
finite Hilbert basis \cite[Proposition~2.46]{TelenToric}.
Their characters cannot be factored as products of two nonconstant
regular characters. Indecomposability implies lattice primitivity. Indeed,
if $m=jm'$ for $j\ge2$ integral and $m'\in M_T$, then $m'\in S$
by homogeneity. The converse fails even in the standard orthant,
where $(1,1,0)$ is primitive and decomposable. A primitive
\emph{element of a number field} refers instead to generation
under field operations.

\subsection{A field generator on each cone}

\begin{lemma}\label{lem:slopes}
Suppose $K=\Q(x,y)\subset\R$ has degree $d<\infty$. At most $d-1$
positive integers $t$ fail to satisfy $\Q(y-tx)=K$.
\end{lemma}

\begin{proof}
If $E=\Q(y-tx)$ is proper in $K$, separability gives an embedding
$\tau:K\hookrightarrow\C$ different from the given inclusion
and fixing $E$ pointwise. Such a $\tau$ can fix $y-tx$ for at
most one $t$, since subtracting two such equalities would show
that it fixes both $x$ and $y$. There are $d-1$ embeddings other
than the inclusion.
\end{proof}

\begin{proof}[Proof of the single-character assertion of Theorem~\ref{thm:D}]
Use \eqref{eq:toric-polar} for the given metric and write
$(x,y)=z_P$. By \eqref{eq:metric-fields},
$K_b=\Q(x,y)$. Choose a good $t$ from Lemma~\ref{lem:slopes},
and an integer $c$ such that
\[
 c>\max_i\{t\,p_1(u_i)-p_2(u_i)\},\qquad
 p(u_i)=(p_1(u_i),p_2(u_i)).
\]
Multiply the rational column $A^{-1}(-t,1,c)^{\mathsf T}$ by
a positive common denominator $e$ in the original lattice to get
$m=eA^{-1}(-t,1,c)^{\mathsf T}\in M_T$. For every $i$,
\[
 \langle u_i,m\rangle=e\bigl(p_2(u_i)-t p_1(u_i)+c\bigr)>0.
\]
Thus $m$ is a nonzero regular exponent. Its weight is
\[
 \Delta_m=3e(y-tx+c),\qquad
 \Q(\Delta_m)=\Q(y-tx)=K_b.
\]
The integral shift and rational scaling preserve the generated
field. In particular this works for a nonunimodular $A$.
Applying the result to any attaining link in Theorem~\ref{thm:C}
and using \eqref{eq:weight-field} proves the maximum $D(k)$ over
pairs consisting of a link and a nonzero regular exponent, for
every $k\ge0$.
\end{proof}

\subsection{Many indecomposable generators on one maximizer}

The height shift puts the preceding exponent in the interior,
where it may admit many decompositions. We now use a face on which
one integral coordinate is positive for every nonzero exponent.
Points with that coordinate equal to one must be indecomposable.
The bend in Section~\ref{sec:08} gives us as many such points as
we need before we discard the exceptional slopes.

\begin{proof}[Proof of the simultaneous assertion of Theorem~\ref{thm:D}]
Fix $k,h\ge1$ integral and $\varepsilon>0$. Choose an integer
$T_0\ge D(k)+h$ with $T_0>1/\varepsilon$ \emph{before}
specialization. Apply
Theorem~\ref{thm:tall} with $n=k+3$ and parameter $T_0$.
In the original lattice the polygon has the successive vertices
$(0,1),(0,0),(1,0)$ and $k$ further vertices $(X_i,Y_i)$ with
\begin{equation}\label{eq:atom-height}
 X_i>1,\qquad Y_i>T_0(X_i-1).
\end{equation}
Take any moving vertex $(X,Y)$. Since $X$ is integral we have
$Y>T_0$. The triangle $S'$ with vertices $(0,0),(1,0),(X,Y)$
lies in $P$. Its map from the unit triangle has columns
$(1,0)^{\mathsf T},(X,Y)^{\mathsf T}$, so by \eqref{eq:covariance}
its minimum is $27/(2Y)$ at $z'=((1+X)/3,Y/3)$.
This point is interior to both bodies. Comparing the polars
\emph{at this same center} reverses inclusion and gives
\[
 0<V(P)\le\Phi_P(z')\le\Phi_{S'}(z')=\frac{27}{2Y}.
\]
Indeed each translated body contains a ball about zero and lies
in a larger ball, so its polar has finite positive area.

Realize this very polygon by Proposition~\ref{prop:toric-realization}.
The resulting link has $0<v=2V(P)/27\le1/Y<\varepsilon$.
Since $\delta(P)=D(k)$, the link satisfies
\[
 \Q(v)=K_b=\Q(x,y),\qquad [K_b:\Q]=D(k),\qquad b=3(x,y,1),
\]
where $(x,y)=z_P$. Theorem~\ref{thm:C} gives rank three.

\emph{Counting on a face.}
Proposition~\ref{prop:toric-realization} identifies the primitive
inward normals of this link as the lifts $(p_i,1)$ in the
original lattice. Thus on its closed moment cone we may use
the face
\[
                  \langle(1,0,1),m\rangle=0
\]
corresponding to the third anchor. The dashed line in
Figure~\ref{fig:bend} illustrates the inequality for $t=12$
in the following construction.

For $1\le t\le D(k)+h\le T_0$ take the integral columns
$m_t=(-t,1,t)^{\mathsf T}$. Their pairings with the first three
lifts in the indicated order are $1+t,t,0$. Each other pairing is
$Y_i-t(X_i-1)>0$ by \eqref{eq:atom-height}. Hence $m_t\in S$.
In any decomposition into elements of $S$, every summand must
annihilate $(1,0,1)$, since all pairings are nonnegative.
It therefore has the form $(-w,s,w)^{\mathsf T}$ with $w,s\in\Z$.
Pairing with $(0,0,1)$ gives $w\ge0$. There is at least one
further vertex because $k\ge1$, and its lift gives
\[
 Y_i s\ge (X_i-1)w.
\]
Both coefficients are positive. Thus $s\ge0$, and $s=0$ forces
$w=0$. Every nonzero summand has $s\ge1$. Since the second
coordinate of $m_t$ is one, this proves indecomposability.

Finally
\[
 \Delta_{m_t}=3(y-tx+t).
\]
By Lemma~\ref{lem:slopes} at most $D(k)-1$ of the chosen slopes
can fail to generate $K_b$. Select $h$ good slopes. They give
distinct regular characters on the same link. Their weights
are pairwise different by rank three, and each generates $\Q(v)$.
For $k=1$ there is just one moving vertex. Its two incident edges
are primitive by the same congruences in \eqref{eq:primitive-edge}.
That one vertex suffices for the area comparison and for the
summand inequality. The degree is four, so at most three slopes
are lost.
\end{proof}

\begin{corollary}[Shrinking extremal volumes]\label{cor:shrinking}
For every fixed $k\ge1$ there is a sequence in $\mathcal G_k$
of simultaneous degree maximizers of rank three with
$0<v_{j+1}<v_j/2$ and $v_j\to0$. At index $j\ge1$ at least $j$
indecomposable regular characters have pairwise distinct weights
each generating the common field $\Q(v_j)=K_{b_j}$.
\end{corollary}

\begin{proof}
First use Theorem~\ref{thm:D} with $h=1$ and $\varepsilon=1$.
Having chosen the entire $j$th witness, use $h=j+1$ and
$\varepsilon=v_j/2$. Then $0<v_j\le2^{1-j}v_1$, while the
guaranteed count grows without bound.
\end{proof}

Small volume alone occurs already for the $Y^{p,1}$ family at
$k=1$ (see \cite[(3.7) and the following paragraph]{GMSW}). In our sequence
the volume tends to zero while the two degrees remain maximal
and the number of distinct generating weights grows. The field
and the link may vary at every step.

This separates two ways of varying the geometry. Letting $k$
grow gives unbounded degree in dimension five. Keeping $k$ fixed
and positive allows the volume to shrink even at the largest
degree. The orbit closure rules out that degree below rank
three, but at rank three the two pentagons of
Theorem~\ref{thm:comparisons} still give different answers on
the same smooth manifold.

\section{The determinant cubic and its arithmetic}\label{sec:cubic}

The two fields in Theorem~\ref{thm:A} occur together in a second
optimization problem. Its variables are weights on the vertices of
a polygon. Fixing their barycenter leaves a quadratic maximization
problem, even though the objective is cubic. At an interior barycenter the
normalized maximizing weights are its Wachspress coordinates,
and the maximum is proportional to the reciprocal of its polar area.

Let $P\in\mathcal R_n$ have counterclockwise extreme vertices
$p_0,\ldots,p_{n-1}$, each listed once, and set $u_i=(p_i,1)$.
In particular we allow every $P\in\mathcal A_n$ and all its
invertible rational affine images. For any real $s>0$ put
\begin{equation}\label{eq:cubic-simplex}
 F(\phi)=\sum_{i<j<k}|\det(u_i,u_j,u_k)|\,\phi_i\phi_j\phi_k,\qquad
 S_s=\bigl\{\phi\in\R_{\ge0}^n:\textstyle\sum_i\phi_i=s\bigr\}.
\end{equation}
Write $F_s^*$ for the maximum on $S_s$. The fiber $S_s(z)$ over
$z\in P$ is cut out in $S_s$ by $\sum_i\phi_i u_i=s(z,1)$.

For integral toric diagrams, Butti and Zaffaroni
\cite[(4.14)--(4.18)]{BZ} obtained the stationary reduction to two
variables, distinguishing it from the test of maximality.
Kato identified $F$ with the volume of the zonotope
$\sum_i[0,\phi_i u_i]$ and proved the optimization results, including
the fiber formula and uniqueness of the global maximum
\cite[Proposition~4.2 and Theorems~6.4, 9.1 and 9.2]{Kato}.
We use the rational formula of his Theorem~9.1 only for interior
images, where the denominators are nonzero. We give a direct proof
by computing the strict loss along a fiber. It also explains why
the arithmetic of the maximizing tuple and that of the maximum
are governed by the point and value fields of Theorem~\ref{thm:A}.

\subsection{The barycenter and the vertex parameters}

Fix $z\in\interior P$. With cyclic indices, write $e_i=p_{i+1}-p_i$,
$q_i=p_i-z$ and $L_i(x)=[e_i,x-p_i]$. Set
\[
 D_i=L_i(z)=[q_i,q_{i+1}]>0,\qquad
 k_i=[e_i,e_{i+1}]>0,\qquad
 A_i=k_i\!\!\prod_{j\ne i,i+1}\!\!D_j,\qquad
 \lambda_i(z)=\frac{A_i}{\sum_j A_j}.
\]
Here $k_i=L_i(p_{i+2})$ is positive since no third extreme vertex lies
on the supporting line. The Wachspress coordinate $\lambda_i$ belongs
to the vertex common to sides $i,i+1$, namely $p_{i+1}$
(see Appendix~\ref{sec:wach-model} and \cite[(2.1)--(2.5)]{FGS}).
In Kato's notation, with the indices starting at zero, put $c=s(z,1)$
and
\[
 h_i=\det(u_i,u_{i+1},c),\qquad
 \ell_i(c)=\frac{\det(u_{i-1},u_i,u_{i+1})}{h_{i-1}h_i},\qquad
 \mathcal V(c)=\sum_i\ell_i(c).
\]
The candidate on the fiber is $\psi_i(s,z)=s\ell_i(c)/\mathcal V(c)$.

\begin{proposition}\label{prop:cubic-cells}
The tuple $\psi=\psi(s,z)$ is positive and belongs to $S_s(z)$.
We have
\[
 \frac{\psi_i}{s}=\lambda_{i-1}(z),\qquad
 \mathcal V(c)=\frac{2\Phi_P(z)}{s^2},\qquad
 \Q(\psi/s)=\Q(z_1,z_2),\qquad
 \Q(\psi)=\Q(s,z_1,z_2).
\]
A tuple in a field expression denotes all its entries.
\end{proposition}

\begin{proof}
Subtracting rows in the determinants gives $h_i=sD_i$ and
$\det(u_{i-1},u_i,u_{i+1})=k_{i-1}$. Thus
\begin{equation}\label{eq:cubic-rho}
 \rho_i:=s^2\ell_i(c)=\frac{k_{i-1}}{D_{i-1}D_i}
       =\frac{A_{i-1}}{\prod_j D_j},\qquad
 H:=\sum_i\rho_i=2\Phi_P(z).
\end{equation}
Indeed $\rho_i$ is the determinant of consecutive polar vertices
$Je_{i-1}/D_{i-1},Je_i/D_i$ in \eqref{eq:polar-row-area}.
All factors involved are positive. Dividing by $H$ proves the
coordinate formula, including $\psi_0/s=\lambda_{n-1}(z)$.

The barycenter follows from a difference identity that will also
give the first variation of the objective. Put $E_i=e_i/D_i$. Then
\begin{equation}\label{eq:cubic-primitive}
 \rho_i q_i=E_{i-1}-E_i .
\end{equation}
In fact, after multiplication by $D_{i-1}D_i$, the right side becomes
$(D_i+D_{i-1})q_i-D_iq_{i-1}-D_{i-1}q_{i+1}$. The last two
terms sum to $-[q_{i-1},q_{i+1}]q_i$ by the planar determinant
identity, leaving $k_{i-1}q_i$. Summation gives $\sum_i\rho_i q_i=0$.
Thus $\psi=s\rho/H$ has mass $s$ and barycenter $z$. At $s=2$ this
is the reconstruction in \cite[(3.3)--(3.5)]{BFZ}.

Rational vertices give rational coefficients in \eqref{eq:cubic-rho},
so every normalized entry belongs to $\Q(z_1,z_2)$. The barycenter
recovers both coordinates from these entries. The unnormalized
tuple recovers $s$ by summation and hence also the normalized tuple.
This argument allows even transcendental $s$ or $z_i$. It gives
no primitivity assertion for a single entry.
\end{proof}

\paragraph{Change of coordinates.}
For $T(x)=Bx+t$ invertible put $\beta=|\det B|$. Transport a slack
to $d_i L_i\circ T^{-1}$ on the corresponding side, with $d_i>0$.
Its gradient becomes $d_i B^{-\mathsf T}\nabla L_i$. The absolute
minor of two successive gradients gains $d_id_{i+1}/\beta$, and
each $A_i$ gains the same factor $(\prod_jd_j)/\beta$.
Thus the normalized entries are unchanged at corresponding vertices.
Using edge slacks again gives $d_i=\beta$. For $\det B<0$ take
$p'_i=T(p_{-i})$ to restore positive order. New side $i$ comes
from side $-i-1$ and new cell $i$ from cell $-i-2$.

The linear lift $(x,a)\mapsto(Bx+at,a)$ carries every feasible
tuple, relabelled with the vertices, to the fiber over $Tz$.
Every absolute triple minor is multiplied by $\beta$.
Hence the cubic and its maxima gain $\beta$, whereas the polar
area and its minimum gain $\beta^{-1}$ by inverse transpose.
In particular the minimizing point goes to $Tz_P$. For rational
$T$ the inverse is rational as well, preserving the point field.

\subsection{Strict maximization on a fiber}

The candidate $\psi$ recovers the point. To understand the
value we need an exact comparison with every other tuple on
the fiber. The loss from $\psi$ will be a positive quadratic
form in the displacement. Its strict sign will also settle
uniqueness when a competitor has zero entries.

\Needspace{14\baselineskip}
\begin{theorem}\label{thm:cubic}
For $s>0$ and $z\in\interior P$ the unique maximizer on $S_s(z)$
is $\phi^*(s,z)=\psi(s,z)$, with
\[
 \frac{\phi_i^*(s,z)}s=\lambda_{i-1}(z),\qquad
 F(\phi^*(s,z))=\frac{s^3}{2\Phi_P(z)}=\frac{s}{\mathcal V(s(z,1))}.
\]
On a fiber over $\partial P$ the cubic vanishes. Its maximum on
$S_s$ occurs only at $\phi_s^*=\psi(s,z_P)$ and satisfies
\begin{equation}\label{eq:cubic-global}
 F_s^*=\frac{s^3}{2V(P)},\qquad
 \Q(\phi_s^*/s)=K_P,\qquad \Q(\phi_s^*)=K_P(s),\qquad
 \Q(F_s^*/s^3)=K_V .
\end{equation}
\end{theorem}

\begin{proof}
Fix an interior $z$. A variation within the fiber preserves both
the barycenter and the total mass. The difference of two distinct feasible tuples has entries
of both signs, since their sums agree. We therefore work with signed closed chains
of vectors $t_iq_i$. The reduction in Appendix~\ref{sec:chains}
preserves closure but can change the mass, so we postpone the
mass constraint. Put
\[
 C_z=\bigl\{t\in\R^n:\textstyle\sum_i t_iq_i=0\bigr\},\qquad
 m(t)=\sum_i t_i,\qquad Q_z(t)=\sum_{i<j}[q_i,q_j]t_it_j .
\]
We show that $F=mQ_z$ on $C_z$ and that $Q_z$ is strictly negative
on nonzero variations of mass zero.

\emph{The quadratic reduction.}
Every triple of vertices in cyclic order has positive determinant
after lifting. Indeed, viewed from $p_i$, the rays to the remaining
vertices lie in the angle of size less than $\pi$ between the two
incident sides. Consecutive rays in the list starting at $p_{i+1}$
turn positively, since $p_i$ lies strictly to the left of each
intervening edge. Hence the rays occur in strictly increasing order
within this angle. Now expand, as in \cite[Lemma~9.3]{Kato},
\[
 \sum_{i<j} t_i t_j
    \det\Bigl(u_i,u_j,\sum_a t_a u_a\Bigr).
\]
Repeated indices give zero, and each triple $i<j<k$ occurs with
signs $+,-,+$ from the pairs $(i,j),(i,k),(j,k)$. The sum is
therefore $F(t)$. For $t\in C_z$ the final row is $m(t)(z,1)$,
giving $m(t)Q_z(t)$. Moreover $Q_z$ on $C_z$ is independent of
the starting index. Moving the first term to the end changes only
the signs of the pairs through it, whose sum is
$[t_0q_0,\sum_{j>0}t_jq_j]=0$.

\emph{The mass constraint.}
The deletion argument of Lemma~\ref{lem:chain-index} in
Appendix~\ref{sec:chains} gives a linear functional $f$ on $C_z$
such that $Q_z$ is strictly negative on $\ker f$ away from zero.
To pass from $f$
to $m$ we use the positive tuple $\rho$ of \eqref{eq:cubic-rho}.

Let $\mathcal B_z$ be the symmetric bilinear form of $Q_z$.
By \eqref{eq:cubic-primitive} the prefix sum
$P_i=\sum_{j<i}\rho_jq_j$ is $E_{n-1}-E_{i-1}$, and the suffix
sum is $-P_i-\rho_iq_i$. Thus the coefficient of $w_i$ in
$2\mathcal B_z(\rho,w)$ is
\[
 [P_i,q_i]+[q_i,-P_i-\rho_iq_i]
     =2[P_i,q_i]=2\bigl(1+[E_{n-1},q_i]\bigr),
\]
since $[E_{i-1},q_i]=-1$. On $C_z$ this gives
$\mathcal B_z(\rho,w)=m(w)$, so the derivative in direction $w$
is $2m(w)$ and $Q_z(\rho)=m(\rho)=H>0$. In particular $f(\rho)\ne0$.
For $0\ne w\in C_z$ of mass zero, $w-f(w)\rho/f(\rho)$ lies in
$\ker f$ and is nonzero, since $m(\rho)>0$. By orthogonality,
\[
 0>Q_z\left(w-\frac{f(w)}{f(\rho)}\rho\right)
   =Q_z(w)+H\left(\frac{f(w)}{f(\rho)}\right)^2 .
\]

\emph{The two maxima.}
Write any $t\in S_s(z)$ as $s\rho/H+w$. Then $w\in C_z$ and
$m(w)=0$. Hence
\[
 F(t)=sQ_z(t)=\frac{s^3}{H}+sQ_z(w)\le\frac{s^3}{H},
\]
with equality precisely for $w=0$. This includes competitors with
zero entries. Proposition~\ref{prop:cubic-cells} supplies the
positive attaining tuple.

For any $t\in S_s$, the barycenter $\sum_i t_i p_i/s$ lies in $P$.
If it lies on side $j$, then $\sum_i t_i L_j(p_i)=0$. Each summand
is nonnegative and only the endpoints of that side have zero slack.
Thus at most two entries of $t$ are positive and $F(t)=0$.
Among interior fibers the positive maximum is largest exactly at
$z_P$ by Lemma~\ref{lem:polar-minimum}. This proves existence and
uniqueness on the closed simplex. The tuple fields follow by
Proposition~\ref{prop:cubic-cells}, and inversion of $1/(2V(P))$
recovers the scalar field.
\end{proof}

For rational $s>0$ the tuple and value generate $K_P$ and $K_V$
without normalization. For general $s$ we have
$\Q(s,F_s^*)=K_V(s)$, but the value alone can lose the scale.
On the unit triangle, $F$ is a product of three variables. The
arithmetic--geometric mean inequality gives equal entries $s/3$
and maximum $s^3/27$. Both normalized fields are rational. At
$s=\sqrt2$ both unnormalized fields are $\Q(\sqrt2)$, whereas at
$s=\sqrt[3]{2}$ the tuple still recovers the irrational mass and
the maximum is $2/27$.

\subsection{The lattice factor and the two normalizations}

\begin{corollary}\label{cor:cubic-scale}
Take a link in $\mathcal G_k$ and a rational height frame $A$ as in
Proposition~\ref{prop:toric-polar}. Use its coordinate polygon $P$
in \eqref{eq:cubic-simplex}. Here $u_i=(p_i,1)$ denotes a
coordinate lift. The primitive normal in the original lattice
of Section~\ref{sec:09} is $u_i A$. Then
\[
 \sum_i(\phi_s^*)_i u_i A=\frac{s}{3}b,\qquad
 F_s^*=\frac{s^3}{27\Delta_A v},\qquad
 \Q(\phi_s^*/s)=K_b,\qquad \Q(F_s^*/s^3)=\Q(v).
\]
In the original integral chart of
Proposition~\ref{prop:toric-realization} we have
\begin{equation}\label{eq:cubic-modulus}
 M(P)=F_3^*=\frac1v,\qquad
 F_2^*=\frac8{27v},\qquad
 \frac{27}{32}F_2^*=\frac{M(P)}4=\frac1{4v},
\end{equation}
where $M(P)$ is Kato's modulus \cite[\S3]{Kato}.
\end{corollary}

\begin{proof}
The optimal image in the chosen frame is $s(z_P,1)$. Apply
\eqref{eq:toric-polar} and \eqref{eq:metric-fields} to
\eqref{eq:cubic-global}. Using the original normals in the cubic
multiplies each absolute minor by $\Delta_A=|\det A|$, cancelling
the frame denominator even for an orientation reversal. In
\eqref{eq:toric-forward} we have $A=I$, giving the displayed
specializations and $\mathcal V(b)=3v$.
\end{proof}

At sum three the optimal image is the Einstein Reeb vector.
At sum two it is $2b/3$, the normalization used for trial charges.
Theorem~\ref{thm:A} now gives the sharp degree $B(n)$ of $M(P)$
on $\mathcal A_n$, and at every such degree maximum the value
generates the joint field of the optimizing parameters at either
sum. The comparison concerns real extrema. The appearance of the
same coordinates in Appendix~\ref{sec:C} leaves the likelihood
equations there a separate problem.

\section{Holographic central charges and mesonic R-charges}\label{sec:13}

We now return to the physical question that motivated our investigation. To what extent does the geometry of the internal manifold constrain the observables of a four-dimensional superconformal field theory? In the AdS/CFT correspondence, the volume of a Sasaki--Einstein five-manifold determines the leading holographic central charges, while its Reeb vector encodes information about the protected mesonic spectrum. Our results allow us to examine how the arithmetic properties of these two observables are related.

The distinction between an extremal value and the point at which it is attained has played a central role throughout this paper. In Section~\ref{sec:cubic}, we saw that the maximum of the determinant cubic determines the reciprocal volume, whereas the maximizing parameters determine the Reeb vector \eqref{eq:cubic-modulus}. In the dual field theory, this distinction acquires a physical interpretation through the relation between conformal anomalies and superconformal $R$-charges. We first examine the consequences of our degree bounds for the central charges and then ask how much of their arithmetic information can be recovered from a single protected operator.

\subsection{Volume minimization, \texorpdfstring{$a$}{a}-maximization and conformal anomalies}

In a four-dimensional unitary $\mathcal N=1$ superconformal field
theory, a trial $R$-symmetry $R_t$ can mix with anomaly-free
abelian flavor currents. The principle of $a$-maximization
\cite[(1.3)--(1.8)]{IW} identifies the superconformal symmetry
as a local maximum of
\[
 a_{\rm trial}=\frac{3}{32}
 \bigl(3\operatorname{Tr}R_t^3-\operatorname{Tr}R_t\bigr)
\]
where the traces run over Weyl fermions. The variations must
include the full space of admissible mixing, accounting for any
accidental symmetries.

Passing from the Reeb vector to the trial $R$-symmetry changes
the total weight from three to two. In the toric model, a trial
point assigns a nonnegative parameter
$\phi_i$ to each vertex of the diagram, with $\sum_i\phi_i=2$.
Use the integral chart of \eqref{eq:cubic-modulus}, in which
$u_i$ are the primitive inward normals. The baryonic directions
form the kernel of $\phi\mapsto\sum_i\phi_i u_i$
\cite[\S9]{Kato}. Maximizing over these directions at fixed image gives
the fiber problem of
Theorem~\ref{thm:cubic}. Varying the image then amounts to
minimizing the polar area.

To compare the values of the two variational problems, divide
the trial anomaly by the square of the five-form flux. In the
toric description the leading symmetric cubic anomaly tensor
has entries $\tfrac12|\det(u_i,u_j,u_k)|$
(see \cite[(4.17)]{BPT} and \cite[(2.9)]{LeeRey}). Repeated
indices contribute zero. Each distinct triple occurs in $3!$
orders, so the coefficient of $F$ in \eqref{eq:cubic-simplex}
is $(9/32)(1/2)3!=27/32$. Since $F_2^*=8/(27v)$, the optimized
cubic contributes $1/(4v)$.

This computation gives a global maximum on the model simplex.
To use it in a particular theory one must identify the admissible
symmetries, check that the maximizing point represents the physical
local maximum and verify the leading trial anomaly throughout
the mixing family. In particular, $\operatorname{Tr}R_t$ must be
subleading across that family. Its suppression at the exact
$R$-symmetry alone would give no control over trial variations.
Identifying the vertex parameters with charges of elementary
matter fields would require further information about the theory.

We can also read off the coefficient directly from the geometry. Assume a D3-brane dual described by classical
two-derivative type IIB supergravity on $\mathrm{AdS}_5\times Y$,
with constant dilaton and no three-form flux. Let the five-form
flux $N_{\rm D3}$ tend to infinity at fixed $Y$ with $\Ric_g=4g$.
The sphere ratio in \cite[(1.3) and footnote~2]{MSY} and the
convention illustrated in \cite[(3.11)]{OY} give
\begin{equation}\label{eq:anomaly}
 a=a_0N_{\rm D3}^2+o(N_{\rm D3}^2),\qquad
 a_0=\frac{\pi^3}{4\Vol_g(Y)}=\frac1{4v}.
\end{equation}
Both $a/N_{\rm D3}^2$ and $c/N_{\rm D3}^2$ tend to $a_0$, in
agreement with \eqref{eq:cubic-modulus}. The round sphere gives
$a_0=1/4$. Subleading terms and exact central charges at finite
flux require separate information. For example, in the class of
toric quivers without adjoint matter dual to smooth links considered
in \cite[(11)--(15)]{ALS}, the calculation of $c-a$ gives $1/16$
per node.

The relation $a_0=1/(4v)$ provides a direct link between the arithmetic of Sasaki--Einstein volumes and that of holographic conformal anomalies. Since inversion and multiplication by a nonzero rational number preserve the generated field, we have
\[
 \Q(a_0)=\Q(v).
\]

Theorem~\ref{thm:C} therefore yields a topological constraint on the algebraic degree of the leading central-charge coefficient. For an internal manifold $Y\in\mathcal G_k$,
\[
 [\Q(a_0):\Q]\leq 2k^2+k+1,\qquad k=b_2(Y).
\]

This bound depends only on the second Betti number of the internal manifold and requires no explicit knowledge of its Einstein metric.

The result also allows information about the Reeb dynamics to be inferred from the arithmetic of the central charges. For $k\geq1$, any leading coefficient of degree greater than $2k+1$ requires a Reeb vector of rank three. The two pentagons of Theorem~\ref{thm:comparisons} illustrate the remaining freedom. Although their associated internal manifolds are diffeomorphic and their Reeb vectors have the same rank, the corresponding holographic predictions have algebraic degrees eight and eleven.

It is important to distinguish the algebraic degree of the coefficient from its magnitude. Corollary~\ref{cor:shrinking} shows that, for every fixed $k\geq1$, the geometric expression $1/(4v)$ can become arbitrarily large while retaining the maximal algebraic degree $D(k)$. Realizing the sharp degree bound in field theory requires a suitable dual for a degree-maximizing link. Realizing unbounded coefficients would require such duals along a sequence of links whose volumes tend to zero. In each individual large-flux limit, the internal geometry remains fixed.

\subsection{Conformal anomalies and the protected mesonic spectrum}

Conformal anomalies and operator dimensions characterize different aspects of a superconformal field theory. The former encode global properties of the theory, while the latter describe its local operator spectrum. In a holographic description, both are sensitive to the geometry of the internal manifold. It is therefore natural to ask whether the arithmetic of the conformal anomalies places constraints on the dimensions of protected operators.

For toric Sasaki--Einstein manifolds, this question can be approached through the relation between the volume and the Reeb vector. The volume determines the leading central-charge coefficient, whereas a regular character on the cone probes a single integral linear combination of the Reeb coordinates. The field equality established in Theorem~\ref{thm:C} at maximal volume degree provides the connection between these two quantities.

A regular character $\chi^m$ on the cone, with nonzero exponent
$m\in S$, has numerical Reeb weight $\Delta_m=\langle b,m\rangle$
(Section~\ref{sec:12}). We use the positive phase of
\eqref{eq:character-weight}, angular period $2\pi$ and
$\langle b,\mu\rangle=R^2/2$. To interpret the weight, suppose
that the normalized geometric action agrees with the exact
superconformal symmetry and that $\chi^m$ corresponds to a
nonzero surviving mesonic scalar chiral primary $\mathcal O_m$.
The holomorphic volume form has Reeb weight three and $R$-charge
two. This fixes the conversion from weights to charges, and
chiral shortening then fixes the protected dimension
\cite[(2.4)--(2.8) and (3.1)--(3.5)]{BFZ},
\begin{equation}\label{eq:mesonic-charge}
 R(\mathcal O_m)=\tfrac23\Delta_m,\qquad
 \dim_{\rm SCFT}\mathcal O_m=\tfrac32R(\mathcal O_m)=\Delta_m .
\end{equation}

The rational factor in \eqref{eq:mesonic-charge} preserves the
field. Theorem~\ref{thm:D} therefore gives
$\Q(R(\mathcal O_m))=\Q(\Delta_m)\subseteq K_b$. The coefficient
field $\Q(a_0)=\Q(v)$ is also contained in $K_b$. These two
inclusions alone do not say whether the charge belongs to
$\Q(a_0)$.

Now suppose that the volume has degree $D(k)$. By
Theorem~\ref{thm:C}, $K_b=\Q(v)=\Q(a_0)$, and hence
\[
 \Q(R(\mathcal O_m))=\Q(\Delta_m)\subseteq K_b=\Q(a_0)
\]
for every matched monomial. A single charge recovers the entire coefficient field precisely
when its weight generates $K_b$. Theorem~\ref{thm:D} supplies a
regular character with such a weight on each cone. To obtain
the equality $\Q(R(\mathcal O_m))=\Q(a_0)$ from that character,
one still needs the operator match.

The pentagon $P_{11}$ illustrates the distinction. In the coordinates
of Section~\ref{sec:diagrams}, the exponent $(1,0,0)^{\mathsf T}$
pairs with the five lifted vertices as $(0,1,3,2,0)$, so its
character is regular. Its weight is the first Reeb coordinate
$3t$, where $t$ generates the degree-eleven field in the proof
of Theorem~\ref{thm:comparisons}. A matched primary would have
$R$-charge $2t$. By contrast, the height character has weight
three (Section~\ref{sec:12}) and detects only $\Q$.

At rank two even distinct characters can have the same weight.
In the diagram $Q$ of Section~\ref{sec:02} for $Y^{2,1}$,
the height-last coordinates give
\[
 b=(-4+\sqrt{13},0,3),\qquad v=\frac{46+13\sqrt{13}}{324}
\]
as in Section~\ref{sec:rank-two}. Our $v$ agrees with
the volume formula of Martelli and Sparks \cite[(8.4)]{MartelliSparks}.
The two columns $(1,-1,1)^{\mathsf T}$ and $(1,0,1)^{\mathsf T}$
of the Hilbert basis in \cite[Example~3.9]{CN} pair with the lifts of
$(-1,0),(-1,-1),(1,0),(0,1)$ as $(0,1,2,0)$ and $(0,0,2,1)$,
respectively. Thus they are regular. Since $0\in\interior Q$, every
nonzero regular exponent has positive integral last coordinate.
These two have last coordinate one, so both are indecomposable.
Their common weight $\sqrt{13}-1$ generates the quadratic
field, whose degree lies below $D(1)=4$. In the diagram $H$ for
$Z^{3,2}$ the rank is again two, yet the predicted coefficient
has degree three by the cubic in Section~\ref{sec:rank-two}
from the volume formulas of Oota and Yasui
\cite[(3.1)--(3.3) and (3.9)]{OY}.

At rank three distinct characters have distinct weights. For
each fixed $k\ge1$ and any prescribed positive integer $h$,
Theorem~\ref{thm:D} gives a maximizing link of arbitrarily small
volume with at least $h$ indecomposable regular characters whose
weights each generate the common field. Indecomposability
concerns factorization of monomials. It implies neither a
single-trace interpretation nor survival under finite-rank
relations, and gives no bound on dimensions or guarantee of
operator independence. For the separate question of degrees
and rational linear spans of elementary quiver charges under
toric duality see \cite[\S6 and Table~3]{Hanany}.

Several questions remain open. On the geometric side, Theorem~\ref{thm:C} establishes a linear upper bound of $2k+1$ for the volume degree at Reeb rank two, in contrast to the quadratic growth attained at rank three. Determining the sharp bound at rank two would further clarify how the dynamics of the Reeb flow constrain the arithmetic of Sasaki--Einstein volumes. More generally, it would be interesting to determine which algebraic degrees can occur for a fixed second Betti number and how these possibilities depend on the underlying toric diagram.

On the field-theoretic side, a natural next step is to identify explicit quiver gauge theories dual to geometries attaining the maximal degree $D(k)$. The degree-eleven pentagon $P_{11}$ provides a concrete starting point. An independent determination of the central charges through $a$-maximization would offer a direct test of the geometric prediction. One could then investigate whether the same theory contains a surviving mesonic chiral primary whose protected dimension generates the full degree-eleven field. Extending such a construction to arbitrary $k$ would address whether the unbounded algebraic complexity exhibited by the geometry is realized by an explicit family of superconformal field theories.

The MSY conjecture suggested that the arithmetic of Sasaki--Einstein volumes might be governed by the dimension and the dynamics of the Reeb flow. Our results show that, even in dimension five and at fixed Reeb rank, the algebraic degree can grow without bound. Within the compact simply connected toric class, topology restores a sharp constraint through the second Betti number. Through the AdS/CFT correspondence, this constraint extends to the leading holographic conformal anomalies and, at maximal degree, reveals an arithmetic connection with the protected mesonic spectrum.

\Needspace{12\baselineskip}
\phantomsection
\addcontentsline{toc}{section}{Formalization and disclosures}
\label{sec:methods}
\subsection*{Formalization and code availability}
Machine-checked proofs in Lean~4 using Mathlib support the principal
results of this paper. Each of Theorems A--D combines several formal
results. We use conventional arguments for some geometric and
topological steps. The repository
\href{https://github.com/YangQ411/polar-volumes-lean}{\emph{Polar~Volumes~Lean}}~\cite{QuPolarVolumesLean}
contains the proofs, exact arithmetic computations, a guide to the scope
of verification and instructions for independent reproduction.
Version~1.0.0 is archived on \href{https://doi.org/10.5281/zenodo.25730492}{Zenodo}.

\subsection*{AI use and contributions}
I developed a research framework. For this study, I employed OpenAI's
GPT-6.3 Astra as the primary AI model within this framework. AI systems
contributed substantially to the discovery and formulation of
mathematical theorems and carried out most of the proof construction,
with the formalized portions of the proofs undergoing multiple rounds of
verification in Lean~4. My role primarily involved defining the research
questions, establishing research priorities, evaluating and approving
the results at each stage, and providing ideas and guidance for
subsequent investigations. I also drafted and revised the manuscript
with assistance from GPT-6.3 Astra.

\subsection*{Acknowledgements}
I thank the contributors to Lean, Mathlib and SymPy for developing and
maintaining the software used in this work.

\appendix
\section{Exact certificates for the examples}\label{sec:A}
For the pentagons in Table~\ref{tab:ranks} we separate the search
for a critical point from the proof of its arithmetic properties.
The witnesses in Section~\ref{sec:pent-witnesses} can be checked
directly, without choosing among resultant factors. We must first
identify the real minimum (Section~\ref{sec:pent-isolation}) and
then determine its rank and both degrees (Section~\ref{sec:pent-degrees}).
Section~\ref{sec:W-scalar} gives a separate proof for the
quadrilateral $W$.

\subsection{Two tests in a power basis}\label{sec:pent-tests}

For the pentagons abbreviate $P_{11}$ to $P$ and return to the
unscaled affine slacks $L_i$ of Section~\ref{sec:diagrams}. For
diagram $D$ use $J,N_D$ for $J_*,N_*$ in
\eqref{eq:slack-example} and write $\rho=N_D/(27J)$ at the minimum.
In a homogeneous triple $W$ denotes a denominator.

The two tests use different parts of the same power basis. Linear
relations among the coordinates determine rank. Linear relations
among powers of the value determine its degree. Let $f\in\Z[T]$ be primitive irreducible
of degree $m$, let $t$ be its root in a specified real interval, and
give polynomials $X,Y,W,U,V$ with integral coefficients. We will use
\begin{equation}\label{eq:data}
 z=\left(\frac{X(t)}{W(t)},\frac{Y(t)}{W(t)}\right),\qquad
 \rho=\frac{U(t)}{V(t)} .
\end{equation}
For a polynomial $B(x,y)$ of total degree $b$ put
$B^\sharp=W^bB(X/W,Y/W)$. Write $s_i=L_i^\sharp$.
The checks in $\Z[T]$ or $\Q[T]$ are
\begin{equation}\label{eq:remainders}
\begin{split}
 F^\sharp&\equiv G^\sharp\equiv 0\pmod f,\\
 V W^{n-\deg N_D} N_D^\sharp &\equiv 27 U\prod_i s_i\pmod f .
\end{split}
\end{equation}
If $W,V,s_i$ are positive at $t$, the first line gives stationarity
in the interior and the second identifies the normalized volume.
This procedure differentiates before substituting the algebraic point.

\begin{lemma}\label{lem:two-tests}
Suppose \eqref{eq:data} holds at the minimizing point, with $f$ irreducible as above. The rank is the column rank of the
coefficient matrix of $X,Y,W$ reduced modulo $f$ in the power basis
over $\Q$. Suppose a prime $p$ preserves the degree of $f$ and that
$V$ is invertible in $\mathcal A=\mathbb F_p[T]/(\bar f)$.
Put $u=\bar U/\bar V$ in $\mathcal A$. If the coefficient columns
\[
 1,\ u,\ u^2,\ldots,u^{m-1}
\]
have nonzero determinant in the power basis of $\mathcal A$, then
$\Q(\rho)=\Q(t)$.
\end{lemma}
\begin{proof}
The frequencies $3(x,y,1)$ have a common nonzero multiplier $W(t)/3$
taking them to $(X(t),Y(t),W(t))$. Rational linear relations are
unchanged. Apply \eqref{eq:example-dictionary} and use the power basis of $\Q(t)$.
For the second test work over $\Z_{(p)}$, where the leading
coefficient of $f$ is a unit. The quotient by $f$ is free on the
same power basis. Multiplication by $V$ has unit determinant by the
hypothesis modulo $p$, so the inverse of $V$ exists already over this
local ring. The power determinant for $U/V$ therefore reduces to the
one in the statement. It is nonzero over $\Q$, which gives the full
degree $m$.
\end{proof}

For each pentagon $t$ is a nonzero rational multiple of one
coordinate of $z$, and \eqref{eq:data} puts both coordinates in
$\Q(t)$. Thus the tests give
$\Q(x,y)=\Q(t)=\Q(\rho)$. They answer different questions. In the
octic field, for instance, three independent frequencies would be
compatible with a scalar lying in a proper subfield. The second test
rules this out.

\subsection{The two pentagonal witnesses}\label{sec:pent-witnesses}
For the pentagons we use the same method with different choices of
scale. In $O$ we keep the first Reeb coordinate $T=3x$ to facilitate
comparison with the literature. In $P$ we use $T=x$.
The numerators are
\begin{align*}
 N_O&=-x^2+2xy-y^2+20x-2y+26,\\
 N_P&=-9x^2+48xy-4y^2+24x+38y+20 .
\end{align*}
For example, at a trial generator $(a,b,c)$ with $c>0$ and
$(a/c,b/c)$ interior to $O$, the sphere ratio extends from $c=3$
by homogeneity of degree $-3$ as in Section~\ref{sec:09}. This gives
\[
 \rho_O(a,b,c)=
 \frac{-a^2+2ab-b^2+20ac-2bc+26c^2}
 {(a-b-c)(4a-b-c)(a+c)(a-b+2c)(3a-b+2c)}.
\]
Here the first two factors both have the opposite sign to the
corresponding positive slacks. This is the function of
\cite[Example~5.7]{CN}.

\paragraph{Finding a candidate.}

Write $[c_0,\ldots,c_s]$ for $\sum_{j=0}^s c_j T^j$.
Eliminating $y$ from $F,G$ gives the following two primitive
factors.
\begin{align*}
 f_O={}&[419904,2421738,2191212,502308,-128349,\\
        &\hspace{20mm}-63651,-3451,1297,144],\\
 f_P={}&[-1058400,2681280,20696256,-17137176,\\
        &-134353466,-116153502,73638846,119959623,\\
        &25920,-37931328,-5038848,4723920].
\end{align*}
The octic already occurs in the proof of
\cite[Proposition~5.5, (5.3)]{CN}. In their notation $s=2$,
$\sigma=3$ and $P_3(T)=4 f_O(T)$. Their exclusion of rational
roots is sufficient for irregularity. For the present question we
need irreducibility and a separate calculation in the value field.

A resultant factor suggests a coordinate. To recover the other
coordinate, one can work in $\Q[T]/(f_D)$ and look for a common
root in $y$ after setting $x=T/3$ or $x=T$. To represent a field
element $\alpha$ by a short fraction $A/B$, solve the linear
equation $A-\alpha B=0$ in the power basis for the coefficients
of two low-degree polynomials with $B\ne0$ in the field. The
proof starts with the following fractions and checks them directly.

\medskip\noindent\textbf{The octic.}
Set $(X,Y,W)=(TC,B,3C)$, where
\begin{align*}
 C&=[136746,32136,-21227,-5160,-144],\\
 B&=[177336,48222,-163896,-91484,-11567],\\
 U&=[12308208,9051079,872765,-620397,-110160],\\
 V&=[56127168,-12691161,-8215452,8232615,2217342].
\end{align*}
The Reeb vector is $(t,B(t)/C(t),3)$.

\medskip\noindent\textbf{The degree-eleven example.}
Set $(X,Y,W)=(TB,A,B)$, $(U,V)=(2C,27E)$ with
\begin{align*}
 B={}&[-13476,19166,84688,113896,51113,\\
      &\hspace{15mm}-43841,-52410,-20736,19440],\\
 A={}&[-1200,8312,7312,-7360,-2678,-6596,-17889,25119,-5670],\\
 C={}&[-4382,-48179,360756,-871282,1266566,\\
      &\hspace{15mm}5923596,2427408,-1609632,-1224720],\\
 E={}&[176400,-307440,-2354352,765852,2186827,\\
      &\hspace{15mm}-3081392,-1310925,2402352,-74547].
\end{align*}
The Reeb vector is $(3t,3A(t)/B(t),3)$.

\subsection{Real isolation and exact identities}\label{sec:pent-isolation}

The following intervals $I$ specify $t$ uniquely. Entries to the
right of the endpoint signs in Table~\ref{tab:intervals} are lower bounds throughout the closed interval.

\begin{table}[htbp]
\centering
\caption{Isolating intervals and lower bounds for the pentagons.
The signs refer to the two endpoints, in increasing order.}
\label{tab:intervals}
\small\setlength{\tabcolsep}{4pt}
\begin{tabular}{@{}cccrrrr@{}}
\toprule
 & $1000I$ & signs of $f$ & $f'$ & $W$ & $V$ & $\min s_i$\\
\midrule
$O$ & $[-212,-211]$ & $-,+$ & $1\,500\,000$ & $387\,000$ & $58\,000\,000$ & $359\,000$\\
$P$ & $[1553,1554]$ & $-,+$ & $350\,000\,000$ & $17\,600$ & $356\,000\,000$ & $27\,400$\\
\bottomrule
\end{tabular}
\end{table}

For precision, compute each $s_i$ as a polynomial before taking bounds.
Start with $[l,h]=[0,0]$ and read the coefficients of each polynomial
from highest to lowest. For a coefficient $c$, replace $[l,h]$ by
the smallest interval containing $c+uv$ for
$u\in\{l,h\}$ and $v$ either endpoint of $I$. This is Horner evaluation
with interval products. Direct endpoint evaluation gives the two signs.
The intermediate value theorem and positivity of $f'$ prove the
isolation. Since $W>0$ and $s_i>0$, the actual
slacks $s_i/W$ are positive. The bound on $V$ justifies the
division in the volume formula.

For both lists the three remainders in \eqref{eq:remainders} are zero.
A short way to check the polynomial arithmetic is to put
$S=\prod_i s_i$ and $N=N_D^\sharp$. In each case $n=5$ and
$\deg N_D=2$. For $j=x,y$ reduce
\[
  (\partial_j N_D)^\sharp S
       -N\sum_i(\partial_j L_i)\prod_{l\ne i}s_l,
 \qquad
 VW^3N-27US
\]
by replacing $T^m$ by $-\sum_{i<m} f_iT^i/f_m$ after each
multiplication, where $f_i$ is the coefficient of $T^i$ in $f$.
Both expressions give the zero vector for each diagram.
This checks the lifted point without differentiating a relation
between $x$ and $y$. In particular the calculation determines
the scalar $\rho$ exactly.

\subsection{Field degrees and rational ranks}\label{sec:pent-degrees}

We give modular certificates small enough to work entirely with
vectors of lengths eight and eleven. Use $(m,p)=(8,5)$ for $O$ and
$(11,23)$ for $P$. The leading coefficients remain nonzero. In
$\mathbb F_p[T]/(\bar f)$ compute $a_0=T$, $a_{j+1}=a_j^p$.
The computations give $a_m=T$ and
\begin{align*}
 O:\quad a_4  &=[3,2,0,0,4,1,1,2],\\
 P:\quad a_1  &=[7,15,5,11,1,11,2,22,8,9,5].
\end{align*}
In each row the Euclidean algorithm gives
$\gcd(\bar f,a_j-T)=1$ for the displayed $j$. Indeed
$T^{p^m}-T$ has the elements of $\mathbb F_{p^m}$ as its simple
roots, so every irreducible factor of $\bar f$ has degree dividing
$m$. Every proper divisor divides the indicated $j$. The gcd
excludes all such factors. Thus $\bar f$ and hence $f$ are irreducible.

Reduction of $\rho$ is legitimate since $\bar V$ is nonzero of degree
less than $m$. In the same order as above, division gives
\begin{align*}
 u_O&=[2,0,0,3,1,2,4,2],\\
 u_P&=[5,4,2,11,12,16,22,21,0,12,22].
\end{align*}
One may check these lists simply by multiplying by $\bar V$ and
reducing to $\bar U$. Starting with $1$ and repeatedly multiplying
by the displayed vector gives determinants $2\bmod 5$ and
$18\bmod 23$, respectively, in Lemma~\ref{lem:two-tests}.
Consequently the normalized volumes have degrees eight and eleven.

It remains to determine the ranks. The polynomials $X,Y,W$
have degree less than $m$.
Taking rows indexed by the powers $(0,2,5)$ for $O$ and
$(0,2,9)$ for $P$ gives determinants $-8055854414208$ and
$-60051870720$, respectively. Both ranks are therefore three.
Under the identifications in \eqref{eq:example-dictionary}, this
completes the calculation of the rank and both degrees for the
pentagons in Table~\ref{tab:ranks}.

\paragraph{Reproducing the calculations.}
The companion script \texttt{verify.py}~\cite{QuPolarVolumesLean}
reconstructs the edge equations from the four vertex lists,
checks the specializations for $Q,H$ and verifies the two pentagon
certificates and the quadrilateral calculation below. The drawing in
Figure~\ref{fig:diagrams} uses the centers rounded to nine decimal
places, with interval evaluation after eighty rational bisections.
Neither the plotting precision nor the resultant search enters
the proof.

\subsection{The scalar degree of the quadrilateral}\label{sec:W-scalar}
The scalar equation $H(Z)=0$ below also follows from the volume
quartic of Cveti\v{c}, L\"u, Page and Pope
\cite[arXiv v4, (15)]{CLPP}. Take $(p,q,r,s)=(2,4,1,5)$.
With $Z$ denoting ordinary polar area, the normalized volume
is $2Z/27$, so their auxiliary variable is $80Z/729$.
Their polynomial then equals $-40H(Z)/10460353203$.
We give a planar derivation and an irreducibility certificate
modulo seven, independent of the coordinate eliminants in
Appendix~\ref{sec:C}. For $W=((0,0),(1,0),(3,1),(1,2))$
the successive slacks are
\[
 a=y,\quad b=1-x+2y,\quad c=5-x-2y,\quad d=2x-y.
\]
Each vanishes at its two endpoints and is strictly positive at
the other vertices. The consecutive determinants of the outward
normals are $1,4,5,2$. At the genuine minimum write $v_0$ for the
ordinary polar area. The two decompositions of the numerator
below pair the four slacks so that each pair, after rescaling,
sums to one. This will let us eliminate the coordinates while
keeping the area itself in the equations. We have
\[
 v_0=\frac{cd+4da+5ab+2bc}{2abcd}=\frac{N}{abcd},
 \qquad N=5-x+8y=c+10a=5b+2d.
\]
The logarithmic derivatives
\[
 X=-1/N+1/b+1/c-2/d,\qquad
 Y=8/N-1/a-2/b+2/c+1/d
\]
vanish there. Use the complementary fractions
$p=10a/N$, $1-p=c/N$ and $q=2d/N$, $1-q=5b/N$.
Then $abcd=N^4p(1-p)q(1-q)/100$. Put $t=20/N$ and
$w=p(1-p)$. Thus $t=4+q-3p$ and $w>0$. The area and stationarity
equations become
\[
 80v_0wq(1-q)=t^3,\qquad t(2p-1)=9w,\qquad
 3q(1-q)=t(1-2q).
\]
For the last two equations, subtract the right hand side from
the left. The differences, by expansion, are
\[
 \frac{10ac}{N^2}((1+3x)X+(2+3y)Y),\qquad
 \frac{10bd}{N^2}((5-x)X-yY)
\]
respectively. To eliminate $t$ and $q$, write $e=2p-1$,
$Q_0=4-2p-3p^2$, $R=e-Q_0$,
$U=R-Q_0$. Then $te=9w$, $qe=Q_0$, $(1-q)e=R$ and $Q_0R=3wU$.
In particular
\[
 G=Q_0R-3wU=9p^4-18p^3-26p^2+53p-20=0.
\]
Multiplying the area equation by $e^3$ and cancelling $3w^2$
gives $A v_0=B_0$ with $A=80eU$ and $B_0=243w\ne0$.
For
\[
 H(Z)=1024000Z^4+8294400Z^3-16956000Z^2-24485652Z-1594323
\]
polynomial division gives $A^4H(B_0/A)\equiv0\bmod G$.
For example this is checked by replacing $9p^4$ by
$18p^3+26p^2-53p+20$ in the cleared expression, from highest
degree down. Thus $H(v_0)=0$ without any branch selection.

Modulo seven, $H$ becomes $H_7=-2Z^4+2Z^3+2Z^2-2Z-3$,
and $Z^{49}$ reduces to $S=-3Z^3+Z^2-Z-3$. The identity
\[
 (-2Z^2-Z-2)H_7+(-Z^3-Z^2+2Z-3)(S-Z)=1
 \quad\text{in }\mathbb F_7[Z]
\]
excludes every factor of degree one or two. Hence $H_7$ is
irreducible. The degree is preserved, so Gauss's lemma gives
irreducibility over $\Q$. This proves $\delta(W)=4$.

\section{A finite certificate for the localized algebra}\label{sec:B}

We prove Proposition~\ref{prop:certificate}. Suppose the proposed
table defines an algebra generated by two elements satisfying
$g=h=0$ with $ND$ invertible. This gives a surjection from $A_P$
onto the proposed algebra. A proper quotient could pass this test
and lose part of the length that enters $F_P$. We therefore lift the proposed basis to polynomial
representatives and prove that they span $A_P$ itself. Their images
in the table certify independence. The only size bound required in
advance is Theorem~\ref{thm:uniform-length}.

\subsection{Obtaining a presentation}\label{subsec:certificate-presentation}

Remove duplicates from the rational input and consider lines through
pairs of distinct points. Retain the lines for which all the input
lies in one closed half-plane. The face on each retained line is the
convex hull of the inputs on that line. Indeed any convex combination
attaining equality in a supporting inequality uses only equality
points with positive weight. Sorting the points along the line
thus gives both endpoints. Conversely every edge arises this way
since its endpoints are extreme and belong to the input. All these
tests use rational arithmetic. Direct the edges to keep the hull on
the left and follow the cycle from its lexicographically least
vertex. Its length gives $n$, and the mean of its vertices gives $o$.

Equations \eqref{eq:normal-slack}, \eqref{eq:apex-form} and
\eqref{eq:valid-forms} now specify $N,D,g,h$. Write $s=ND$ and
$S=\Q[X,Y]$. An explicit presentation of the algebra is
\begin{equation}\label{eq:certificate-ring}
 A_P\simeq S[U]/(g,h,Us-1),\qquad v_P=N^2U .
\end{equation}
The maps sending $U$ to $s^{-1}$ and conversely are well defined by
the defining equations and fix all the generators upon composition.

Let $\pi:S\to A_P$ be the natural map. The following two facts allow
us to certify a basis using only polynomials in $X,Y$.
\begin{enumerate}[label=\textup{(\alph*)}]
\item The map $\pi$ is surjective. In fact, take a rational vector
space basis of $A_P$, represent its elements by fractions with
denominators powers of $s$ and multiply the entire basis by a
single power of $s$ clearing those denominators. Multiplication
by a unit is a linear isomorphism. The resulting basis therefore
lies in the image of $\pi$.
\item For $q,q'\in S$, equality of their images is equivalent to
the existence of $k\ge0$ and $b,d\in S$ such that
\begin{equation}\label{eq:saturation-witness}
 s^k(q-q')=bg+dh.
\end{equation}
Indeed, a class in $S/(g,h)$ vanishes upon localization precisely
when a power of $s$ kills it. This accounts for possible torsion
in the quotient before localization.
\end{enumerate}

\subsection{Data and checks}\label{subsec:certificate-checks}

Take $0\le l\le B(n)$ and equip the rational vector space $\Q^l$,
with standard basis $\epsilon_1,\ldots,\epsilon_l$, with a proposed
commutative unital algebra structure $R_0$. The data are the rational
coordinates of each $\epsilon_i\epsilon_j$ and of the identity $1_0$.
Extend the products by bilinearity. Check symmetry, associativity
and the unit laws on basis vectors. Multilinearity extends these
checks to all vectors. The scalar map is $t\mapsto t1_0$.

Two more vectors give the images of $X,Y$, defining a homomorphism
$\varphi:S\to R_0$. Supply $p_1,\ldots,p_l\in S$ and $r\in R_0$.
Require
\begin{equation}\label{eq:certificate-model}
\begin{gathered}
 \varphi(g)=\varphi(h)=0,\qquad \varphi(s)\in R_0^\times,\\
 \varphi(p_i)=\epsilon_i\quad(1\le i\le l),\qquad
 r\varphi(D)=\varphi(N).
\end{gathered}
\end{equation}
Check invertibility by solving $\varphi(s)a=1_0$ over $\Q$.
The equations so far concern only the proposed table. To check
spanning in $A_P$, we require the span of the representatives to
contain one and to be stable under multiplication by $X,Y$ after
localization. Write $[a]_j$ for coordinate $j$ of a vector. For
each of the following
$1+2l$ pairs require separate witnesses to \eqref{eq:saturation-witness}.
\begin{equation}\label{eq:certificate-spanning}
\begin{aligned}
 q&=1,    &q'&=\sum_{j=1}^l[1_0]_j p_j,\\
 q&=W p_i,&q'&=\sum_{j=1}^l[\varphi(W)\epsilon_i]_j p_j
 \qquad (W=X,Y,\quad 1\le i\le l).
\end{aligned}
\end{equation}
Thus each expansion suggested by the table must hold in the
localization, as certified by a polynomial identity checked
coefficient by coefficient in $S$.

\subsection{Soundness and existence}\label{subsec:certificate-sound}

Let a table pass the checks. The span of $\pi(p_1),\ldots,\pi(p_l)$
contains one by the first identity of \eqref{eq:certificate-spanning}
and is stable under multiplication by $\pi(X),\pi(Y)$ by the others.
It contains every monomial image by induction on degree and hence
every polynomial image. Surjectivity of $\pi$ gives the whole of
$A_P$.

In the other direction, \eqref{eq:certificate-model} extends
$\varphi$ to a map $\psi:A_P\to R_0$ with $\psi\pi=\varphi$, by
\eqref{eq:certificate-ring}. It sends our proposed spanning vectors to
the standard basis. Any linear relation between them therefore has all
coefficients zero. The representatives therefore form a basis in
$A_P$, so $l=L$ and $\psi$ is an isomorphism. Since $\varphi(s)=\varphi(N)\varphi(D)$ is a unit,
$\varphi(D)$ is a unit. Both $\psi(v_P)$ and $r$ multiply it to
$\varphi(N)$, so these two vectors coincide. Intertwining the two
multiplication operators now gives the output
\begin{equation}\label{eq:certificate-output}
 M_{ji}=[r\epsilon_i]_j,\qquad
 F_P(T)=\det(TI_l-M).
\end{equation}

Conversely choose a basis of $A_P$ with polynomial representatives
$p_i$ as above. Transport the multiplication, unit, map $\pi$ and
element $v_P$ along this basis to $\Q^L$. This gives
\eqref{eq:certificate-model}. Each expansion in
\eqref{eq:certificate-spanning} holds in $A_P$ by construction,
so \eqref{eq:saturation-witness} supplies all required identities.
The bound $L\le B(n)$ places this table within the search.

The zero-dimensional vector space is harmless if the same checks
are used on a presentation with zero localized algebra. Its only
element is the identity and a unit, its basis is empty, and its
determinant in \eqref{eq:certificate-output} equals one. The first
witness then requires $s^k=bg+dh$. Conversely this identity forces
$1=0$ after localization. Thus an empty table can never pass for a
polygon, by Proposition~\ref{prop:point-image}.

\subsection{A terminating search and the last test}\label{subsec:certificate-search}

Theorem~\ref{thm:uniform-length} bounds the table size but leaves
open how far to search for the polynomial identities.
At stage $t=1,2,\ldots$ try each size $0\le l\le B(n)$ with all
exponents, total degrees of nonzero polynomials, absolute numerators
and positive denominators of the data bounded by $t$. Each stage is
finite. Use any fixed ordering and stop at the first successful
certificate. The existence proof supplies a finite set of data,
which must occur by some stage. This determines the polynomial
\eqref{eq:certificate-output} without computing a minimum or even
knowing $L$.

The final test in Proposition~\ref{prop:equality-test} also
requires irreducibility over $\Q$. Clear denominators and remove
the content of $F_P$ to obtain a primitive integer polynomial $H$
of degree $L\ge1$.
If $L=1$ it is irreducible. Otherwise put $b=\lfloor L/2\rfloor$.
By Gauss's lemma, reducibility over $\Q$ gives an integer factor of
degree between one and $b$. Choose $b+1$ distinct integers at which
$H$ is nonzero. At each such integer the factor must take a signed
divisor of the corresponding value of $H$. Interpolate each of the
finitely many lists of divisors by a polynomial of degree at most
$b$, checking the degree range and exact divisibility over $\Q$.
Uniqueness of interpolation ensures that every possible smaller
integer factor would be found. Each success exhibits a proper
factorization. Combining this with the degree check proves
Proposition~\ref{prop:certificate}. The enumeration establishes
termination in principle and gives no estimate of practical cost.

\section{The Wachspress comparison}\label{sec:C}

On a common generic locus of real convex quadrilaterals with
neither opposite pair parallel, three complex counts occur in
the following order:
\[
 \underbrace{4}_{\text{fixed polar weights}}\qquad
 \underbrace{4}_{\text{general independent weights}}\qquad
 \underbrace{2}_{\text{general vertex data}} .
\]
The first two count distinct points on the open where the slacks
and adjoint are nonzero. The third counts critical points on the
smooth statistical open. For each polygon in this locus the last
two choices are generic in their respective spaces. The explicit
quadrilateral $W$ of Appendix~\ref{sec:W-scalar} will witness the
simplicity needed for this comparison.

The number four at $n=4$ is also the prediction of the first
preprint of Pavlov and Telen \cite[Conjecture~5.7]{PavlovTelenV1}
for the \emph{statistical} problem. In arXiv v2 the
conjecture concerns the adjoint, and the numerical formula is
conditional \cite[Conjecture~5.7 and Proposition~5.8]{PavlovTelenV2}.
Proposition~5.4 of v2 bounds the number of regular isolated
solutions for arbitrary weights without assuming the conjecture.
Our comparison concerns these versions. We make no assertion about
the wording of the published article \cite{PavlovTelen}.

Two issues intervene. Which logarithmic weights come from data?
And which points of the statistical model can the polygon chart
miss? Sections~\ref{sec:wach-model}--\ref{sec:wach-lines} separate
these questions. The margin calculation in
Section~\ref{sec:wach-margins} gives the intrinsic count.
Section~\ref{sec:wach-local} locates the two lost intersections,
one at each opposite crossing. After the exact calculation on $W$
we transfer the result to positive linear systems and compare the
preprint statements in Section~\ref{sec:wach-transfer}.
Indices start at zero and are read cyclically.

\subsection{From a polygon to a statistical model}\label{sec:wach-model}

Let $L_i(z)=c_i+w_i\cdot z$ be inward slacks for a bounded convex
$n$-gon with genuine sides in cyclic order. Write $v_i$ for the vertex
on sides $i,i+1$. All its other slacks are strictly positive. These
conventions allow both orientations. Put
\[
 [ij]=\det(w_i,w_j),\qquad
 k_i=|[i,i+1]|,\qquad D=\prod_i L_i,
\]
\[
 A_i=k_i\!\!\prod_{j\ne i,i+1}\!\!L_j,\qquad
 A=A_{\rm adj}=\sum_i A_i.
\]
The turns of the inward normals have a common sign $\epsilon$, so
$k_i=\epsilon[i,i+1]$. Fix these signs over the real coefficient field
before extending scalars to $\C$. The Wachspress probabilities in the
interior are $p_i=A_i/A$. Thus $\lambda_i(z)=p_i(z)$ in the
notation of Section~\ref{sec:cubic}. With the edge numbering there,
the vertex $v_i$ of this appendix is vertex $i+1$ of the polygon.
Here $p_i$ denotes a probability throughout. The polar of the translated polygon at $z$
has cyclic vertices $-w_i/L_i(z)$. Summing the areas of its triangles
with apex zero gives
\[
                  \Phi_P(z)=\frac{A}{2D}.
\]
With the positive cyclic order of Section~\ref{sec:03} and
$L_i=\ell_i=1-a_i\cdot z$ this gives $N=A/2$. Reverse a negatively
oriented list before making this identification. Multiplying each slack by a positive constant multiplies
all $A_i$ and $D$ by the product of the constants. An affine change
$z'=Bz+t$ transports the slacks by substitution and multiplies every
$k_i$ by $|\det B|^{-1}$. Thus probabilities transport unchanged and
polar areas change by a constant factor. This permits translation of
a rational interior point to zero and normalization of the rows there.

Write $J_+(x,y)=(-y,x)$ for the counterclockwise turn, so that
$J_+=-J$ for the clockwise turn of Section~\ref{sec:03}.
The vertex equations give
\[
 A_i(v_i-z)=\epsilon\left(
 \frac D{L_{i+1}}J_+w_{i+1}-\frac D{L_i}J_+w_i\right).
\]
Indeed $w_i\cdot J_+w_j=-[ij]$, so pairing both sides with
$w_i$ gives $-A_iL_i$ and pairing with $w_{i+1}$ gives
$-A_iL_{i+1}$. The right side telescopes on summation.
This proves the reconstruction identity $\sum_i A_i v_i=Az$.
Let $\mathcal M$ be the projective closure of $[A_0:\cdots:A_{n-1}]$,
let $S=\sum_i p_i$ in homogeneous coordinates, and take the smooth
locus with $S\prod_i p_i\ne0$ as the statistical open $\mathcal M^\circ$.
There we normalize $S=1$ and write $X(p)=\sum_i p_i v_i$.
The interior has the same image closure as the complex rational map.
Indeed, a homogeneous relation after substitution is a polynomial
vanishing on a real open set, hence identically zero. In each degree
these relations form the kernel of a linear substitution map, so the
description also commutes with extension of the coefficient field.

The parametrization identifies
\begin{equation}\label{eq:wach-chart}
 \mathcal U=\{z\in\A^2:AD\ne0\}
 \ \simeq\
 \{p\in\mathcal M^\circ:X(p)\in\mathcal U\}.
\end{equation}
In fact $A(X(p))p_i=A_i(X(p))$ holds by density on the entire
normalized chart. Together with reconstruction this gives inverse
morphisms there wherever $X(p)\in\mathcal U$ and all cells are nonzero.
This part of the model is automatically smooth. Determining the
complement of \eqref{eq:wach-chart} is a separate issue.

For complex data $u=(u_i)$ set $T=\sum_i u_i$. The form
$\sum_i u_i\,\dd\log p_i-T\,\dd\log S$ is invariant under rescaling,
including rescaling by a local unit, and annihilates the radial
direction. Its zeros on $\mathcal M^\circ$ for general data are counted
by the maximum likelihood degree. This count concerns complex critical
points, irrespective of whether they maximize a real likelihood.
Substitution on \eqref{eq:wach-chart} gives
\begin{equation}\label{eq:wach-residues}
 \omega=q\,\dd\log A-\sum_i\beta_i\,\dd\log L_i,\qquad
 q=-T,\qquad \beta_i=q+u_{i-1}+u_i .
\end{equation}
This formula also holds for $T=0$. On the indicated open the
isomorphism preserves the critical ideals, their local lengths and
simplicity, since the change of cotangent basis is invertible.

\begin{lemma}\label{lem:wach-data}
The image of the data in the space of weights is cut out by
$\sum_i\beta_i=(n-2)q$ and, for even $n$, also
$\sum_i(-1)^i\beta_i=0$. The kernel is zero for odd $n$ and the
alternating line for even $n$.
\end{lemma}
\begin{proof}
The equations follow by summing \eqref{eq:wach-residues}.
Conversely, iterate $u_i=\beta_i-q-u_{i-1}$. For odd $n$ cyclic
closure determines the initial value by division by two. For even
$n$ it requires precisely the alternating relation and leaves that
value free. Summation then gives $T=-q$ in both cases.
\end{proof}

For the polar form $\dd\log \Phi_P$ the weights $(q,\beta_i)$ are all
one. No nonzero multiple of this vector belongs to the data image.
This separates the exponents, but distinct exponents could give
the same form or different forms with the same number of zeros.
We therefore count the zeros in three cases. The polar vector is
fixed, the independent exponents vary freely, and the data exponents
vary in the image of Lemma~\ref{lem:wach-data}. We must also compare
the chart with the whole statistical open.

\subsection{The open quadric and its omitted lines}\label{sec:wach-lines}

Take $n=4$. The quadratic part of $A$ vanishes. To see this, choose
a general direction $e$ and an independent direction $f$. Divide the
quadratic part evaluated at $e$ by $\prod_i(w_i\cdot e)$. The result
telescopes by the identity
\[
 \frac{[i,i+1]\det(e,f)}{(w_i\cdot e)(w_{i+1}\cdot e)}
 =\frac{w_{i+1}\cdot f}{w_{i+1}\cdot e}
  -\frac{w_i\cdot f}{w_i\cdot e}.
\]
Regard $A$ and the slacks as linear forms with homogenizing coordinate
$Z$, even when $A$ is constant on $Z=1$. There are positive multiples
$U_0,U_2,V_1,V_3$ of $L_0,L_2,L_1,L_3$, respectively, with
\[
                   A=U_0+U_2=V_1+V_3 .
\]
Indeed on $L_0=0$ we have $A=L_2(k_0L_3+k_3L_1)$ in the affine plane.
The derivative of the bracket along $J_+w_0$ is $k_0[03]+k_3[01]=0$,
and its value at $v_0$ is positive. Subtract this constant times
$L_2$ from $A$. The remainder is a multiple of $L_0$, positive at
$v_1$. Rotation gives the second expression.

Since $A(v_0)>0$, the forms $A,U_0,V_1$ are a basis. Write
\[
 Z=hA+\iota U_0+jV_1,\qquad s=U_0/A,\quad t=V_1/A,\qquad
 H(s,t)=h+\iota s+jt,\quad h_{ab}=H(a,b).
\]
The four corners $00,10,11,01$ correspond in order to the vertices,
and $h_{ab}=1/A(v_i)>0$ there. The pair $02$ is parallel exactly
when $j=0$, since this says $Z$ is in the span of $U_0,U_2$.
Likewise $13$ is parallel exactly when $\iota=0$.
The chart $\mathcal U$ has coordinates $s,t$ with
$s(1-s)t(1-t)H\ne0$, by $(A,U_0,V_1)=(1,s,t)/H$ on $Z=1$.
Factoring each numerator and evaluating its coefficient at the
corresponding vertex gives
\begin{equation}\label{eq:wach-bilinear}
 p=H^{-1}\big(h_{00}(1-s)(1-t),\,h_{10}s(1-t),\,
                      h_{11}st,\,h_{01}(1-s)t\big).
\end{equation}

Set $\xi=s/(1-s)$ and $\zeta=t/(1-t)$. The closure is the scaled
Segre quadric
\[
 p_0p_2=\lambda p_1p_3,\qquad
 \lambda=\frac{k_0k_2}{k_1k_3}
        =\frac{h_{00}h_{11}}{h_{10}h_{01}} .
\]
Indeed, the two expressions for the ratio follow from $A_i$ and
\eqref{eq:wach-bilinear}. The quadric is smooth and irreducible by
diagonal scaling of the Segre surface. Its full statistical open
has the parametrization
\begin{equation}\label{eq:wach-torus}
 p=M^{-1}(h_{00},h_{10}\xi,h_{11}\xi\zeta,h_{01}\zeta),
 \qquad M=h_{00}+h_{10}\xi+h_{11}\xi\zeta+h_{01}\zeta,\quad
 \xi\zeta M\ne0,
\end{equation}
with inverse given by the scaled ratios to $p_0$. The original
chart is dense here and omits exactly the loci $\xi=-1$ and
$\zeta=-1$. In fact $M=(1+\xi)(1+\zeta)H$ wherever $s,t$ are defined.
On $\zeta=-1$ we have $M=-j(1+\xi)$, and on $\xi=-1$ we have
$M=-\iota(1+\zeta)$. Thus each finite intersection of opposite
supports contributes one omitted projective line with three points
deleted, the two coordinate endpoints and the point on $S=0$.
The two lines have no common point on the statistical open.

Reconstruction on the entire open gives
\[
 (A,U_0,V_1)(X(p))=
 \frac1M\big((1+\xi)(1+\zeta),\,\xi(1+\zeta),\,\zeta(1+\xi)\big)
\]
by evaluation at the vertices. Hence $\zeta=-1$ reconstructs to
$L_0=L_2=0$ and $\xi=-1$ to $L_1=L_3=0$. At the first finite
intersection $U_0,U_2$ are local coordinates and $V_1,V_3$ are
opposite units at the point. In homogeneous coordinates the four
entries are proportional to
\[
 (h_{00}U_2V_3,h_{10}U_0V_3,h_{11}U_0V_1,h_{01}U_2V_1).
\]
Substituting $(U_0,U_2)=\rho(a,b)$ and cancelling $\rho$ gives
a regular map of the exceptional direction line $[a:b]$ onto the
whole projective ruling, with $\xi=a/b$, $\zeta=-1$ away from its
endpoints. The other intersection has the same description upon
interchanging the two pairs. This explains precisely where the
affine inverse fails.

\subsection{The likelihood degree from the margins}\label{sec:wach-margins}

\begin{theorem}\label{thm:wach-likelihood}
For each real convex quadrilateral with four genuine sides the
Wachspress model has maximum likelihood degree two if neither
opposite pair is parallel, and one otherwise. For general data all
critical points are simple and lie in the image of \eqref{eq:wach-chart}.
\end{theorem}
\begin{proof}
On \eqref{eq:wach-torus} the two logarithmic coordinate vector fields
span the tangent space. Evaluating the score on them gives
\[
 u_1+u_2-T(p_1+p_2),\qquad u_2+u_3-T(p_2+p_3).
\]
For $T\ne0$ write $r=(u_0+u_1)/T$ and $w=(u_0+u_3)/T$.
The score therefore prescribes $p_0+p_1=r$, $p_0+p_3=w$.
These margins vary freely, as witnessed by data $(0,r,1-r-w,w)$.
Solving the two equations in the sum-one hyperplane leaves
\begin{equation}\label{eq:wach-margin}
 \begin{aligned}
 p&=(\tau,r-\tau,1-r-w+\tau,w-\tau),\\
 0&=F(\tau)=\tau(1-r-w+\tau)-\lambda(r-\tau)(w-\tau).
 \end{aligned}
\end{equation}
For $rw(1-r)(1-w)\ne0$, substituting $0,r,r+w-1,w$ excludes every
zero cell. The margin image of each omitted line is contained in
an affine line, since the normalized margins are linear and the
sum-one slice of a projective line is an affine line. Avoiding these
finitely many proper closed sets ensures transfer in both directions.

If $\lambda=1$ the sole root is $rw$. Otherwise the discriminant
\[
 [1+(\lambda-1)(r+w)]^2+4\lambda(1-\lambda)rw
\]
is nonzero generically, since at $r=w=1/2$ it equals $\lambda$.
The exclusions have a common nonempty open by irreducibility of
the margin plane. At every simple root, $\partial_\tau F\ne0$ makes
the margins local parameters on the quadric, so the score zero is
simple as well. Finally the determinant identity
$k_0k_2-k_1k_3=[02][13]$ follows by expanding the two-by-two minors
with the cyclic signs. It identifies the linear case with the
presence of a parallel pair.
\end{proof}

The two degrees agree with the scaled independence classification
of \cite[Example~2.10]{ClarkeEtAlIndependence}. Arrange the cells
in rows $(p_0,p_1)$ and $(p_3,p_2)$. The corresponding scaling matrix
with rows $(k_0,k_1)$ and $(k_3,k_2)$ has proportional columns exactly
in the linear case. The margin calculation also locates the generic
solutions relative to the specific polygon chart.

\subsection{Boundary multiplicity and a common generic locus}
\label{sec:wach-local}

Assume henceforth that neither opposite pair is parallel. By a
generic polygon locus we mean the intersection of the real
quadrilateral domain with a nonempty Zariski open in its parameters,
using cyclic labels and fixed determinant signs. All lengths and
counts are over $\C$.

\begin{theorem}\label{thm:wach-counts}
On a common generic polygon locus the following table gives the local
intersection lengths of the two coefficients of $AD\omega$ at each
indicated crossing, and the number of distinct critical points on
$\mathcal U$. The last row also counts the intrinsic critical points
on $\mathcal M^\circ$. General weights and general data are taken
separately for each fixed polygon in the locus.
\[
\begin{array}{lccc}
 \toprule
 &\textnormal{Each vertex}&\textnormal{Each opposite crossing}&
                 \textnormal{Points on }\mathcal U\\
 \midrule
 \textnormal{Polar weights} &1&4&4\\
 \textnormal{General independent weights}&1&4&4\\
 \textnormal{General vertex data}&1&5&2\\
 \bottomrule
\end{array}
\]
\end{theorem}
\begin{proof}
Write $(a,b,c,d)=(\beta_0,\beta_2,\beta_1,\beta_3)$ and
$m=a+b+c+d-q$. First assume $qabcdm\ne0$.
The line $A=0$ joins the two finite opposite crossings. It differs
from every support because $A$ is positive at each vertex. Every
support meets it at a finite point, so the five directions are
distinct. No three supports concur, since among any three there
is an adjacent pair.

Let $G_X,G_Y$ be the polynomial coefficients of $AD\omega$ in
affine coordinates $X,Y$. Their degree-four parts contracted with
$(X,Y)$ give $-mA_\infty D_\infty$, where the subscript denotes
the highest homogeneous part. Away from the five directions this
excludes a common zero at infinity. At each of the five directions
the only surviving term is a nonzero multiple of the gradient of
the vanishing factor. Consequently the two leading forms are
coprime and both have degree four, since a single binary quartic
has a projective zero. There is no common curve. B\'ezout's theorem
gives total affine length $16$. The same surviving-gradient test
on the affine boundary shows that only the four vertices and the
two opposite crossings are common zeros there. All six are zeros
by substitution. Localization at $AD$ deletes precisely their local
factors in the finite algebra, since $AD$ acts as a unit or a
nilpotent in each factor.

At a vertex take the two vanishing slacks as coordinates $U,V$.
After removing a unit the linear terms are $-a'V,-b'U$ for the
corresponding nonzero weights $a',b'$. They generate the cotangent
space, giving length one. At the opposite crossing $02$ use
$U=U_0,V=U_2$, so $A=U+V$. Write
\[
 \theta=c\,\dd\log V_1+d\,\dd\log V_3
       =\theta_U\,\dd U+\theta_V\,\dd V .
\]
This form is regular at the crossing. Up to a common unit the two
local equations are $Vf,Ug$, where
\[
             f=qU-aA-UA\theta_U,\qquad
             g=qV-bA-VA\theta_V .
\]
For the local intersection length $I$ we obtain
\[
 I(Vf,Ug)=I(V,U)+I(V,g)+I(f,U)+I(f,g)=3+I(f,g).
\]
Indeed $g(U,0)=-bU$ and $f(0,V)=-aV$. Additivity here follows from
the exact sequence in the local ring $\mathcal O$
\[
 0\longrightarrow\mathcal O/(x,z)
 \xrightarrow{\ \cdot y\ }\mathcal O/(xy,z)
 \longrightarrow\mathcal O/(y,z)\longrightarrow0.
\]
The intersections are isolated, so $y,z$ have no common nonunit
factor and cancellation proves injectivity.

The linear parts of $f,g$ have determinant $q(q-a-b)$. Off the
resonance $q=a+b$ the length is therefore four. At resonance the
quadratic terms of $Vf,Ug$ share the factor $bU-aV$, and
\[
 f+g=-AE,\qquad E=U\theta_U+V\theta_V,\qquad
 I(Vf,Ug)=4+I(f,E).
\]
Here $I(f,A)=1$ by the determinant $q$. Since $\dd E$ at the crossing
equals $\theta$ there, the length is five precisely when $\theta$
is nonzero on the tangent vector $(a/q,b/q)$ of $f=0$.
At $13$ interchange the two opposite pairs.

By Lemma~\ref{lem:wach-data}, simultaneous resonance
$a+b=c+d=q$ describes exactly the data image. For $q\ne0$ put
$\rho=a/q=1-w$ and $\sigma=c/q=1-r$. On the tangent vector at
$02$ we have $\dd A=1$, $\dd U_0=\rho$.
Using $jV_1=1-hA-\iota U_0$, $V_3=A-V_1$ gives the two tests
\[
 02:\quad -q H(\rho,1-\sigma)\ne0,\qquad
 13:\quad -q H(1-\rho,\sigma)\ne0 .
\]
Indeed the two logarithmic derivatives at $02$ are $-h-\iota\rho$
and $-h-\iota\rho-j$. Both tests hold at half margins by corner
positivity. These conditions and the nonzero residues thus hold
on a nonempty open meeting the generic set of
Theorem~\ref{thm:wach-likelihood}. Local subtraction gives valid
length $16-4-2\cdot5=2$ there. With neither resonance it gives
$16-4-2\cdot4=4$.

It remains to exhibit a common open where the latter length counts
distinct points, including at the prescribed polar weights.
In the $s,t$ chart we have
\[
 \omega=m\,\dd\log H-a\,\dd\log s-b\,\dd\log(1-s)
                     -c\,\dd\log t-d\,\dd\log(1-t).
\]
Set $B=a+b$, $C=c+d$. After multiplication by units the equations are
\[
 F_1=m\iota s(s-1)-(Bs-a)H,\qquad
 F_2=mj t(t-1)-(Ct-c)H .
\]
Every common affine zero lies in the chart. Indeed $H=0$ would
force a corner, impossible by positivity, and any of $s,t$ equal
to zero or one forces $H=0$. Write
\[
 P=m\iota s(s-1)-(Bs-a)(h+\iota s),\qquad R=j(Bs-a).
\]
Then $F_1=P-Rt$ and $P$ is nonzero at every zero of $R$. Direct
substitution gives
\[
 Q_4(s)=R^2 F_2(s,P/R)
       =mjP(P-R)-(CP-cR)m\iota j s(s-1).
\]
Its leading coefficient is $-qmj(m-B)\iota^2$, and at $R=0$ it has
value $(m-C)jP^2$. In the absence of either resonance both tests
are nonzero. Thus $R$ is a unit modulo $Q_4$ and also modulo
$(F_1,F_2)$ by coprimality of $P,R$. The lift $t=P/R$ identifies
the valid algebra with $\C[s]/(Q_4)$.

For the quadrilateral $W$ in Section~\ref{sec:wach-W}, multiply $H$
by $40$ to use $4+s-3t$, which leaves $\dd\log H$ unchanged.
At polar weights this gives
\[
 Q_4/9=s^4-2s^3-26s^2+21s-4 .
\]
Its reduction modulo two has derivative one. Hence the polar
discriminant is nonzero at $W$. The chart coefficients are rational
in the polygon parameters on each sign chart, by the linear
constructions above. Clearing their denominators gives a nonempty
generic polygon locus with simple polar roots. For each polygon
there the independent-weight discriminant and nonresonance tests
already hold at the polar vector, and hence on a nonempty open of
the full weight space. This completes the three counts.
\end{proof}

\subsection{An exact quadrilateral calculation}\label{sec:wach-W}

Let $W$ have cyclic vertices $(0,0),(1,0),(3,1),(1,2)$.
Take
\[
 (L_0,L_1,L_2,L_3)=(2x-y,y,1-x+2y,5-x-2y).
\]
This is the cyclic shift $(d,a,b,c)$ of Appendix~\ref{sec:W-scalar},
so $v_0=(0,0)$ lies on sides $0,1$. Then $k=(2,1,4,5)$, $A=2N=2(5-x+8y)$, and
\[
 (U_0,U_2,V_1,V_3)=(4L_0,10L_2,20L_1,2L_3),\qquad
 H=(4+s-3t)/40 .
\]
The quadric has equation $5p_0p_2=8p_1p_3$. For instance, the points
\[
 (-8,10,-2,1),\qquad (-4,20/3,-8/3,1)
\]
have sum one, satisfy the equation and have no zero cell. They
reconstruct to $(5,0)$ and $(-1/3,-2/3)$ respectively, the two
excluded opposite crossings.

For \eqref{eq:wach-margin}, reconstruction gives
$x=3-2r-2w+\tau$ and $y=1-r+w-\tau$.
Substituting $\tau=x-3+2r+2w$ and taking the primitive polynomial
with positive leading coefficient gives Table~\ref{tab:margin-roots}.

\begin{table}[htbp]
\centering
\caption{Elimination on $W$ for three data vectors. In each row
the last column reconstructs $y$ from either root.}
\label{tab:margin-roots}
\begin{tabular}{ccc}
 \toprule
$u$ & $\text{Polynomial in }x$ & $y$\\
 \midrule
$(2,3,5,7)$ & $867x^2-4505x+4868$ & $44/17-x$\\
$(11,101,13,19)$ & $2592x^2-12204x+10925$ & $35/24-x$\\
$(23,7,19,47)$ & $72x^2-327x+283$ & $7/3-x$\\
 \bottomrule
\end{tabular}
\end{table}

The discriminants are respectively $119^2\cdot241$,
$36^2\cdot13\cdot29\cdot73$ and $15^2\cdot113$. Hence no root
annuls any cell, slack or $N$, each of which is a rational affine
function with nonzero slope after substitution. Both roots in
each row therefore lift to valid critical points.

For the fixed polar weights put
\[
 \begin{aligned}
 P_W(x)&=81x^4-639x^3+1573x^2-1201x+58,\\
 Y_W(x)&=(81x^3-486x^2+719x-106)/192.
 \end{aligned}
\]
Substitute $y=Y_W(x)$ in $-D-ND_x$ and $8D-ND_y$ after taking
partial derivatives. Both remainders modulo $P_W$ are zero, as
one checks by replacing $81x^4$ successively by
$639x^3-1573x^2+1201x-58$. For a short irreducibility check,
the monic reduction modulo seven is
$f=x^4+3x^3+3x^2-x-3$, and in $\mathbb F_7[x]$ we have
\[
 \begin{aligned}
 R&=(x^{49}-x)\bmod f=3x^3+2x^2+x-3,\\
 1&=(1-2x)f+(3x^2+2x+1)R.
 \end{aligned}
\]
This rules out factors of degree one or two and proves irreducibility
over $\Q$. The four roots are distinct. Each slack and $N$ becomes
a nonzero polynomial of degree three under the lift, hence a unit
modulo $P_W$. The four lifted points exhaust the valid length four.
This computation determines critical coordinates. The degree of
the minimum \emph{value} requires the separate calculation in
Appendix~\ref{sec:A}.

\subsection{Transfer to positive systems and comparison with the literature}
\label{sec:wach-transfer}

The generic discrepancy persists in the positive-system convention.
Let $M_0$ be a positive $2\times4$ matrix of rank two and consider
$M_0 x=b_0$, $x\ge0$, for a positive right-hand side. Normalize columns
and right-hand side by their first entries. If $m_i$ are the first-row
entries and $b_{0,1}$ the first component, the coordinates
$m_i x_i/b_{0,1}$ are nonnegative, sum to one and have prescribed
mean of the column slopes equal to the slope of $b_0$.
Take distinct slopes, two strictly on either side of this mean.
Every extreme point has support of size at most two, since three
positive entries allow a nontrivial two-sided kernel perturbation.
Each straddling pair gives one extreme point, uniquely determined
on that support. Thus there are four vertices and each coordinate
vanishes on a side. Relabel in cyclic order.

Write $x=c_0+Kz$ with $M_0c_0=b_0$ and the columns of $K$ a kernel
basis. The four restrictions of the coordinates are the slacks.
The absolute minors of two rows of $K$ equal a common positive
multiple of the absolute complementary column minors of $M_0$.
Indeed, stack the two coordinate rows below $M_0$ and multiply on
the right by the invertible matrix $[B_0\ K]$ with $M_0B_0=I_2$.
Expansion before and after multiplication gives the assertion.
Consequently both conventions give the same normalized cells.
All support directions are distinct by the slope assumption.

For comparison with the coordinates of
\cite[(11)]{PavlovTelenV2}, let $B$ be any real matrix whose
columns form a basis of $\ker M_0$. Their projected coordinate is
\[
 y'=B^{\mathsf T}x=B^{\mathsf T}c_0+B^{\mathsf T}Kz .
\]
Writing $B=KC$ with $C$ invertible shows that the linear part
$C^{\mathsf T}K^{\mathsf T}K$ is invertible, also after extending
scalars to $\C$. Thus the two charts give identical counts.

Simplicity also transfers to the full system. Use $[B_0\ K]$ as
the column basis of its Jacobian, ordering the two linear constraints
first. The top block becomes $[I_2\ 0]$. By the chain rule the lower
right block is the two-variable Jacobian of the logarithmic equations
on the chart, up to an invertible change of basis and multiplication
by units on the open set. Derivatives of the multiplying factors
contribute zero at a solution. Thus a simple chart zero gives a
regular solution in the four original coordinates.

These strict chamber conditions hold for
\[
 M_0=\begin{pmatrix}1&1&1&1\\2&6&1&3\end{pmatrix},
 \qquad b_0=\binom{6}{16}.
\]
Taking the four slacks of $W$ as $x$ gives exactly this system.
For example, choose $B=K$ with rows the four slack gradients.
Then $K^{\mathsf T}c_0=(-6,-8)^{\mathsf T}$ and
\[
 K^{\mathsf T}K=\begin{pmatrix}6&-2\\-2&10\end{pmatrix},
 \qquad N=\frac{342+3y'_1+23y'_2}{28}.
\]
All three coefficients are nonzero in this chart. A change of kernel
basis can alter Newton support even though it preserves the count.
A choice of two independent columns gives an affine kernel chart
rational in the entries by solving for those two coordinates.
Different choices are related by invertible affine substitution.
In particular one can fix the two free coordinates as the
corresponding slacks of $W$ in a neighborhood of this example.
After fixing the signs of the minors the nonzero tests of
Theorem~\ref{thm:wach-counts} pull back to rational nonzero tests
there. Thus the example witnesses a nonempty generic locus in
this chamber as well.

The companion script \texttt{verify\_c.py}~\cite{QuPolarVolumesLean}
checks this system,
the chart change and the arithmetic in the preceding example.
It also checks the crossing multiplicities for these inputs by
projection. The generic argument is Theorem~\ref{thm:wach-counts}.

\paragraph{The chart and the intrinsic count.}
The projective base locus and inverse under the simple arrangement
hypothesis are described in
\cite[Theorems~1.10 and~1.12]{KohnRanestad}. Passing to the statistical
open requires keeping track of the sum hyperplane in addition to the
coordinate hyperplanes. One can see the effect directly by Euler
characteristic. For the nonparallel case the four-support complement
has characteristic $1-4+6=3$. Removing the adjoint line minus its
two crossings leaves $3-(1-2)=4$. Adding back the two disjoint
punctured rulings of Section~\ref{sec:wach-lines} gives
$4+2(2-3)=2$. The generic character theorem
\cite[Theorem~1]{HuhVeryAffine} applies separately to these smooth
very affine surfaces. Indeed, the slacks and $A$ embed the first
as a closed subvariety of a torus since two independent slacks
recover the plane coordinates. The sum-one cells do the same for
the second. The two systems of general exponents thus have different
counts. The prescribed polar character requires its own simplicity
test, supplied above.

\paragraph{The numerical prediction.}
In arXiv v1, Pavlov and Telen
\cite[Conjecture~5.7]{PavlovTelenV1} predict the generic polygon
likelihood degree
\[
 (n-1)(n-2)+(n-3)(n-5)-1=2n^2-11n+16.
\]
At four sides it gives four, whereas
Theorem~\ref{thm:wach-likelihood} gives two generically.
In the revised preprint (arXiv v2)
\cite[Conjecture~5.7 and Proposition~5.8]{PavlovTelenV2},
the conjecture concerns the Newton polytope and nondegeneracy
of the adjoint, and the numerical formula appears as a conditional
consequence. The data subspace is already explicit in
\cite[Theorem~5.3, (23), and proof of Proposition~5.4]{PavlovTelenV2}.
The parametrization in Lemma~5.1 of that version misses the two
punctured rulings above, so the Euler characteristics identified
in Corollary~5.2 differ. Theorem~\ref{thm:wach-likelihood} shows
that general margins avoid the images of these rulings. Thus even
in parameter coordinates we find two solutions for general data
and four for general independent weights.

Independently of the Newton conjecture, Proposition~5.4 of arXiv v2
asserts, in our quadrilateral chamber, that for every
$(q,\beta_0,\ldots,\beta_3)\in\C^5$,
\[
 \#\{\text{regular isolated zeros of $\omega$ on $\mathcal U$}\}
 \le \operatorname{MLdeg}(\mathcal M)=2 .
\]
Already for the fixed polar weights $q=\beta_i=1$,
Theorem~\ref{thm:wach-counts} gives four simple zeros on the common
generic locus containing $W$. The invertible kernel change and the identity constraint block
above preserve regularity in the full system. These four solutions
therefore contradict the bound. The general Newton conjecture and
higher statistical counts remain open here.

\section{Strict negativity on closed chains}\label{sec:chains}

For a closed chain with steps $t_iq_i$, summing the determinants
of the successive partial sums gives twice its signed area, $Q_z(t)$.
Modulo translations, the area form for these cyclic directions
has signature $(1,n-3)$ by Bavard and Ghys
\cite[\S\S1.1--1.3, pp.~208--210]{BavardGhys}.
The lemma below follows from this signature. We give the argument
in signed edge coordinates, using a deletion closely related to
their triangle removal in Figure~1.

The proof of Theorem~\ref{thm:cubic} needs strict negativity
on mass-zero variations. Deleting a direction from a signed
chain preserves its displacement, but the new coefficients
need not have the same sum. We impose only closure during
induction. Each deletion then costs exactly one negative square.
The mass constraint enters back in Section~\ref{sec:cubic}
through the orthogonality of the Wachspress tuple to those
variations.

\begin{lemma}\label{lem:chain-index}
Let $q_i=p_i-z$, where $p_0,\ldots,p_{n-1}$ are the extreme vertices
of a convex polygon in counterclockwise order and $z$ is interior.
There is a linear functional $f$ on
$C_z=\{t\in\R^n:\sum_i t_iq_i=0\}$ such that
\[
 Q_z(t)=\sum_{i<j}[q_i,q_j]t_it_j<0
 \quad\text{for }0\ne t\in C_z\text{ with }f(t)=0 .
\]
\end{lemma}

\begin{proof}
Put $D_i=[q_i,q_{i+1}]>0$. For $n=3$ the vectors $q_0,q_1$ are
independent, so $f(t)=t_2$ has trivial kernel on $C_z$. Assume
$n\ge4$ and that the result holds for shorter polygons.

\emph{Removing a vertex.}
Suppose that $d=[q_{i-1},q_{i+1}]>0$ for some $i$.
Deleting $p_i$ keeps $z$ strictly to the left of the new edge,
hence interior to the shortened polygon. The remaining vertices
are still extreme and in positive order. With $U=q_{i-1}$ and
$V=q_{i+1}$ we have
\[
 q_i=aU+bV,\qquad a=D_i/d>0,\qquad b=D_{i-1}/d>0.
\]
By cyclic invariance on closed chains, take these three entries
first. Replace their coefficients $(x,y,w)$ by $(x+ay,w+by)$
on $U,V$ and keep all other coefficients. The resulting linear
map $R$ preserves the displacement, so $Rt$ is closed whenever
$t$ is. For the same reason the terms pairing the block with later
entries are unchanged. Inside the block the old contribution is
$d(bxy+xw+ayw)$ and the new one is $d(x+ay)(w+by)$. Thus
\[
 Q_z(t)=Q_{\rm short}(Rt)-abd\,y^2 .
\]
Use $f=f_{\rm short}\circ R$ with the functional given by induction.
For $0\ne t\in\ker f$ the first term is negative if $Rt\ne0$.
If $Rt=0$, then $y\ne0$ since otherwise all the original entries
would vanish. This gives strict negativity in both cases.

\emph{Finding a vertex.}
For $n\ge5$, try $i=1$. If $[q_0,q_2]\le0$, put $j=n-2>2$ and
$r_a=q_a-q_0$. The rays from $p_0$ to the remaining vertices
turn strictly within an angle of size less than $\pi$, so
$[r_a,r_b]>0$ for $1\le a<b<n$. Thus
\[
 r_j=\alpha r_2-\beta r_1,\qquad
 \alpha=\frac{[r_1,r_j]}{[r_1,r_2]}>0,\qquad
 \beta=\frac{[r_2,r_j]}{[r_1,r_2]}>0 .
\]
Consequently $[q_0,q_j]=\alpha[q_0,q_2]-\beta D_0<0$.
This allows deletion of $p_{n-1}$, including when $[q_0,q_2]=0$.

\emph{The exceptional quadrilateral.}
If $n=4$ and no deletion is possible, each diagonal determinant
occurs with both signs in the four tests. Hence
$[q_0,q_2]=[q_1,q_3]=0$. The adjacent signs force
$q_2=-a q_0$ and $q_3=-b q_1$ with $a,b>0$. Closure now says
$t_0=at_2$ and $t_1=bt_3$. All pairs through the last term sum
to zero and the remaining contribution is
\[
 Q_z(t)=D_0t_0t_1+aD_0t_1t_2=2D_0t_0t_1 .
\]
Take $f(t)=t_0+t_1$. On its kernel $Q_z(t)=-2D_0t_0^2$, and
equality forces all four entries to vanish.
\end{proof}

\Needspace{12\baselineskip}
\phantomsection
\addcontentsline{toc}{section}{References}
\bibliographystyle{unsrt}
\bibliography{references}
\end{document}